\documentclass[10pt,a4paper]{article}

\usepackage[utf8]{inputenc}
\usepackage[T1]{fontenc}
\usepackage{lmodern}
\usepackage[margin=2.15cm]{geometry}
\usepackage{amsmath,amssymb,amsthm,bm}
\usepackage{graphicx}
\usepackage{booktabs}
\usepackage{microtype}
\usepackage{xcolor}
\usepackage{cite}
\usepackage[colorlinks=true,linkcolor=blue!55!black,citecolor=teal!65!black,urlcolor=blue!55!black]{hyperref}

\graphicspath{{figures_jpa/}{figures/}}

\newcommand{\kB}{k_{\mathrm{B}}}
\newcommand{\Var}{\operatorname{Var}}
\newcommand{\Tr}{\operatorname{Tr}}
\newcommand{\sech}{\operatorname{sech}}

\newcommand{\artanh}{\operatorname{artanh}}
\newcommand{\Fq}{\mathcal{F}_{Q}}

\newtheorem{theorem}{Theorem}
\newtheorem{lemma}{Lemma}
\newtheorem{proposition}{Proposition}

\theoremstyle{remark}
\newtheorem{remark}{Remark}

\title{\textbf{Thermal Envelopes for Quantum Fisher Information:\\
Static-Correlator Bounds and Thermodynamic-Limit Witness Ceilings}}

\author{Simin Huo\\[3pt]
\small\textit{Shanghai Jiao Tong University}\\
}
\date{\today}

\begin{document}

\maketitle

\begin{abstract}
We establish an exact moment-problem refinement of the Falk--Bruch and Fr\'erot--Roscilde inequalities, deriving closed-form two-sided envelopes for the thermal quantum Fisher information (QFI) $\Fq(\rho_\beta,\hat{A})$ of a Gibbs state $\rho_\beta = e^{-\beta\hat{H}}/Z$ from thermal variance $\Var_\beta(\hat{A})$, Kubo--Mori--Bogoliubov susceptibility $\chi_A$, and double commutator $\langle[\hat{A},[\hat{H},\hat{A}]]\rangle_\beta$.
The concave upper envelopes $v F(s)$, $v G(z)$, and $H(b,c) = bc/v_{\mathrm{FB}}(b,c)$, convex lower witness $L(v_Q, b)$ ($v_Q = 4\Var_Q/N$), and cutoff-constrained envelope ($u \le u_{\max}$) are sharp over abstract thermal spectral measures, whereas local lattice Hamiltonians have broadened spectra and residual slack quantified directly.

For bounded-weighted-degree ferromagnetic transverse-field Ising models in the paramagnetic regime $\Gamma > J_{\mathrm{eff}}\tanh(\beta\Gamma)$, $H(b,c)$ with Trotter--GKS--Lebowitz bounds yields a closed-form ceiling (Theorem~\ref{thm:tfim_cw}, cutting $8\text{--}57\%$ below the composite $(b,c)$ prior $B_{\mathrm{prior}}$, giving all-$T$ $k\ge 2$ exclusion for $\Gamma > \frac{k^2}{k^2-1}J_{\mathrm{eff}}$ and strong-field decay $\kB T_{\mathrm{excl}}/\Gamma \sim 2/\ln(8\Gamma/J_{\mathrm{eff}})$) attained in the infinite-range $N\to\infty$ Curie--Weiss limit and enclosing $8\times 8$ $2\mathrm{D}$ QMC brackets ($0.8\text{--}1.7\%$ wide; $L$'s error is $2.9\text{--}4.4\times$ larger than $vF$'s near the Harris edge).
For $\mathbb{Z}^d$ Heisenberg antiferromagnets, $2\mathrm{D}$ QMC attributes nearly all of the $1.5\times$ Dyson--Lieb--Simon slack to analytic inputs ($1.45\text{--}1.51\times$) rather than $H$ ($1.6\text{--}3.6\%$).
On $1\mathrm{D}$ XX, non-$SU(2)$ XXZ, and $J_1$--$J_2$ chains, $L(v_Q,b)$ lifts $k=1$ certification by $+80\text{--}132\%$ over $v_Q$ ($+0.8\text{--}8.0\%$ over the four-body Holevo/Meng--Shi bound), while $vF,vG$ lower exclusion thresholds by $6\text{--}22\%$ ($24.9\%$ with the XX cutoff) against their matching composite priors ($B_\chi, B_{\mathrm{no}\text{-}\chi}$).
A convergent Matsubara Stieltjes hierarchy further narrows brackets without analytic continuation on exact XX moments and noisy $2\mathrm{D}$ QMC via dual-certified robust linear programming ($K=1,2$).

\end{abstract}

\section{Introduction}
\label{sec:intro}

Quantifying quantum coherence and multipartite entanglement in finite-temperature many-body systems sits at the interface of quantum statistical mechanics, quantum information geometry, and condensed-matter physics.
The symmetric logarithmic derivative (SLD) quantum Fisher information (QFI) $\Fq(\rho,\hat{A})$ plays a dual role~\cite{Braunstein1994,Petz1996,Toth2013,Toth2014,Pezze2018}: it fixes the quantum Cram\'er--Rao precision limit for unitary phase estimation generated by $\hat{A}$, and for collective linear spin-$1/2$ observables it provides a scalable witness of multipartite entanglement, with an intensive QFI density $f_Q(\rho,\hat{A}) = \Fq(\rho,\hat{A})/N > k$ certifying at least $(k+1)$-partite entanglement~\cite{Pezze2009,Hyllus2012,Toth2012,Hauke2016,Gabbrielli2018}.
Because evaluating $\Fq(\rho_\beta,\hat{A})$ directly in a Gibbs state $\rho_\beta = e^{-\beta\hat{H}}/Z$ ($\beta = (\kB T)^{-1}$) requires the full dynamical structure factor across all frequencies~\cite{Hauke2016,Scheie2021,Laurell2024}---and in sign-free quantum Monte Carlo (QMC) calls for ill-posed numerical analytic continuation (such as maximum-entropy inversion), whose uncontrolled systematic errors preclude unbiased statistical entanglement certification $f_Q > k$---provable bounds built solely from unbiased static equilibrium correlators are both practically and conceptually essential.

Several classical inequalities constrain static thermal correlators and related monotone metrics without real-time dynamics.
Falk and Bruch~\cite{Falk1969} derived a sharp convex relation among the thermal variance $\Var_\beta(\hat{A})$, the Kubo--Mori--Bogoliubov (KMB) isothermal susceptibility $\chi_A$, and the $f$-sum double commutator $\langle[\hat{A},[\hat{H},\hat{A}]]\rangle_\beta$, which remains a standard tool in rigorous statistical mechanics~\cite{Dyson1978,Leschke2021}.
Fr\'erot and Roscilde~\cite{Frerot2016} defined the \emph{quantum variance}
\begin{equation}
\Var_Q(\hat{A}) \;\equiv\; \Var_\beta(\hat{A}) - \kB T\,\chi_A
\label{eq:varQ_def}
\end{equation}
and established the piecewise-linear sandwich
\begin{equation}
\Var_Q(\hat{A}) \;\le\; \frac{1}{4}\Fq(\rho_\beta,\hat{A}) \;\le\; \min\bigl\{\Var_\beta(\hat{A}),\; 3\Var_Q(\hat{A})\bigr\}\,.
\label{eq:FR_sandwich}
\end{equation}
From the viewpoint of quantum information geometry and linear response, these quantities sit inside Petz's family of monotone metrics~\cite{Petz1996,Hansen2008,Gibilisco2009,Toth2013,Tonchev2021}; in particular, choosing the perturbation $\hat{S}=i[\hat{H},\hat{A}]$ equates the Bures fidelity susceptibility $\chi_F(\hat{S})$ of $\hat{H}-\lambda\hat{S}$ identically to $\frac{1}{4}\Fq(\rho_\beta,\hat{A})$, so Petz metric ordering (SLD $\le$ KMB) immediately yields the $f$-sum ceiling $f_Q \le b$~\cite{Petz1996,Gibilisco2009,Brankov2012,Tonchev2021,Meng2026} and fidelity-susceptibility bounds~\cite{Brankov2012} translate directly into QFI bounds (Remark~\ref{rem:fidelity_and_prior}).
Recent studies have also analyzed thermal QFI via integral representations linking $\Fq$ to higher-order commutator variances $\langle\hat{S}^2\rangle_\beta$ (including Holevo's non-commutative statistics lower bound~\cite{Holevo1982,Meng2026}, compared quantitatively against our lower witness $L$ in Remark~\ref{rem:fidelity_and_prior}), via operator-norm ceilings for equilibrium Gibbs-state parameter encoding $\rho_\theta = e^{-\beta\hat{H}_\theta}/Z$~\cite{Abiuso2025}, and via commutator sensitivity bounds for dynamic sensing~\cite{Zhang2026}---each addressing different parameter-encoding settings or higher-order inputs than the static $(v, c, b)$ moment problem treated here.

To delineate clearly what is inherited from classical inequalities versus what is newly established in this paper, the underlying Jensen and Chebyshev--Markov--Krein moment structure~\cite{Karlin1966,Krein1977} and the baseline relations~\cite{Falk1969,Frerot2016,Brankov2012,Meng2026} are classical, whereas our concrete contributions are:
(i)~deriving the closed-form concave upper kernels $F(s)$ (strictly refining Fr\'erot--Roscilde~\cite{Frerot2016}), $G(z)$ (susceptibility-free), and $H(b,c) = \sqrt{bc}\tanh\sqrt{b/c} = bc/v_{\mathrm{FB}}(b,c)$ (replacing $u\coth u$ by $u\tanh u$ in Falk--Bruch's tilted-measure step~\cite{Falk1969}), together with the dual $f$-sum-tilted convex lower kernel $\Lambda(r)$ behind $L(v_Q, b) = b\,\Lambda(v_Q/b)$ and the cutoff-constrained extremal $\Phi_{\max}(s, z; u_{\max})$, including complete proofs of the required transcendental curvature and torsion sign conditions ($F''<0$, $G''<0$, $\Lambda''>0$, and monotonicity of $G''/h_{\mathrm{FB}}''$);
(ii)~combining $H(b,c)$ with Trotter--GKS--Lebowitz bounds to obtain a closed-form thermodynamic-limit ceiling for bounded-weighted-degree ferromagnetic transverse-field Ising models (Theorem~\ref{thm:tfim_cw}) and proving its exact attainment in the infinite-range $N\to\infty$ Curie--Weiss limit via norm-resolvent convergence (Appendix~\ref{app:lebowitz_cw});
(iii)~constructing a convergent, continuation-free Matsubara Stieltjes hierarchy (Remark~\ref{rem:matsubara}) and demonstrating its dual-certified interval-constrained robust LP on noisy $2\mathrm{D}$ SSE QMC data; and
(iv)~benchmarking static brackets and spectral slack across $2\mathrm{D}$ Heisenberg antiferromagnets, solvable $1\mathrm{D}$ XX chains, non-$SU(2)$ XXZ chains, and frustrated $J_1$--$J_2$ chains.

The paper is organized as follows.
Section~\ref{sec:envelopes} derives the marginal, joint, cutoff-constrained, and dual tilted-measure static envelopes (Theorems~\ref{thm:marginal}--\ref{thm:joint} and Proposition~\ref{prop:cutoff}; technical curvature proofs in Appendix~\ref{app:identities}), introduces a compact notation table, and places the bounds in the context of Chebyshev--Markov--Krein theory, numerical conditioning near the Harris edge, fidelity-susceptibility baselines, and higher bosonic Matsubara frequencies.
Section~\ref{sec:tfim} combines $H(b,c)$ with Trotter--GKS--Lebowitz bounds (Proposition~\ref{prop:lebowitz}) to prove the FM TFIM ceiling (Theorem~\ref{thm:tfim_cw} and Appendix~\ref{app:lebowitz_cw}) and benchmarks it against $8\times 8$ $2\mathrm{D}$ SSE QMC.
Section~\ref{sec:td_models} treats $\mathbb{Z}^d$ Heisenberg antiferromagnets via Dyson--Lieb--Simon (DLS) bounds and $2\mathrm{D}$ SSE QMC (isolating analytic-input slack from moment-envelope slack), applies Proposition~\ref{prop:cutoff} to the $1\mathrm{D}$ XX chain, and demonstrates the certified Matsubara Stieltjes hierarchy on both exact XX moments and noisy $2\mathrm{D}$ SSE QMC data.
Section~\ref{sec:j1j2} benchmarks competing interactions on $1\mathrm{D}$ $J_1$--$J_2$ chains ($N=10,12,14$) and broken $SU(2)$ symmetry on $1\mathrm{D}$ XXZ chains ($N=12$), and compares physical spectral measures against matched extremals.
Section~\ref{sec:discussion} discusses appropriate use cases, experimental and symmetry limitations, and open problems.
Technical proofs, kernel lookup tables and Newton approximations, and QMC methodology, equilibration diagnostics, and statistical audits are collected in Appendices~\ref{app:identities}--\ref{app:qmc}.

Throughout, an upper bound $f_Q(\rho_\beta,\hat{A}) \le k$ rules out $(k+1)$-partite entanglement detection by the QFI witness $\hat{A}$---a necessary but not sufficient condition for full separability at $k=1$~\cite{Bakshi2024}---so we speak of \emph{QFI-witness exclusion}, whereas $f_Q > k$ positively certifies $(k+1)$-partite entanglement.
All upper-bound benchmarks compare against the composite baseline $B_{\mathrm{prior}}$ constructed in Remark~\ref{rem:fidelity_and_prior} as the pointwise minimum of published prior inequalities using the exact same static inputs (as well as noting the strongest single prior inequality), providing a strictly conservative yardstick.

\section{Static-Correlator Envelopes and Moment-Space Bounds}
\label{sec:envelopes}

\subsection{Unified thermal spectral measure and scope}

Throughout Section~\ref{sec:envelopes}, we work on a finite-dimensional Hilbert space with Hermitian Hamiltonian $\hat{H} = \sum_n E_n |n\rangle\langle n|$, Gibbs state $\rho_\beta = e^{-\beta\hat{H}}/Z$ ($\beta > 0$, $p_n = e^{-\beta E_n}/Z$), and Hermitian observable $\hat{A}$.
All moment inequalities extend immediately to infinite-dimensional systems with $\Tr(e^{-\beta\hat{H}}) < \infty$ whenever $\hat{A}$ has finite thermal variance $\Var_\beta(\hat{A}) < \infty$ and finite double commutator (understood in the spectral/quadratic-form sense $\sum_{n,m}(p_n - p_m)(E_m - E_n)|A_{nm}|^2 < \infty$, so that the discrete measure below has finite first $\zeta$-moment).

Assume first $\Var_\beta(\hat{A}) > 0$; write $\delta\hat{A} \equiv \hat{A} - \langle\hat{A}\rangle_\beta$ and $A_{nm} \equiv \langle n|\delta\hat{A}|m\rangle$.
With dimensionless Bohr frequencies
\begin{equation}
u_{nm} \;\equiv\; \frac{\beta(E_m - E_n)}{2}\,, \qquad u \;\equiv\; |u_{nm}| \;\ge\; 0\,,
\end{equation}
define the discrete probability measure
\begin{equation}
w_{nm} \;\equiv\; \frac{p_n + p_m}{2\,\Var_\beta(\hat{A})}\,|A_{nm}|^2 \;\ge\; 0\,, \qquad \sum_{n,m} w_{nm} = 1\,,
\label{eq:spectral_measure}
\end{equation}
and let $\mathbb{E}[\,\cdot\,]$ denote expectation under $\{w_{nm}\}$.
Using $(p_n - p_m)/(p_n + p_m) = \tanh u_{nm}$, the KMB susceptibility $\chi_A = \int_0^\beta \langle e^{\tau\hat{H}}\delta\hat{A}\,e^{-\tau\hat{H}}\delta\hat{A}\rangle_\beta\,d\tau$, the $f$-sum double commutator $\langle[\hat{A},[\hat{H},\hat{A}]]\rangle_\beta = \sum_{n,m}(p_n - p_m)(E_m - E_n)|A_{nm}|^2 \ge 0$, and the SLD QFI $\Fq(\rho_\beta,\hat{A}) = 2\sum_{n,m}\frac{(p_n - p_m)^2}{p_n + p_m}|A_{nm}|^2$~\cite{Braunstein1994} take the common expectation form
\begin{align}
s_A &\;\equiv\; \frac{\Var_Q(\hat{A})}{\Var_\beta(\hat{A})} \;=\; 1 - \frac{\kB T\,\chi_A}{\Var_\beta(\hat{A})} \;=\; \mathbb{E}\!\left[1 - \frac{\tanh u}{u}\right], \label{eq:sA_def}\\
z_A &\;\equiv\; \frac{\beta\,\langle[\hat{A},[\hat{H},\hat{A}]]\rangle_\beta}{4\,\Var_\beta(\hat{A})} \;=\; \mathbb{E}\bigl[u\tanh u\bigr], \label{eq:zA_def}\\
\phi_A &\;\equiv\; \frac{\Fq(\rho_\beta,\hat{A})}{4\,\Var_\beta(\hat{A})} \;=\; \mathbb{E}\bigl[\tanh^2 u\bigr], \label{eq:phiA_def}
\end{align}
with $(\tanh 0)/0 \equiv 1$.
For collective spin-$1/2$ observables on $N$ sites ($\hbar = 1$), we work with the intensive dimensionless densities
\begin{equation}
v \;\equiv\; \frac{4\Var_\beta(\hat{A})}{N}\,, \quad
c \;\equiv\; \frac{4\kB T\,\chi_A}{N}\,, \quad
b \;\equiv\; \frac{\beta\,\langle[\hat{A},[\hat{H},\hat{A}]]\rangle_\beta}{N}\,, \quad
f_Q \;\equiv\; \frac{\Fq(\rho_\beta,\hat{A})}{N}\,,
\label{eq:intensive_defs}
\end{equation}
so that $s_A = 1 - c/v$, $z_A = b/v$, $\phi_A = f_Q/v$, and $v_Q \equiv 4\Var_Q(\hat{A})/N = v - c$.
(To prevent symbol overlap across sections, we reserve $w_{nm}$ strictly for the spectral weights~\eqref{eq:spectral_measure}, $v_Q$ for the quantum-variance density, $\mathcal{B}(\beta) \equiv b(\beta)/\beta$ for the unscaled double-commutator density, and $d$ strictly for spatial dimension; Table~\ref{tab:notation} collects the principal symbols used throughout the paper.)

Conversely, every finite-support discrete probability measure $\sum_{j=1}^M \theta_j \delta_{u_j}$ on $[0,\infty)$ with any prescribed thermal variance $\Var_\beta(\hat{A}) = V > 0$ is realized exactly by a finite-dimensional Gibbs state $(\rho_\beta, \hat{A})$: take a direct sum of $M$ decoupled two-level blocks $\hat{H} = \bigoplus_{j=1}^M \mathrm{diag}(0, 2u_j/\beta)$ (degenerate whenever $u_j = 0$) and $\hat{A} = \bigoplus_{j=1}^M a_j \hat{\sigma}_x^{(j)}$ (equivalently $a_j \hat{\sigma}_z^{(j)}$ on a $u_j = 0$ block), for which $\langle\hat{A}\rangle_\beta = 0$, the block population is $P_j = (1 + e^{-2u_j})/\sum_{l=1}^M (1 + e^{-2u_l})$, and setting $a_j = \sqrt{V\theta_j / P_j}$ yields $\Var_\beta(\hat{A}) = V$ with total spectral weight $\theta_j$ at Bohr frequency $u_j$.
In particular, all extremal one- and two-point measures (and approximating sequences) constructed in Theorems~\ref{thm:marginal}--\ref{thm:joint} and Proposition~\ref{prop:cutoff} are realized by physical finite-dimensional Gibbs states, so sharpness over probability measures on $[0,\infty)$ coincides with sharpness over abstract thermal spectra.
We emphasize that this statement does \emph{not} claim saturation by generic translation-invariant local lattice Hamiltonians with extensive observables, whose spectral measures are typically broadened continua rather than one- or two-point measures; we quantify that physical spectral slack directly in Section~\ref{sec:j1j2} [Fig.~\ref{fig:spectral_matsubara}(a)].

\begin{table}[tbp]
\centering
\small
\caption{Principal notation used across Sections~\ref{sec:envelopes}--\ref{sec:discussion} and Appendices~\ref{app:identities}--\ref{app:qmc}. Note that $vF(s)$ and $vG(z)$ denote products of $v$ with the dimensionless kernels $F$ and $G$, whereas $v_{\mathrm{FB}}(b,c)$ and $v_Q$ carry descriptive subscripts.}
\label{tab:notation}
\resizebox{\textwidth}{!}{%
\begin{tabular}{@{}ll|ll@{}}
\toprule
Symbol & Definition / meaning & Symbol & Definition / meaning \\
\midrule
$u_{nm},\, u$ & $\beta(E_m-E_n)/2$, $u = |u_{nm}| \ge 0$ & $F(s),\, G(z)$ & Concave upper kernels (Eq.~\eqref{eq:FG_def}) \\
$w_{nm},\, W(u)$ & Spectral weight (Eq.~\eqref{eq:spectral_measure}) and CDF & $H(b,c)$ & Variance-free ceiling $\sqrt{bc}\tanh\sqrt{b/c}$ \\
$v,\, c$ & $4\Var_\beta(\hat{A})/N$, $4\kB T\chi_A/N$ & $\Lambda(r),\, L(v_Q,b)$ & Dual convex lower kernel and $b\Lambda(v_Q/b)$ \\
$v_Q$ & Quantum-variance density $4\Var_Q/N = v-c$ & $v_{\mathrm{FB}}(b,c)$ & Falk--Bruch ceiling $\sqrt{bc}\coth\sqrt{b/c}$ \\
$b,\, \mathcal{B}$ & $\beta\langle[\hat{A},[\hat{H},\hat{A}]]\rangle_\beta/N$, $\mathcal{B} = b/\beta$ & $B_{\mathrm{prior}}(b,c)$ & Composite prior $\min\{v_{\mathrm{FB}}, 3(v_{\mathrm{FB}}-c), b\}$ \\
$s_A,\, z_A,\, r$ & $v_Q/v = 1-c/v$, $b/v$, $v_Q/b \in (0,\frac{1}{3})$ & $u_{\mathrm{FR}},\, u_1$ & Roots $\psi(u_{\mathrm{FR}})=\frac{1}{3}$ ($1.288$), $\zeta(u_1)=1$ ($1.200$) \\
$f_Q,\, \phi_A$ & Intensive QFI $\Fq/N$, normalized $f_Q/v$ & $u_{\max},\, c_n$ & Spectral cutoff; Matsubara $4\kB T\chi_A(i\omega_n)/N$ \\
\bottomrule
\end{tabular}}
\end{table}

\subsection{Marginal concave upper envelopes}

Introduce the strictly increasing smooth bijections
\begin{equation}
\psi(u) \;\equiv\; 1 - \frac{\tanh u}{u} : [0,\infty) \to [0,1)\,, \qquad
\zeta(u) \;\equiv\; u\tanh u : [0,\infty) \to [0,\infty)\,,
\end{equation}
and parameterize $F:[0,1]\to[0,1]$ and $G:[0,\infty)\to[0,1)$ via $\phi(u) \equiv \tanh^2 u$:
\begin{equation}
F\bigl(\psi(u)\bigr) \;\equiv\; \tanh^2 u\,, \qquad
G\bigl(\zeta(u)\bigr) \;\equiv\; \tanh^2 u\,,
\label{eq:FG_def}
\end{equation}
extended continuously by $F(0)=G(0)=0$ and $F(1)=\lim_{z\to\infty}G(z)=1$.
The concavity properties of $F$ and $G$ (and the dual convexity lemmas below) follow from elementary hyperbolic-harmonic positivity identities in $t = 2u > 0$, whose complete self-contained proofs are collected in Appendix~\ref{app:identities}.

\begin{lemma}[Strict concavity of $F(s)$]
\label{lem:F_concave}
$F:[0,1]\to[0,1]$ is strictly increasing and strictly concave on $(0,1)$, with $F'(0^+) = 3$ and $F'(1^-) = 0$.
Consequently, $s < F(s) < \min(1, 3s)$ for every $s \in (0,1)$.
\end{lemma}

\begin{lemma}[Strict concavity of $G(z)$]
\label{lem:G_concave}
$G:[0,\infty)\to[0,1)$ is strictly increasing and strictly concave on $(0,\infty)$, with $G'(0^+) = 1$ and $\lim_{z\to\infty}G'(z) = 0$.
Consequently, $G(z) < \min(1, z)$ for all $z > 0$.
\end{lemma}

\begin{theorem}[Marginal concave upper envelopes for thermal QFI]
\label{thm:marginal}
For any Gibbs state $\rho_\beta$ ($\beta > 0$) and Hermitian observable $\hat{A}$ with $\Var_\beta(\hat{A}) > 0$:
\begin{enumerate}
\item[(i)] Using $(\Var_\beta, \chi_A)$,
\begin{equation}
\Var_Q(\hat{A}) \;\le\; \frac{1}{4}\Fq(\rho_\beta,\hat{A}) \;\le\; \Var_\beta(\hat{A})\,F(s_A) \;\le\; \min\bigl\{\Var_\beta(\hat{A}),\; 3\Var_Q(\hat{A})\bigr\}\,.
\label{eq:thm1_F}
\end{equation}
\item[(ii)] Using $(\Var_\beta, \langle[\hat{A},[\hat{H},\hat{A}]]\rangle_\beta)$ without $\chi_A$,
\begin{equation}
\frac{1}{4}\Fq(\rho_\beta,\hat{A}) \;\le\; \Var_\beta(\hat{A})\,G(z_A) \;\le\; \min\!\left\{\Var_\beta(\hat{A}),\; \frac{\beta}{4}\langle[\hat{A},[\hat{H},\hat{A}]]\rangle_\beta\right\}.
\label{eq:thm1_G}
\end{equation}
\end{enumerate}
Both inequalities extend by continuity to $\Var_\beta(\hat{A}) = 0$ (where all terms vanish).
In every Gibbs state, $F(s_A) \le G(z_A)$ (Theorem~\ref{thm:joint}(a)), so $F$ always dominates when $\chi_A$ is known, while $G$ provides the sharp susceptibility-free ceiling.
Equality holds in $\frac{1}{4}\Fq = \Var_\beta F(s_A)$ (or $\Var_\beta G(z_A)$) iff $\{w_{nm}\}$ is supported on a single Bohr frequency $|E_m - E_n| = \hbar\omega_0 \ge 0$.
Moreover, the perspective $v\,F(1 - c/v)$ is jointly concave on $\{(v,c): v > 0,\, 0 \le c \le v\}$ and degree-$1$ homogeneous, hence superadditive over quadrature pairs: $v_c F(1 - c_c/v_c) + v_s F(1 - c_s/v_s) \le (v_c + v_s) F\bigl(1 - (c_c + c_s)/(v_c + v_s)\bigr)$ (the analogous property for $v\,G(b/v)$ is recorded in Proposition~\ref{prop:perspective}).
\end{theorem}

\begin{proof}
Since $\phi_A = \mathbb{E}[F(\psi(u))] = \mathbb{E}[G(\zeta(u))]$, Jensen's inequality with Lemmas~\ref{lem:F_concave} and~\ref{lem:G_concave} yields $\phi_A \le F(s_A)$ and $\phi_A \le G(z_A)$ with single-frequency equality; $F(s) \ge s$ recovers $\phi_A \ge s_A$~\cite{Frerot2016}.
Joint concavity and superadditivity of $v\,F(1 - c/v)$ follow from Lemma~\ref{lem:F_concave} via the perspective construction.
\end{proof}

\begin{figure}[tbp]
\centering
\includegraphics[width=0.98\textwidth]{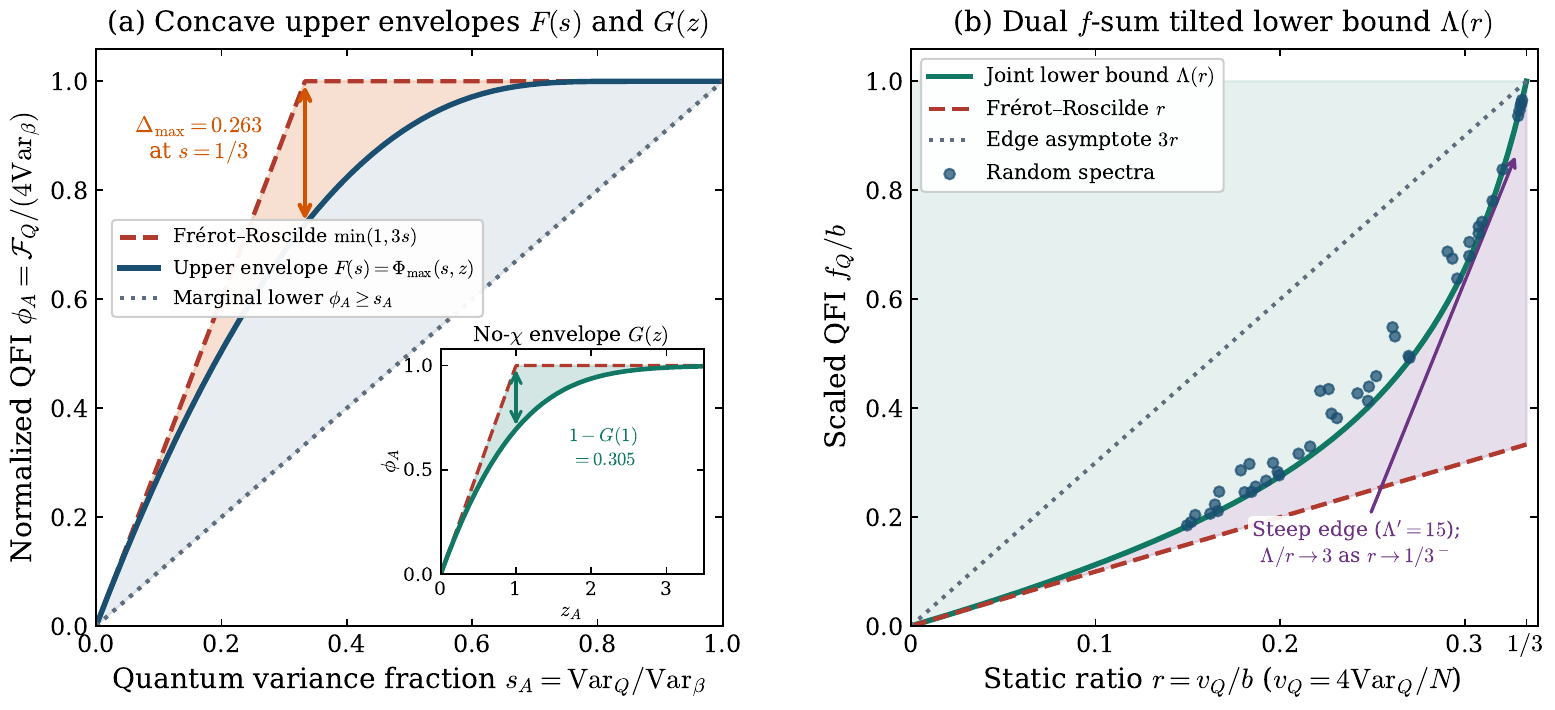}
\caption{Static-correlator envelopes for thermal QFI (Theorems~\ref{thm:marginal} and~\ref{thm:joint}).
(a) Normalized upper envelope $F(s) = \Phi_{\max}(s,z)$ versus $s_A = \Var_Q/\Var_\beta$, reducing the Fr\'erot--Roscilde ceiling $\min(1,3s)$ by up to $\Delta_{\max} = 0.263$ at $s = 1/3$. Inset: susceptibility-free envelope $G(z)$ reducing $\min(1,z)$ by up to $0.305$ at $z=1$.
(b) Dual $f$-sum-tilted lower kernel $\Lambda(r)$ versus $r = v_Q/b$ ($v_Q = 4\Var_Q/N$), illustrating both the improvement over $r$ and the steep slope $\Lambda'(1/3^-) = 15$ near the upper domain edge; circles show $45$ synthetic four-point discrete spectra supported on $\{0, u_1, u_2, u_3\}$ with $\ln u_j \sim \mathrm{Unif}[-1.5, 1.8]$ and uniform $\mathrm{Dirichlet}(1,1,1,1)$ weights.}
\label{fig:envelopes}
\end{figure}

Two reference frequencies recur below [Fig.~\ref{fig:envelopes}(a)]: the Fr\'erot--Roscilde corner $u_{\mathrm{FR}} \approx 1.288$ solving $\psi(u_{\mathrm{FR}}) = 1/3$, where $F(1/3) = \tanh^2 u_{\mathrm{FR}} \approx 0.737$ lowers $\min(1,3s_A)$ by $\Delta_{\max} \approx 0.263$; and $u_1 \approx 1.200$ solving $\zeta(u_1) = 1$, where $G(1) \approx 0.695$ lowers $\min(1,z_A)$ by $0.305$.

\subsection{Joint three-correlator moment problem, cutoff tightening, and dual tilted bounds}

We recall Falk and Bruch's convexity property~\cite{Falk1969} and introduce the dual $f$-sum-tilted lower kernel $\Lambda(r)$, setting
\begin{equation}
\xi(u) \;\equiv\; \frac{\psi(u)}{\zeta(u)} \;=\; \frac{1 - (\tanh u)/u}{u\tanh u} : (0,\infty) \to \left(0, \tfrac{1}{3}\right),
\qquad
\eta(u) \;\equiv\; \frac{\tanh u}{u} : (0,\infty) \to (0, 1)\,,
\end{equation}
and defining $\Lambda:[0, \tfrac{1}{3}] \to [0, 1]$ parametrically by
\begin{equation}
\Lambda\bigl(\xi(u)\bigr) \;\equiv\; \eta(u) \;=\; \frac{\tanh u}{u} \qquad (u > 0)\,,
\label{eq:Lambda_def}
\end{equation}
extended continuously by $\Lambda(0) = 0$ and $\Lambda(\tfrac{1}{3}) = 1$.

\begin{lemma}[Strict convexity of the Falk--Bruch envelope]
\label{lem:FB_convex}
Define $h_{\mathrm{FB}}:[0,\infty)\to(0,1]$ parametrically by $h_{\mathrm{FB}}(\zeta(u)) \equiv (\tanh u)/u$ for $u > 0$, with $h_{\mathrm{FB}}(0) = 1$.
Then $h_{\mathrm{FB}}'(z) < 0$ and $h_{\mathrm{FB}}''(z) > 0$ for all $z > 0$.
\end{lemma}

\begin{lemma}[Strict convexity of the joint lower kernel $\Lambda(r)$]
\label{lem:Lambda_convex}
$\Lambda:[0,\tfrac{1}{3}]\to[0,1]$ is strictly increasing and strictly convex on $(0,\tfrac{1}{3})$, with $\Lambda'(0^+) = 1$, $\Lambda'(\tfrac{1}{3}^-) = 15$, and $\Lambda''(\tfrac{1}{3}^-) = \frac{2880}{7}$.
In particular, $r < \Lambda(r) < 3r$ on $(0,\tfrac{1}{3})$, with $\Lambda(r)/r \to 3$ as $r \to \tfrac{1}{3}^-$.
\end{lemma}

Both Lemmas~\ref{lem:FB_convex} and~\ref{lem:Lambda_convex} (together with Lemmas~\ref{lem:F_concave}--\ref{lem:G_concave} and the torsion monotonicity of $R(z) = G''(z)/h_{\mathrm{FB}}''(z)$ used in Proposition~\ref{prop:cutoff}) are proved in Appendix~\ref{app:identities} by expressing the required derivative numerators as finite combinations of hyperbolic harmonics in $t = 2u$ whose Taylor coefficients are non-negative to all orders.

\begin{theorem}[Joint static-correlator envelopes and dual tilted-measure bounds]
\label{thm:joint}
Let $\rho_\beta$ be a Gibbs state and $\hat{A}$ a Hermitian observable with finite intensive correlators $(v, c, b)$ in Eq.~\eqref{eq:intensive_defs} and $v_Q = v - c$.
For nondegenerate inputs ($v > c > 0$, $b > 0$), the following hold, and all inequalities extend continuously to degenerate boundary cases ($v = c$ or $b = 0$, such as commuting observables, or an individual vanishing quadrature $\hat{A}_s(\pi) = 0$ whose own contribution obeys $v_s = c_s = b_s = f_{Q,s} = 0$ while the summed $f_Q = f_{Q,c} + f_{Q,s}$ is determined by $\hat{A}_c$); in particular, when $v = c > 0$ one necessarily has $b = 0$ (making $r = v_Q/b = 0/0$ indeterminate), and $L(v_Q, b)$ extends continuously to $0$ along the feasible wedge $0 \le v_Q \le b/3$ because $0 \le L(v_Q, b) \le 3v_Q$:
\begin{enumerate}
\item[(a)] \emph{Cutoff-free joint upper supremum equals $F(s_A)$:} Every Gibbs state obeys the Falk--Bruch condition $z_A \ge \zeta(\psi^{-1}(s_A))$, equivalently $F(s_A) \le G(z_A)$. Over all probability measures on $[0,\infty)$ matching $(\mathbb{E}[\psi], \mathbb{E}[\zeta]) = (s, z)$ with $0 < s < 1$ and $z \ge \zeta(\psi^{-1}(s))$,
\begin{equation}
\Phi_{\max}(s, z) \;\equiv\; \sup_{\substack{\mathbb{E}[\psi]=s \\ \mathbb{E}[\zeta]=z}} \mathbb{E}\bigl[\tanh^2 u\bigr] \;=\; F(s)\,.
\label{eq:Phimax_collapse}
\end{equation}
Thus, once $v$ and $c$ are known and no spectral cutoff is imposed, $b$ adds nothing to the upper bound on $f_Q$; whenever $z > \zeta(\psi^{-1}(s))$, the supremum is approached by a vanishing-weight spike at $u \to \infty$ and is unattained on $[0,\infty)$.

\item[(b)] \emph{Susceptibility-tilted variance-free upper bound:} Eliminating $v$ gives
\begin{equation}
f_Q(\rho_\beta, \hat{A}) \;\le\; v\,F(s_A) \;\le\; v\,G\!\left(\frac{b}{v}\right) \;\le\; H(b, c) \;\equiv\; \sqrt{bc}\,\tanh\!\sqrt{\frac{b}{c}} \;=\; \frac{bc}{v_{\mathrm{FB}}(b,c)} \;\le\; b\,,
\label{eq:GFB_chain}
\end{equation}
where $v_{\mathrm{FB}}(b,c) = \sqrt{bc}\coth\sqrt{b/c}$ is the Falk--Bruch variance ceiling~\cite{Falk1969}.
Equality holds in $f_Q \le H(b,c)$ iff $\{w_{nm}\}$ is supported on a single nonzero Bohr frequency $\omega_0 > 0$.
Moreover, $H(b,c)$ is strictly increasing in both arguments, jointly concave, and degree-$1$ homogeneous, hence superadditive over quadrature pairs: $H(b_c, c_c) + H(b_s, c_s) \le H(b_c + b_s,\, c_c + c_s)$.

\item[(c)] \emph{$f$-sum-tilted quantum-variance lower bound:} With $v_Q = 4\Var_Q(\hat{A})/N = v - c$ and $r = v_Q/b \in (0, \tfrac{1}{3})$,
\begin{equation}
v_Q \;<\; L(v_Q, b) \;\equiv\; b\,\Lambda\!\left(\frac{v_Q}{b}\right) \;=\; b\,\frac{\tanh u_0}{u_0} \;\le\; f_Q(\rho_\beta, \hat{A})\,,
\label{eq:joint_lower}
\end{equation}
where $u_0 > 0$ uniquely solves $\xi(u_0) = v_Q/b = s_A/z_A$.
Because $L(v_Q, b)$ depends on $(v, c)$ solely through their difference $v_Q = v - c$, it is invariant under classical zero-frequency ($u = 0$) variance contributions.
Equality holds iff $\{w_{nm}\}$ is supported on at most two frequencies $\{0, \omega_0\}$, and $\Phi_{\min}(s, z) \equiv z\,\Lambda(s/z)$ is the exact minimum of $\mathbb{E}[\tanh^2 u]$ over all spectral measures matching $(s, z)$.
The perspective $L(v_Q, b)$ is strictly increasing in $v_Q$ ($\partial_{v_Q} L = \Lambda'(r) > 0$), strictly decreasing in $b$ ($\partial_b L = \Lambda(r) - r\Lambda'(r) < 0$), jointly convex, and degree-$1$ homogeneous, hence subadditive over quadrature pairs:
\begin{equation}
L(v_{Q,c} + v_{Q,s},\, b_c + b_s) \;\le\; L(v_{Q,c}, b_c) + L(v_{Q,s}, b_s) \;\le\; f_{Q,c} + f_{Q,s}\,.
\label{eq:L_subadd}
\end{equation}
Consequently, evaluating $[L, vF]$ on summed quadrature inputs preserves rigor even without translation invariance; on any translation-invariant periodic lattice, either $(v_c, c_c, b_c) = (v_s, c_s, b_s)$ (for $2\mathbf{q} \not\equiv \mathbf{0} \pmod{2\pi}$) or $\hat{A}_s \equiv 0$ (for $2\mathbf{q} \equiv \mathbf{0} \pmod{2\pi}$), so exact equality holds with zero slack in both Eq.~\eqref{eq:L_subadd} and the quadrature superadditivity of $vF$, $vG$, and $H$.
\end{enumerate}
\end{theorem}

\begin{proof}
\emph{Part~(a).} Lemma~\ref{lem:FB_convex} gives $1 - s_A = \mathbb{E}[h_{\mathrm{FB}}(\zeta(u))] \ge h_{\mathrm{FB}}(z_A)$, so $u_s \equiv \psi^{-1}(s_A) \le \zeta^{-1}(z_A) \equiv u_z$ and $F(s_A) \le G(z_A)$.
For any feasible $(s, z)$ with $z > \zeta(u_s)$ and small $\epsilon > 0$, choosing $u_1(\epsilon) < u_s < u_2(\epsilon)$ so $\nu_\epsilon = (1-\epsilon)\delta_{u_1(\epsilon)} + \epsilon\delta_{u_2(\epsilon)}$ matches $(s, z)$ gives $u_2(\epsilon) \sim [z - \zeta(u_s)]/\epsilon \to \infty$, $u_1(\epsilon) \to u_s$, and $\mathbb{E}_{\nu_\epsilon}[\tanh^2 u] \to F(s)$.
By strict concavity of $F$, attainment requires $\delta_{u_s}$, which has $\mathbb{E}[\zeta] = \zeta(u_s) < z$.

\emph{Part~(b).} Using Falk and Bruch's susceptibility-tilted weights~\cite{Falk1969}, $\mu_{nm} \equiv v\,w_{nm}(\tanh u_{nm})/u_{nm} \ge 0$, one has $\sum \mu_{nm} = c$, $\sum u_{nm}^2\mu_{nm} = b$, and $\sum (u_{nm}\tanh u_{nm})\mu_{nm} = f_Q$.
With $\tilde{\mu}_{nm} = \mu_{nm}/c$ and $\phi_H(x) \equiv \sqrt{x}\tanh\sqrt{x}$ (replacing $u\coth u$ in Falk--Bruch by $u\tanh u$), we have $\phi_H'(t^2) = (\tanh t)/(2t) + \frac{1}{2}\sech^2 t > 0$ and $\frac{d}{dt}\phi_H'(t^2) = (t\sech^2 t - \tanh t)/(2t^2) - \sech^2 t\tanh t < 0$.
Jensen's inequality yields $f_Q/c \le \phi_H(b/c)$, i.e.\ $f_Q \le H(b,c) = bc/v_{\mathrm{FB}}(b,c) < b$, with equality iff $u_{nm}^2$ is a.s.\ constant.
Concavity and superadditivity follow from perspective homogeneity; finally, $c/v \ge h_{\mathrm{FB}}(b/v) = (\tanh u_z)/u_z = b/(v u_z^2)$ implies $u_z \ge \sqrt{b/c}$, and since $(\tanh u)/u$ is strictly decreasing on $(0,\infty)$, the identity $v\,G(b/v) = v\tanh^2 u_z = b\,(\tanh u_z)/u_z$ immediately gives $v\,G(b/v) \le b\,(\tanh\sqrt{b/c})/\sqrt{b/c} = H(b,c)$.

\emph{Part~(c).} Defining the dual $f$-sum-tilted weights $\nu_{nm} \equiv v\,w_{nm}\,u_{nm}\tanh u_{nm} \ge 0$ gives $\sum \nu_{nm} = b$, $\sum \xi(u_{nm})\nu_{nm} = v_Q$, and $\sum \eta(u_{nm})\nu_{nm} = f_Q$.
Jensen's inequality with Lemma~\ref{lem:Lambda_convex} yields $f_Q/b = \mathbb{E}_{\tilde{\nu}}[\Lambda(\xi(u))] \ge \Lambda(v_Q/b)$, with equality iff $\{w_{nm}\}$ is supported on $\{0, u_0\}$.
Since $\xi(u_0) = s/z \le \xi(u_s)$ gives $u_0 \ge u_s$ and $\theta_0 \equiv s/\psi(u_0) = z/\zeta(u_0) \in (0,1]$, $(1-\theta_0)\delta_0 + \theta_0\delta_{u_0}$ attains $\Phi_{\min}(s,z) = z\Lambda(s/z)$.
Monotonicity, convexity, and subadditivity follow from the perspective representation $L(v_Q,b)=b\Lambda(v_Q/b)$.
On a translation-invariant periodic lattice with $2\mathbf{q}\not\equiv\mathbf{0}\pmod{2\pi}$, momentum conservation gives $\langle e^{\tau\hat{H}}\hat{S}_{\mathbf{q}}^z e^{-\tau\hat{H}}\hat{S}_{\mathbf{q}}^z\rangle_\beta = 0$ for all $\tau\in[0,\beta]$ (where $\hat{S}_{\mathbf{q}}^z = \hat{A}_c + i\hat{A}_s$), whose real part enforces identical static correlators for $\hat{A}_c$ and $\hat{A}_s$, while for $2\mathbf{q}\equiv\mathbf{0}\pmod{2\pi}$ one has $\hat{A}_s\equiv 0$; in both cases degree-$1$ homogeneity yields exact equality.
\end{proof}

When a finite spectral cutoff $u \le u_{\max}$ is known, the vanishing-weight high-energy spike of Theorem~\ref{thm:joint}(a) is excluded and the joint upper bound tightens strictly.

\begin{proposition}[Cutoff-constrained joint upper and lower envelopes]
\label{prop:cutoff}
Fix $u_{\max} \in (0, \infty)$ and let $(s, z)$ lie in the convex hull of $\{(\psi(u), \zeta(u)) : u \in [0, u_{\max}]\}$ with $0 < z < \zeta(u_{\max})$.
Over all probability measures $\{w_{nm}\}$ on $[0, u_{\max}]$ matching $(\mathbb{E}[\psi], \mathbb{E}[\zeta]) = (s, z)$:
(i)~the exact maximum of $\phi_A = \mathbb{E}[\tanh^2 u]$ is uniquely attained by the two-point measure $\nu^* = (1 - \theta)\delta_{u_*} + \theta\delta_{u_{\max}}$,
\begin{equation}
\Phi_{\max}(s, z; u_{\max}) \;=\; (1 - \theta)\tanh^2 u_* + \theta\tanh^2 u_{\max}\,,
\label{eq:Phimax_cutoff}
\end{equation}
where $u_* \in [0, u_{\max})$ is the unique root of the strictly decreasing chord-slope equation
\begin{equation}
\frac{\psi(u_{\max}) - \psi(u_*)}{\zeta(u_{\max}) - \zeta(u_*)} \;=\; \frac{\psi(u_{\max}) - s}{\zeta(u_{\max}) - z}\,,
\qquad
\theta \;=\; \frac{z - \zeta(u_*)}{\zeta(u_{\max}) - \zeta(u_*)} \;\in\; [0, 1)\,,
\label{eq:cutoff_root}
\end{equation}
with $\Phi_{\max}(s, z; u_{\max}) < F(s)$ strictly whenever $\theta > 0$ (equivalently $z > \zeta(\psi^{-1}(s))$) and $\Phi_{\max}(s, z; u_{\max}) \to F(s)$ as $u_{\max} \to \infty$;
and (ii)~the exact minimum of $\phi_A$ is unchanged by the cutoff, $\Phi_{\min}(s, z; u_{\max}) = \Phi_{\min}(s, z) = z\,\Lambda(s/z)$ (Theorem~\ref{thm:joint}(c)).
\end{proposition}

\begin{proof}
Parameterize the moment curve by $z = \zeta(u) \in [0, z_{\max}]$ ($z_{\max}=\zeta(u_{\max})$), so $\psi(u) = 1 - h_{\mathrm{FB}}(z)$ and $\tanh^2 u = G(z)$.
For part~(i), strict convexity of $h_{\mathrm{FB}}$ (Lemma~\ref{lem:FB_convex}) makes the chord slope strictly decreasing on $[0, u_{\max})$, giving a unique $(u_*, \theta) \in [0, u_{\max})\times[0,1)$.
For $u_* = 0$, the feasibility boundary forces support on $\{0, u_{\max}\}$.
For $u_* \in (0, u_{\max})$, strict convexity of $h_{\mathrm{FB}}$ gives a unique affine function $\ell(s', z') = \alpha_0 + \alpha_h(1 - s') + \alpha_z z'$ such that $\Delta(z) \equiv G(z) - \ell(1 - h_{\mathrm{FB}}(z), z)$ obeys $\Delta(z_*) = \Delta'(z_*) = \Delta(z_{\max}) = 0$ ($z_* = \zeta(u_*)$).
Then $\Delta''(z) = h_{\mathrm{FB}}''(z)[R(z) - \alpha_h]$ where $R(z) \equiv G''(z)/h_{\mathrm{FB}}''(z)$ is strictly increasing on $(0,\infty)$ (proved completely in Appendix~\ref{app:identities} via exact evaluation of the leading Taylor coefficients $n \le 13$ and elementary polynomial factorizations for all $n \ge 15$).
By Rolle's theorem, $\Delta''$ changes sign once on $(z_*, z_{\max})$, forcing $\Delta(z) \le 0$ on $[0, z_{\max}]$ with equality iff $z \in \{z_*, z_{\max}\}$.
Taking $\mathbb{E}[\,\cdot\,]$ yields $\mathbb{E}[\tanh^2 u] \le \ell(s,z) = (1-\theta)\tanh^2 u_* + \theta\tanh^2 u_{\max}$, strictly below $F(s)$ for $\theta > 0$ by Lemma~\ref{lem:F_concave}.
As $u_{\max}\to\infty$ at fixed $(s,z)$, $\theta \le z/\zeta(u_{\max}) \to 0$ and $\psi(u_*)\to s$, giving $\Phi_{\max}(s,z;u_{\max}) \to F(s)$.

For part~(ii), because $z' \mapsto 1 - h_{\mathrm{FB}}(z')$ is strictly concave on $[0, z_{\max}]$ and vanishes at $z' = 0$, every point $(s, z)$ in the convex hull lies above the chord from $(0,0)$ to $(\psi(u_{\max}), \zeta(u_{\max}))$, giving $\xi(u_0) = s/z \ge \psi(u_{\max})/\zeta(u_{\max}) = \xi(u_{\max})$.
Since $\xi(u)$ is strictly decreasing, this forces $u_0 \le u_{\max}$, so the cutoff-free minimizing measure $(1 - \theta_0)\delta_0 + \theta_0\delta_{u_0}$ of Theorem~\ref{thm:joint}(c) is already supported on $[0, u_{\max}]$ and remains optimal (the boundary cases $z = 0$ and $z = \zeta(u_{\max})$ hold by continuity).
\end{proof}

\subsection{Moment-theory context, conditioning, and relation to prior bounds}

Four remarks place Theorems~\ref{thm:marginal}--\ref{thm:joint} and Proposition~\ref{prop:cutoff} (summarized in Table~\ref{tab:summary}) in mathematical and operational context.

\begin{remark}[Chebyshev--Markov--Krein moment theory]
\label{rem:moment_theory}
The extremal two-point measures $\{0, u_0\}$ of Theorem~\ref{thm:joint}(c) and $\{u_*, u_{\max}\}$ of Proposition~\ref{prop:cutoff} are the lower and upper principal representations of the moment system $\{1, \psi(u), \zeta(u)\}$ with target $\tanh^2 u$ in classical Chebyshev--Markov--Krein theory~\cite{Karlin1966,Krein1977}.
Similarly, Theorem~\ref{thm:joint}(b) parallels Falk and Bruch's susceptibility-tilted Jensen argument~\cite{Falk1969} with $u\coth u$ replaced by $u\tanh u$, yielding the identity $H(b,c) = bc/v_{\mathrm{FB}}(b,c)$.
General Chebyshev-system theorems presuppose rather than establish the sign-definiteness of transcendental determinants and curvatures; here Appendix~\ref{app:identities} verifies $F''<0$, $G''<0$, $\Lambda''>0$, and the monotonicity of $R(z) = G''/h_{\mathrm{FB}}''$ explicitly.
\end{remark}

\begin{remark}[Harris $1/12$ edge, conditioning of $L$, and noisy data]
\label{rem:conditioning}
The domain condition $r = v_Q/b < 1/3$ in Theorem~\ref{thm:joint}(c) is the classic $1/12$ inequality $\Var_Q(\hat{A}) \le \frac{\beta}{12}\langle[\hat{A},[\hat{H},\hat{A}]]\rangle_\beta$~\cite{Harris1967,Falk1969,Dyson1978}, strict whenever $[\hat{A},\hat{H}]\ne 0$.
Near this upper edge, $\Lambda(r)$ has steep slope $\Lambda'(\tfrac{1}{3}^-) = 15$ and curvature $\Lambda''(\tfrac{1}{3}^-) = \frac{2880}{7} \approx 411.4$ (Appendix~\ref{app:expansions}), so the ``up to $3\times$'' gain over $v_Q = 4\Var_Q/N$ occurs only very close to $r = 1/3$.
There, an absolute error $\delta r$ is amplified by up to $d\Lambda/dr \to 15$ in $L/b$, whereas the logarithmic sensitivities are $\partial\ln L/\partial\ln v_Q = r\Lambda'(r)/\Lambda(r) \to 5$ and $\partial\ln L/\partial\ln b = 1 - r\Lambda'(r)/\Lambda(r) \to -4$, so small relative errors in $v_Q$ and $b$ are amplified in $L$ by factors approaching $5$ and $4$, respectively.
In Monte Carlo or experimental data where statistical noise pushes an estimate to $r \ge 1/3$, clamping $L = b$ is unsafe for entanglement certification because $b$ is an upper bound on $f_Q$; instead, $L$ should be evaluated only when the joint confidence region for $(v_Q, b)$ lies strictly inside $0 < v_Q/b < 1/3$ (falling back to the unconditionally valid lower bound $v_Q$ if noise reaches $r \ge 1/3$). All QMC and ED estimates, jackknife replicates, and $2{,}000$ nonparametric bootstrap resamples reported below satisfy $r < 1/3$ strictly ($\max r < 0.319$ on all point estimates and jackknife replicates, and $\max r \le 0.3201$ across all bootstrap resamples).

Furthermore, because $L(v_Q, b)$ is jointly convex in $(v_Q, b)$ whereas $vF(1 - c/v)$ and $H(b, c)$ are jointly concave in their arguments, Jensen's inequality implies that finite-sample Monte Carlo noise produces a second-order plug-in bias in the \emph{unsafe} direction on both sides: $\mathbb{E}[L(\hat{v}_Q, \hat{b})] \ge L(v_Q, b)$ and $\mathbb{E}[\hat{v}F(1 - \hat{c}/\hat{v})] \le vF(1 - c/v)$.
In QMC applications, entanglement certification $f_Q > k$ is therefore a statistical statement free of analytic-continuation bias at a specified one-sided confidence level---computed via Student-$t_{B-1}$ quantiles (for $B = 24$ independent chains, $t_{23, 0.99} = 2.500$ for $99\%$ and $t_{23, 0.99865} = 3.361$ matching the Gaussian $3\sigma$ tail probability $p = 0.00135$) and cross-checked by nonparametric bootstrap percentiles---while plug-in curvature bias is audited via the leave-one-out jackknife bias estimator $\widehat{\mathrm{bias}}_{\mathrm{jack}} = (B - 1)(\bar{\theta}_{(\cdot)} - \hat{\theta})$ (which remains $\le 0.0075\sigma$ across all $2\mathrm{D}$ SSE QMC runs; Appendix~\ref{app:qmc}).
Finally, because $\partial_{v_Q} L > 0$ and $\partial_b L < 0$, replacing $b$ by an analytic upper bound $b_{\max}$ preserves rigor, whereas an analytic thermodynamic-limit lower bound would also require an analytic lower bound on $\Var_Q$; in Sections~\ref{sec:tfim}--\ref{sec:j1j2}, $L$ therefore acts as a static witness evaluated from exact, QMC, or ED statics.
\end{remark}

\begin{remark}[Fidelity-susceptibility bounds and combined prior baselines]
\label{rem:fidelity_and_prior}
For a Gibbs state perturbed by $\hat{H}(\lambda) = \hat{H} - \lambda\hat{S}$ with $\hat{S} = i[\hat{H},\hat{A}]$, one has $S_{nm} = i(E_n - E_m)A_{nm}$ (hence $S_{nn} = 0$), and the Bures fidelity susceptibility $\chi_F(\hat{S}) = \frac{1}{2}\sum_{E_n \ne E_m}\frac{(p_n-p_m)^2}{p_n+p_m}\frac{|S_{nm}|^2}{(E_n-E_m)^2}$ equals $\frac{1}{4}\Fq(\rho_\beta,\hat{A})$ identically.
By Petz monotone-metric ordering~\cite{Petz1996,Gibilisco2009,Tonchev2021,Brankov2012} (SLD $\le$ KMB applied to $\hat{S}$), this gives the $f$-sum upper bound $f_Q(\rho_\beta, \hat{A}) \le b$ (also denoted $\mathrm{UB}_1$ in Ref.~\cite{Meng2026}), while fidelity-susceptibility and non-commutative statistics lower bounds translate directly to $f_Q$:
\begin{itemize}
\item Brankov and Tonchev~\cite[Eq.~(43)]{Brankov2012} derived a fidelity-susceptibility lower bound that translates to
\begin{equation}
f_Q(\rho_\beta,\hat{A}) \;\ge\; b - \frac{\beta^3}{12 N}\,\bigl\langle\bigl[[\hat{S},\hat{H}],\hat{S}\bigr]\bigr\rangle_\beta\,, \qquad \hat{S} = i[\hat{H},\hat{A}]
\label{eq:BT_lower}
\end{equation}
(under $\{w_{nm}\}$, reflecting $\tanh u \ge u - \frac{1}{3}u^3$). Unlike $L$, Eq.~\eqref{eq:BT_lower} needs neither $\Var_\beta$ nor $\chi_A$, but requires a fourth-order commutator moment and becomes negative (vacuous) at low temperature ($u > \sqrt{3}$).
\item Holevo's non-commutative statistics inequality~\cite{Holevo1982}, restated in the integral-representation framework of Meng and Shi~\cite[Eq.~(12)]{Meng2026} (Cauchy--Schwarz $\mathbb{E}[u\tanh u]^2 \le \mathbb{E}[\tanh^2 u]\,\mathbb{E}[u^2]$), yields the positive lower bound
\begin{equation}
f_Q(\rho_\beta,\hat{A}) \;\ge\; \frac{b^2}{(\beta^2/N)\,\langle\hat{S}^2\rangle_\beta}\,,
\label{eq:MS_lower}
\end{equation}
which trades $\Var_Q$ for the variance $\langle\hat{S}^2\rangle_\beta$ of the commutator operator (a higher-order multi-body correlator in interacting lattice models, unlike the two-point correlators $v, c$ and single-bond energy $b$).
\end{itemize}
Quantitatively, at the exact $k = 1$ crossing temperature ($f_Q = 1.0000$) on our three $1\mathrm{D}$ benchmark chains, $L(v_Q, b)$ outperforms both Eqs.~\eqref{eq:BT_lower} and~\eqref{eq:MS_lower} while requiring only two-point static inputs $(v, c, b)$:
on the $1\mathrm{D}$ XX chain ($T = 0.4551\,J$), $L = 0.9746$ versus $v_Q = 0.5219$, Eq.~\eqref{eq:MS_lower} $= 0.9693$ ($k=1$ crossing $T = 0.4375\,J$ vs.\ $0.4409\,J$ for $L$, a $+0.8\%$ gain), and Eq.~\eqref{eq:BT_lower} $= -0.3325$ (vacuous, $\max_T = 0.452$);
on the $N = 12$ Heisenberg chain ($\alpha = 0$, $q = \pi$, $T = 0.5527\,J_1$), $L = 0.9515$ versus $v_Q = 0.4572$, Eq.~\eqref{eq:MS_lower} $= 0.9408$ ($T = 0.5183\,J_1$ vs.\ $0.5257\,J_1$, $+1.4\%$), and Eq.~\eqref{eq:BT_lower} $= 0.3209$ ($\max_T = 0.511 < 1$);
and at the $N = 12$ Majumdar--Ghosh point ($\alpha = 0.50$, $q = 5\pi/6$, $T = 0.3470\,J_1$), $L = 0.9240$ versus $v_Q = 0.5509$, Eq.~\eqref{eq:MS_lower} $= 0.9000$ ($T = 0.2801\,J_1$ vs.\ $0.3024\,J_1$, $+8.0\%$), and Eq.~\eqref{eq:BT_lower} $= -2.1504$ ($\max_T = 0.357 < 1$).

For $(b, c)$-only upper bounds, rather than comparing against any single weaker classical inequality, we construct here a strictly conservative composite baseline by taking the pointwise minimum of three published inequalities---Falk and Bruch's variance ceiling $v \le v_{\mathrm{FB}}(b,c)$~\cite{Falk1969,Leschke2021}, Fr\'erot and Roscilde's piecewise-linear upper bound $f_Q \le \min(v, 3v_Q)$~\cite{Frerot2016} [Eq.~\eqref{eq:FR_sandwich}], and the Petz/$f$-sum bound $f_Q \le b$~\cite{Petz1996,Brankov2012,Meng2026}:
\begin{equation}
B_{\mathrm{prior}}(b,c) \;\equiv\; \min\bigl\{v_{\mathrm{FB}}(b,c),\; 3\bigl(v_{\mathrm{FB}}(b,c) - c\bigr),\; b\bigr\}\,.
\label{eq:prior_bc}
\end{equation}
Because $B_{\mathrm{prior}}$ takes the pointwise minimum of all three classical ingredients, benchmarking $H(b,c)$ against $B_{\mathrm{prior}}$ is strictly more demanding than comparing against any single prior inequality (for example, in the $2\mathrm{D}$ Heisenberg AFM of Table~\ref{tab:models_AC}, $H$ expands the all-$T$ witness-free BZ by $+35.6\%$ over $B_{\mathrm{prior}}$ versus $+42.8\%$ over $\min(v_{\mathrm{FB}}, b)$, while in Table~\ref{tab:modelB} the strongest single prior bound $3(v_{\mathrm{FB}} - c_{\mathrm{Leb}})$ coincides with $B_{\mathrm{prior}}$ across all tabulated fields and $b_{\mathrm{rig}}$ alone is $10\text{--}60\%$ looser than Theorem~\ref{thm:tfim_cw}).
Setting $t = \sqrt{b/c}$ gives $H(b,c)/v_{\mathrm{FB}}(b,c) = \tanh^2 t < 1$, and $B_{\mathrm{prior}}/H > 1$ for all $t > 0$, peaking at $t = u_{\mathrm{FR}} \approx 1.288$ where $H$ is $26.3\%$ lower than $B_{\mathrm{prior}}$.
\end{remark}

\begin{remark}[Higher bosonic Matsubara frequencies as additional static QMC inputs]
\label{rem:matsubara}
In QMC, one can measure not only the zero-frequency susceptibility $c$, but also bosonic Matsubara susceptibilities $c_n \equiv \frac{4\kB T}{N}\chi_A(i\omega_n) = \frac{4\kB T}{N}\int_0^\beta e^{i\omega_n\tau}\langle e^{\tau\hat{H}}\delta\hat{A}e^{-\tau\hat{H}}\delta\hat{A}\rangle_\beta\,d\tau$ at $\omega_n = 2\pi n/\beta$ ($n \ge 1$).
Under the susceptibility-tilted measure $\tilde{\mu}$ of Theorem~\ref{thm:joint}(b) with $x = u^2$, these are Stieltjes moments $c_n/c = \chi_A(i\omega_n)/\chi_A(0) = \mathbb{E}_{\tilde{\mu}}[x/(x + \pi^2 n^2)]$, while the target admits the partial-fraction expansion
\begin{equation}
\frac{f_Q}{c} \;=\; \mathbb{E}_{\tilde{\mu}}\!\left[\sqrt{x}\tanh\sqrt{x}\right] \;=\; \sum_{m=0}^{\infty}\mathbb{E}_{\tilde{\mu}}\!\left[\frac{2x}{x + \pi^2(m + \tfrac{1}{2})^2}\right].
\label{eq:matsubara_pf}
\end{equation}
For $c > 0$, fixing $\mathbb{E}_{\nu}[x] = b/c < \infty$ together with $\mathbb{E}_{\nu}[x/(x + \pi^2 n^2)] = c_n/c$ ($n = 1, \dots, K$) over probability measures $\nu$ on $[0,\infty)$ (optionally adding $\mathbb{E}_{\nu}[\sqrt{x}\coth\sqrt{x}] = v/c$ when thermal variance is also known) generates a monotonically tightening hierarchy of envelopes $[L_K, U_K]$ (defined as $c$ times the infimum and supremum of $\mathbb{E}_{\nu}[\sqrt{x}\tanh\sqrt{x}]$) that converges to $f_Q$ as $K \to \infty$ without analytic continuation.
Indeed, any sequence of feasible probability measures $\nu_K$ on $[0,\infty)$ (in particular, $\nu_K$ chosen within $1/K$ of $L_K/c$ or $U_K/c$) is tight by Markov's inequality ($\nu_K([M,\infty)) \le (b/c)/M$), and every weak limit point $\nu_\infty$ is a probability measure on $[0,\infty)$ matching $\tilde{\mu}$ on all bounded continuous kernels $x/(x + \pi^2 n^2)$ ($n \ge 1$).
Because $x/(x + \kappa^2) = 1 - \kappa^2/(x + \kappa^2)$ and $\nu_\infty([0,\infty)) = \tilde{\mu}([0,\infty)) = 1$, the Stieltjes-difference function $D(\kappa) \equiv \int_0^\infty (x + \kappa^2)^{-1}\,d(\nu_\infty - \tilde{\mu})(x)$ vanishes at $\kappa_n = \pi n$ ($n \ge 1$).
Moreover, $|x + \kappa^2| \ge (\mathrm{Re}\,\kappa)^2 \ge 1$ for all $x \ge 0$ and $\mathrm{Re}\,\kappa \ge 1$ (writing $\kappa = a + i\eta$ with $a > 0$: if $|\eta| \le a$, then $x + a^2 - \eta^2 \ge a^2 - \eta^2 \ge 0$ so $|x + \kappa^2| \ge |\kappa^2| \ge a^2$; if $|\eta| > a$, then $|x + \kappa^2| \ge |\mathrm{Im}(x + \kappa^2)| = 2a|\eta| > 2a^2 > a^2$), so $D$ is bounded ($|D| \le 2$) and analytic on $\{\mathrm{Re}\,\kappa > 1\}$; under the conformal map $\sigma = (\kappa - 2)/\kappa$ onto the open unit disk $\mathbb{D}$, its pullback lies in $H^\infty(\mathbb{D})$ and vanishes at $\sigma_n = 1 - 2/(\pi n)$, whose divergence $\sum_{n=1}^\infty (1 - |\sigma_n|) = \sum_{n=1}^\infty 2/(\pi n) = \infty$ violates the Blaschke condition, forcing $D \equiv 0$ and hence $\nu_\infty = \tilde{\mu}$ by Stieltjes uniqueness.
Finally, since $\sqrt{x}\tanh\sqrt{x} \le \sqrt{x}$ satisfies $\int_{x > M} \sqrt{x}\tanh\sqrt{x}\,d\nu_K \le (b/c)M^{-1/2} \to 0$ uniformly in $K$, uniform integrability yields $\mathbb{E}_{\nu_K}[\sqrt{x}\tanh\sqrt{x}] \to \mathbb{E}_{\tilde{\mu}}[\sqrt{x}\tanh\sqrt{x}] = f_Q/c$, whence $L_K \uparrow f_Q$ and $U_K \downarrow f_Q$.

Operationally, for each $K$ the semi-infinite moment problem is solved to high precision by a column-generation linear program: adding an explicit vanishing-weight ray at $x \to \infty$ is mathematically equivalent to relaxing $\mathbb{E}_\nu[x] = b/c$ to $\mathbb{E}_\nu[x] \le b/c$ (an infinitesimal mass at $x \to \infty$ absorbs any excess in $\mathbb{E}[x]$ without altering $1$, $\sqrt{x}\coth\sqrt{x}$, $\sqrt{x}\tanh\sqrt{x}$, or $x/(x+\pi^2 n^2)$, which simultaneously explains why $K = 0$ with $v$ reproduces $vF$ while preserving Markov tightness), support nodes are refined via golden-section search on $[0, U_{\mathrm{tail}}]$, and dual reduced-cost non-negativity on $[U_{\mathrm{tail}}, \infty)$ is certified analytically from the asymptotic quadratic/linear coefficients.
When deployed on noisy QMC estimators $(\hat{v}, \hat{c}, \hat{v}_Q, \hat{b}, \{\hat{c}_n\}_{n=1}^K)$, formulating the LP directly in terms of the unnormalized positive measure $d\mu = c\,d\tilde{\mu}$ renders all moment constraints linear, so exact equalities are replaced by simultaneous confidence-box intervals ($\int 1\,d\mu \in [c^-, c^+]$, $\int \frac{x}{x+\pi^2 n^2}\,d\mu \in [c_n^-, c_n^+]$, $\int x\,d\mu \le b^+$, and optionally $\int \sqrt{x}\coth\sqrt{x}\,d\mu \in [v^-, v^+]$ together with the correlated quantum-variance row $\int(\sqrt{x}\coth\sqrt{x}-1)\,d\mu \in [v_Q^-, v_Q^+]$ preserving $\hat{v}$--$\hat{c}$ covariance).
We demonstrate both the noise-free convergence ($K = 0\text{--}4$ on the $1\mathrm{D}$ XX chain) and the dual-certified interval-constrained robust LP on real noisy $2\mathrm{D}$ $8\times 8$ SSE QMC data ($K = 0, 1, 2$) in Section~\ref{sec:modelC} [Tables~\ref{tab:matsubara_xx}--\ref{tab:matsubara_qmc} and Fig.~\ref{fig:spectral_matsubara}(b)].
\end{remark}

\begin{table}[tbp]
\centering
\small
\caption{Summary of static-correlator envelopes for intensive thermal QFI $f_Q = \Fq(\rho_\beta,\hat{A})/N$ in terms of $v = 4\Var_\beta/N$, $c = 4\kB T\chi_A/N$, $v_Q = 4\Var_Q/N = v-c$, and $b = \beta\langle[\hat{A},[\hat{H},\hat{A}]]\rangle_\beta/N$.}
\label{tab:summary}
\resizebox{\textwidth}{!}{%
\begin{tabular}{@{}llll@{}}
\toprule
Bound & Static inputs & Analytic expression & Extremal support of $\{w_{nm}\}$ \\
\midrule
Joint lower (Thm.~\ref{thm:joint}c, Prop.~\ref{prop:cutoff}) & $v_Q,\, b$ (or with $u_{\max}$) & $L(v_Q, b) = b\,\Lambda(v_Q/b) > v_Q$ & Two frequencies $\{0, \omega_0\}$ ($u_0 \le u_{\max}$) \\
Cutoff joint upper (Prop.~\ref{prop:cutoff}) & $v, c, b, u_{\max}$ & $v\,\Phi_{\max}(s, z; u_{\max}) < v\,F(s)$ & Two frequencies $\{u_*, u_{\max}\}$ \\
Cutoff-free upper (Thm.~\ref{thm:marginal},~\ref{thm:joint}a) & $v,\, c$ (or $v,c,b$) & $v\,F(1 - c/v) = v\,\Phi_{\max}(s,z)$ & Single $\omega_0 > 0$ (sup.\ if $z > \zeta(u_s)$) \\
Susceptibility-free upper (Thm.~\ref{thm:marginal}) & $v,\, b$ & $v\,G(b/v) < \min(v, b)$ & Single $\omega_0 > 0$ \\
Variance-free upper (Thm.~\ref{thm:joint}b) & $c,\, b$ & $H(b,c) = \sqrt{bc}\,\tanh\sqrt{b/c} = bc/v_{\mathrm{FB}}$ & Single $\omega_0 > 0$ \\
\bottomrule
\end{tabular}}
\end{table}

\section{Ferromagnetic Transverse-Field Ising Models: Curie--Weiss Ceiling and 2D QMC}
\label{sec:tfim}

Consider ferromagnetic transverse-field Ising models (FM TFIMs) on arbitrary finite simple graphs $\mathcal{G} = (V, E)$ with $N = |V|$ vertices, couplings $J_{ab} \ge 0$, and transverse field $\Gamma > 0$:
\begin{equation}
\hat{H}(\Gamma) \;=\; -\sum_{\{a,b\}\in E} J_{ab}\,\hat{\sigma}_a^z\hat{\sigma}_b^z - \Gamma\sum_{i=1}^N \hat{\sigma}_i^x\,,
\qquad
\hat{A} \;=\; \frac{1}{2}\sum_{i=1}^N \hat{\sigma}_i^z\,.
\label{eq:modelB_H}
\end{equation}
Define the maximum weighted degree $J_{\mathrm{eff}} \equiv \max_{a \in V} \sum_{b \in \mathcal{N}(a)} J_{ab}$.
For any graph of maximum degree $\Delta$ and $0 \le J_{ab} \le J$, $J_{\mathrm{eff}} \le \Delta J$; for the complete graph $K_N$ with Curie--Weiss/LMG couplings $J_{ab} = J_{\mathrm{CW}}/(N-1)$, $J_{\mathrm{eff}} = J_{\mathrm{CW}}$ for every $N \ge 2$.
Global spin-flip symmetry gives $\langle\hat{A}\rangle_\beta = 0$, and direct commutation gives $b(\beta) = \frac{\beta\Gamma}{N}\sum_{i=1}^N \langle\hat{\sigma}_i^x\rangle_\beta$.

Combining Suzuki's Trotter mapping~\cite{Suzuki1976} with Griffiths--Kelly--Sherman (GKS)~\cite{Griffiths1967,Kelly1968}, Ginibre~\cite{Ginibre1970}, and Lebowitz~\cite{Lebowitz1974} correlation inequalities yields standard paramagnetic bounds on $\langle\hat{\sigma}_i^x\rangle_\beta$ and $\chi_A$~\cite{Driessler1979,Crawford2010,Bjornberg2013}.
We record their explicit finite-graph uniform-degree form (proved in Appendix~\ref{app:lebowitz_cw}):

\begin{proposition}[Trotter--GKS--Lebowitz bounds for FM TFIMs]
\label{prop:lebowitz}
For the FM TFIM~\eqref{eq:modelB_H} on any finite simple graph $\mathcal{G}$ with maximum weighted degree $J_{\mathrm{eff}}$ and any $\beta, \Gamma > 0$:
\begin{enumerate}
\item[(a)] $\langle\hat{\sigma}_i^x\rangle_\beta \le \tanh(\beta\Gamma)$ at every vertex $i$, hence $b(\beta) \le b_{\mathrm{rig}}(\beta) \equiv \beta\Gamma\tanh(\beta\Gamma)$.
\item[(b)] Whenever $\Gamma > J_{\mathrm{eff}}\tanh(\beta\Gamma)$ (all $T > 0$ if $\Gamma \ge J_{\mathrm{eff}}$, and $\kB T > \Gamma/\artanh(\Gamma/J_{\mathrm{eff}})$ if $\Gamma < J_{\mathrm{eff}}$),
\begin{equation}
c(\beta) \;\le\; c_{\mathrm{Leb}}(\beta) \;\equiv\; \frac{\tanh(\beta\Gamma)}{\beta\bigl[\Gamma - J_{\mathrm{eff}}\tanh(\beta\Gamma)\bigr]}\,.
\label{eq:modelB_c_leb}
\end{equation}
\end{enumerate}
\end{proposition}

Inserting Proposition~\ref{prop:lebowitz} into Theorem~\ref{thm:joint}(b) yields a closed-form thermodynamic-limit witness ceiling across the entire bounded-weighted-degree class.

\begin{theorem}[Curie--Weiss ceiling for bounded-weighted-degree FM TFIMs]
\label{thm:tfim_cw}
For any FM TFIM~\eqref{eq:modelB_H} with maximum weighted degree $J_{\mathrm{eff}}$ and any $(\Gamma, T)$ in the paramagnetic domain $\Gamma > J_{\mathrm{eff}}\tanh(\beta\Gamma)$,
\begin{equation}
f_Q(\rho_\beta, \hat{A}) \;\le\; H\bigl(b_{\mathrm{rig}}(\beta),\, c_{\mathrm{Leb}}(\beta)\bigr) \;=\; \frac{\tanh(\beta\Gamma)}{\sqrt{1 - \frac{J_{\mathrm{eff}}}{\Gamma}\tanh(\beta\Gamma)}}\,\tanh\!\left(\beta\sqrt{\Gamma\bigl(\Gamma - J_{\mathrm{eff}}\tanh(\beta\Gamma)\bigr)}\right).
\label{eq:modelB_CW_exact}
\end{equation}
Furthermore, for the complete-graph Curie--Weiss/LMG model ($\mathcal{G} = K_N$, $J_{ab} = J_{\mathrm{eff}}/(N-1)$),
\begin{equation}
\lim_{N\to\infty} f_Q^{\mathrm{CW}}(N; J_{\mathrm{eff}}, \Gamma, T) \;=\; H\bigl(b_{\mathrm{rig}}(\beta),\, c_{\mathrm{Leb}}(\beta)\bigr)
\label{eq:cw_limit_exact}
\end{equation}
at every $(\Gamma, T)$ satisfying $\Gamma > J_{\mathrm{eff}}\tanh(\beta\Gamma)$.
\end{theorem}

The limit~\eqref{eq:cw_limit_exact} is proved rigorously in Appendix~\ref{app:lebowitz_cw} by decomposing $\hat{H}_N$ into irreducible spin-$S$ sectors, establishing exponential sector concentration around $S/N \to \frac{1}{2}\tanh(\beta\Gamma)$, and proving norm-resolvent convergence of the block Hamiltonians to the single-mode bosonic oscillator of frequency $\omega_{\mathrm{RPA}} = 2\sqrt{\Gamma(\Gamma - J_{\mathrm{eff}}\tanh(\beta\Gamma))}$ (consistent with algebraic mean-field fluctuation theory~\cite{Fannes1980,Goderis1989,Chayes2008}).
Thus Eq.~\eqref{eq:modelB_CW_exact} cannot be lowered uniformly over the bounded-weighted-degree graph class: its supremum is attained by the complete graph as $N \to \infty$, consistent with multi-sector exact diagonalization up to $N = 256$ at $\Gamma/J_{\mathrm{eff}} = 2$, where $(T_{\mathrm{RPA}} - T_N)N$ rises smoothly from $0.363$ ($N=16$) to $0.372$ ($N=256$), consistent with $O(1/N)$ convergence [Fig.~\ref{fig:td_models}(c)].

Two physical consequences follow immediately [Table~\ref{tab:modelB}, Fig.~\ref{fig:td_models}(b)]:
\begin{enumerate}
\item \emph{All-temperature ceilings for $k \ge 2$ and small-$\Gamma$ ordered phase:} When $\Gamma > J_{\mathrm{eff}}$, Eq.~\eqref{eq:modelB_CW_exact} holds down to $T = 0$ with limit $(1 - J_{\mathrm{eff}}/\Gamma)^{-1/2}$, excluding $(k+1)$-partite QFI witnessing at all $T \ge 0$ whenever $\Gamma > \frac{k^2}{k^2 - 1}J_{\mathrm{eff}}$ (e.g.\ $k \ge 2$ for $\Gamma > \frac{4}{3}J_{\mathrm{eff}}$).
Although Theorem~\ref{thm:tfim_cw} terminates at the mean-field boundary $\Gamma = J_{\mathrm{eff}}\tanh(\beta\Gamma)$ where $c_{\mathrm{Leb}}$ diverges, the susceptibility-free bound $f_Q(\rho_\beta, \hat{A}) \le b(\beta) \le b_{\mathrm{rig}}(\beta) = \beta\Gamma\tanh(\beta\Gamma)$ [Proposition~\ref{prop:lebowitz}(a)] remains strictly valid across the entire $(\Gamma, T)$ phase diagram, including inside the ferromagnetic ordered phase; consequently, even at small $\Gamma \ll J_{\mathrm{eff}}$ near the classical Ising limit, QFI witnessing ($f_Q > 1$) is rigorously excluded for all $\kB T > \Gamma/u_1 \approx 0.834\,\Gamma$ (with $f_Q \to 0$ as $\Gamma \to 0$).
\item \emph{Logarithmic strong-field decay:} For $\Gamma \gg J_{\mathrm{eff}}$, setting Eq.~\eqref{eq:modelB_CW_exact} to unity gives $4e^{-2\beta\Gamma} \approx J_{\mathrm{eff}}/(2\Gamma)$ and hence
\begin{equation}
\frac{\kB T_{\mathrm{excl}}}{\Gamma} \;\sim\; \frac{2}{\ln(8\Gamma/J_{\mathrm{eff}})} \;\longrightarrow\; 0 \qquad (\Gamma / J_{\mathrm{eff}} \to \infty)\,.
\label{eq:modelB_log}
\end{equation}
By contrast, even when given the same Lebowitz input $c_{\mathrm{Leb}}$, the composite prior baseline $B_{\mathrm{prior}}(b_{\mathrm{rig}}, c_{\mathrm{Leb}})$---which coincides with its strongest single ingredient $3(v_{\mathrm{FB}} - c_{\mathrm{Leb}})$ across all fields in Table~\ref{tab:modelB}---remains asymptotically linear ($\kB T_{\mathrm{excl}}/\Gamma \to 1/u_{\mathrm{FR}} \approx 0.777$), as does the $f$-sum bound $b_{\mathrm{rig}} = 1$ alone ($\to 1/u_1 \approx 0.834$, $10\text{--}60\%$ higher than Theorem~\ref{thm:tfim_cw}). As a susceptibility-input ablation inside our own envelope $H$, replacing $c_{\mathrm{Leb}}$ by the classical field-free Fisher bound $c_{\mathrm{Fish}} = (1 - \beta J_{\mathrm{eff}})^{-1}$~\cite{Fisher1967} (valid only for $\kB T > J_{\mathrm{eff}}$) also yields linear strong-field scaling ($\kB T_{\mathrm{excl}}/\Gamma \to 1/x_2 \approx 0.637$, where $x_2\tanh x_2 = u_1^2$), confirming that both the concave envelope $H$ and the quantum Lebowitz input $c_{\mathrm{Leb}}$ are required for the logarithmic decay~\eqref{eq:modelB_log}.
\end{enumerate}

Exact diagonalization on four finite topologies---a $1\mathrm{D}$ ring ($N=8$), a $3\times 3$ torus ($N=9$), a star graph ($N=6$), and a random weighted graph ($N=7$)---provides a finite-graph sanity check of Proposition~\ref{prop:lebowitz} and Theorem~\ref{thm:tfim_cw} with zero violations.
To quantify the gap between the uniform complete-graph ceiling and a sparse $2\mathrm{D}$ lattice, we run sign-free continuous-time SSE QMC~\cite{Sandvik2003} on the periodic $8\times 8$ square lattice ($N=64$, $J_{\mathrm{eff}}=4J$, $B = 24$ independent Markov chains totaling $240{,}000$ measurement sweeps per temperature; methods, equilibration diagnostics showing $\tau_{\mathrm{int}} \le 1.71$ sweeps on $8\times 8$ and $1.90$ on $12\times 12$, and $3\times 3$ ED validation in Appendix~\ref{app:qmc}).
Without analytic continuation, the static QMC bracket $[L, vF]$ pins the finite $8\times 8$ $k=1$ crossing between $T(L=1)$ and $T(vF=1)$ to within $0.8\text{--}1.7\%$ across $\Gamma/J_{\mathrm{eff}} \in [1.2, 3.0]$ [Table~\ref{tab:modelB} and Fig.~\ref{fig:td_models}(b)].
Notice that across all four fields in Table~\ref{tab:modelB}, the statistical uncertainty on $T(L=1)$ is $2.9\text{--}4.4\times$ larger (from unrounded uncertainties) than on $T(vF=1)$---most visibly at $\Gamma/J_{\mathrm{eff}}=3.0$, where $T(L=1) = 1.714(10)$ versus $T(vF=1) = 1.728(3)$ due to both the flatter crossing slope $|dL/dT|$ and error amplification by $\Lambda'(r)$: at the bracketing temperatures, $r = v_Q/b \in [0.292, 0.317]$ ($r \approx 0.315\text{--}0.317$, $\Lambda'(r) \approx 9.6\text{--}10.1$ at $\Gamma/J_{\mathrm{eff}}=1.2$; $r \approx 0.292\text{--}0.295$, $\Lambda'(r) \approx 6.2\text{--}6.5$ at $\Gamma/J_{\mathrm{eff}}=3.0$), directly illustrating Remark~\ref{rem:conditioning} and implying that matching $vF$'s statistical precision with $L$ requires roughly an order of magnitude more Monte Carlo samples.
Accounting for finite degrees of freedom ($\nu = B - 1 = 23$), adopting conservative one-sided Student-$t_{23}$ endpoints at the $99.865\%$ level matching the Gaussian $3\sigma$ tail probability ($t_{23, 0.99865} = 3.361$; Appendix~\ref{app:qmc}) widens the $8\times 8$ brackets only to $2.6\text{--}3.5\%$---e.g.\ $[0.8095, 0.8389]$ at $\Gamma/J_{\mathrm{eff}}=1.2$ (nonparametric $10{,}000$-sample bootstrap percentile $[0.8104, 0.8385]$) and $[1.6803, 1.7383]$ at $\Gamma/J_{\mathrm{eff}}=3.0$ (bootstrap $[1.6665, 1.7381]$)---all cleanly below Theorem~\ref{thm:tfim_cw} with negligible jackknife curvature bias ($\le 0.0061\sigma$).
Furthermore, an independent third-point midpoint SSE check at $T_{\mathrm{mid}} = \frac{1}{2}(T_{\mathrm{lo}} + T_{\mathrm{hi}})$ across all four fields finds both second differences consistent with zero within $2\sigma$ ($|d^2(vF)| \le 1.95\sigma$, quadratic crossing shift $|\Delta T_{\mathrm{quad}}(vF)| \le 0.0043\,J_{\mathrm{eff}}$; $d^2(L)$ fluctuates in sign from $-1.96\sigma$ to $+0.46\sigma$), while exact Curie--Weiss and $1\mathrm{D}$ $N=8$ ring benchmarks indicate physical curvature shifts $\lesssim 10^{-3}\,J_{\mathrm{eff}}$ (well below statistical error), and the discrete endpoints $T_{\mathrm{lo}}, T_{\mathrm{hi}}$ directly certify $L > 1$ and $vF < 1$ without interpolation (Appendix~\ref{app:qmc}).
The $8\times 8$ square-lattice transition lies $2.2\text{--}8.8\%$ below Theorem~\ref{thm:tfim_cw} across this range (shrinking as $\Gamma/J_{\mathrm{eff}}$ increases; a single-point $12\times 12$ finite-size check at $\Gamma/J_{\mathrm{eff}}=1.2$, $T/J_{\mathrm{eff}}=0.832$ shifts $vF$ by $0.16\%$, within $1\sigma$), whereas closer to the $2\mathrm{D}$ quantum critical point $\Gamma_c/J_{\mathrm{eff}} \approx 0.761$ the gap widens toward $T_c^{\mathrm{MF}}$.

\begin{table}[tbp]
\centering
\small
\caption{Rigorous $k=1$ witness-exclusion thresholds $\kB T_{\mathrm{excl}}/J_{\mathrm{eff}}$ (and $\kB T_{\mathrm{excl}}/\Gamma$ in col.~3) for bounded-weighted-degree FM TFIMs, comparing Theorem~\ref{thm:tfim_cw} [$H(b_{\mathrm{rig}}, c_{\mathrm{Leb}})$, attained in the $N\to\infty$ CW/LMG limit] against the composite prior baseline $B_{\mathrm{prior}}(b_{\mathrm{rig}}, c_{\mathrm{Leb}})$ [Eq.~\eqref{eq:prior_bc}; identical across all rows to its strongest single constituent $3(v_{\mathrm{FB}} - c_{\mathrm{Leb}})$, whereas $b_{\mathrm{rig}}$ alone gives $\kB T_{\mathrm{excl}}/\Gamma = 1/u_1 \approx 0.834$ and $v_{\mathrm{FB}}(b_{\mathrm{rig}}, c_{\mathrm{Leb}}) > 1$ at all $T > 0$], a susceptibility-input ablation $H(b_{\mathrm{rig}}, c_{\mathrm{Fish}})$ (defined only for $\kB T > J_{\mathrm{eff}}$), and the finite-lattice $2\mathrm{D}$ $8\times 8$ SSE QMC bracket $[\kB T(L=1)/J_{\mathrm{eff}},\, \kB T(vF=1)/J_{\mathrm{eff}}]$ (with $1\sigma$ jackknife uncertainties).}
\label{tab:modelB}
\resizebox{\textwidth}{!}{%
\begin{tabular}{@{}ccccccc@{}}
\toprule
$\Gamma / J_{\mathrm{eff}}$ & Thm.~\ref{thm:tfim_cw} ($H$), $\frac{\kB T_{\mathrm{excl}}}{J_{\mathrm{eff}}}$ & $\frac{\kB T_{\mathrm{excl}}}{\Gamma}$ & $B_{\mathrm{prior}}$, $\frac{\kB T_{\mathrm{excl}}}{J_{\mathrm{eff}}}$ & Gain vs.\ $B_{\mathrm{prior}}$ & Ablation ($c_{\mathrm{Fish}}$), $\frac{\kB T_{\mathrm{excl}}}{J_{\mathrm{eff}}}$ & $2\mathrm{D}$ $8\times 8$ QMC $\frac{\kB T}{J_{\mathrm{eff}}}$ $[L=1,\, vF=1]$ \\
\midrule
$1.2$ & $\mathbf{0.9014}$ & $0.751$ & $0.9802$ & $-8.0\%$ & $1.0002$ & $[0.822(4),\, 0.8360(8)]$ \\
$1.5$ & $\mathbf{1.0592}$ & $0.706$ & $1.2135$ & $-12.7\%$ & $1.2015$ & $[0.990(3),\, 1.0015(9)]$ \\
$2.0$ & $\mathbf{1.3073}$ & $0.654$ & $1.6021$ & $-18.4\%$ & $1.5317$ & $[1.247(5),\, 1.2573(17)]$ \\
$3.0$ & $\mathbf{1.7670}$ & $0.589$ & $2.3790$ & $-25.7\%$ & $2.1823$ & $[1.714(10),\, 1.728(3)]$ \\
$5.0$ & $\mathbf{2.6042}$ & $0.521$ & $3.9323$ & $-33.8\%$ & $3.4690$ & --- \\
$10.0$ & $\mathbf{4.4720}$ & $0.447$ & $7.8150$ & $-42.8\%$ & $6.6653$ & --- \\
$50.0$ & $\mathbf{16.6200}$ & $0.332$ & $38.8750$ & $-57.2\%$ & $32.1595$ & --- \\
\bottomrule
\end{tabular}}
\end{table}

\section{Thermodynamic-Limit Bounds for Antiferromagnetic and XY Models}
\label{sec:td_models}

\subsection{Perspective scaling of \texorpdfstring{$v\,G(b/v)$}{vG(b/v)}}

When $\chi_A$ is unavailable, deploying $G(z)$ in the thermodynamic limit relies on the perspective $P(v,b) \equiv v\,G(b/v)$.

\begin{proposition}[Perspective monotonicity and closed-form $G$-threshold]
\label{prop:perspective}
For $v, b > 0$ with $z = b/v = u\tanh u$, $P(v,b) = v\,G(b/v)$ is strictly increasing in both arguments ($\partial_b P = G'(z) > 0$, $\partial_v P = G(z) - z G'(z) > 0$), jointly concave, and degree-$1$ homogeneous, hence superadditive over quadrature pairs: $P(v_c, b_c) + P(v_s, b_s) \le P(v_c + v_s,\, b_c + b_s)$.
For a sequence of collective spin observables with unscaled double-commutator density $\mathcal{B}_N(\beta) = b_N(\beta)/\beta \le \mathcal{B}_{\max} < \infty$:
\begin{enumerate}
\item[(i)] If $\lim_{N\to\infty} v_N = \infty$ (or along any subsequence with $v_{N_j} \to \infty$), then $v_N\,G(\beta \mathcal{B}_{\max}/v_N) \to \beta \mathcal{B}_{\max}$, recovering the linear threshold $\kB T_k^{(\mathrm{lin})} = \mathcal{B}_{\max}/k$.
\item[(ii)] If $\sup_N v_N \le v_{\max} < \infty$ with $v_{\max} > k$, solving $v_{\max}\,G(\beta \mathcal{B}_{\max}/v_{\max}) = k$ gives the closed-form ceiling
\begin{equation}
\kB T_k^{(G)} \;=\; \frac{\mathcal{B}_{\max}}{k\,\sqrt{v_{\max}/k}\,\artanh\!\bigl(\sqrt{k/v_{\max}}\bigr)} \;<\; \frac{\mathcal{B}_{\max}}{k}\,,
\label{eq:Tk_G_closed}
\end{equation}
strictly below the strongest prior susceptibility-free baseline $\min(v_{\max}, \beta \mathcal{B}_{\max})$.
\end{enumerate}
\end{proposition}

\begin{proof}
Monotonicity, concavity, and superadditivity follow from Lemma~\ref{lem:G_concave} and $G(0)=0$.
As $z\to 0^+$, $G(z) = z - \frac{1}{3}z^2 + O(z^3)$, giving (i).
Setting $\tanh^2 u_k = k/v_{\max}$ yields $u_k = \artanh\sqrt{k/v_{\max}}$ and $\beta_k \mathcal{B}_{\max}/v_{\max} = u_k\sqrt{k/v_{\max}}$, giving Eq.~\eqref{eq:Tk_G_closed}; $x\artanh(1/x) > 1$ for $x > 1$ ensures $\kB T_k^{(G)} < \mathcal{B}_{\max}/k$.
\end{proof}

\subsection{\texorpdfstring{$\mathbb{Z}^d$}{Zd} Heisenberg antiferromagnet: DLS bound and 2D SSE QMC benchmark}
\label{sec:modelA}

Consider the spin-$1/2$ Heisenberg antiferromagnet $\hat{H} = J\sum_{\langle i,j\rangle} \hat{\mathbf{S}}_i\cdot\hat{\mathbf{S}}_j$ ($J > 0$) on a periodic bipartite hypercubic lattice $(\mathbb{Z}/N_s\mathbb{Z})^d$ ($N = N_s^d$, even $N_s \ge 4$).
For any wavevector $\mathbf{q} \in (-\pi,\pi]^d \setminus \{\mathbf{Q}_{\mathrm{AF}}\}$ ($\mathbf{Q}_{\mathrm{AF}} = (\pi,\dots,\pi)$), set $\gamma_{\mathbf{q}} \equiv \frac{1}{d}\sum_{\alpha=1}^d \cos q_\alpha \in (-1, 1]$ and take the quadrature pair $\hat{A}_c(\mathbf{q}) = \sum_i \cos(\mathbf{q}\cdot\mathbf{r}_i)\hat{S}_i^z$, $\hat{A}_s(\mathbf{q}) = \sum_i \sin(\mathbf{q}\cdot\mathbf{r}_i)\hat{S}_i^z$ with summed QFI density $f_Q(\mathbf{q}, T) = [\Fq(\hat{A}_c) + \Fq(\hat{A}_s)]/N$.
For any $k$-producible state, applying the standard entanglement-depth bound~\cite{Hyllus2012,Toth2012} and Cauchy--Schwarz to each block gives $\Fq(\hat{A}_c) \le k\sum_i \cos^2(\mathbf{q}\cdot\mathbf{r}_i)$ and $\Fq(\hat{A}_s) \le k\sum_i \sin^2(\mathbf{q}\cdot\mathbf{r}_i)$, which sum to $kN$, so $f_Q(\mathbf{q}, T) \le k$ holds rigorously for every $k$-producible state.

By $SU(2)$ isotropy and Anderson's star bound $e_0 \ge -\frac{J}{4}(d+1)$~\cite{Anderson1951}, the summed double-commutator density obeys
\begin{equation}
b(\mathbf{q}, \beta) \;=\; \frac{4\beta}{3}(1 - \gamma_{\mathbf{q}})|e(T)| \;\le\; b_{\mathrm{And}}(\mathbf{q}, \beta) \;\equiv\; \frac{\beta J}{3}(d+1)(1 - \gamma_{\mathbf{q}})\,.
\label{eq:modelA_b}
\end{equation}
Meanwhile, the Dyson--Lieb--Simon (DLS) infrared bound~\cite{Dyson1978} (derived in our spin-$1/2$ conventions in Appendix~\ref{app:dls}) yields
\begin{equation}
c(\mathbf{q}, \beta) \;=\; 4\kB T\,\chi^{zz}(\mathbf{q}) \;\le\; c_{\mathrm{DLS}}(\mathbf{q}, \beta) \;\equiv\; \frac{2\kB T}{Jd(1 + \gamma_{\mathbf{q}})}\,.
\label{eq:modelA_DLS}
\end{equation}
Inserting Eqs.~\eqref{eq:modelA_b}--\eqref{eq:modelA_DLS} into Theorem~\ref{thm:joint}(b) (via quadrature superadditivity) cancels temperature from $\sqrt{b_{\mathrm{And}} c_{\mathrm{DLS}}}$, giving
\begin{equation}
f_Q(\mathbf{q}, T) \;\le\; M(\mathbf{q})\,\tanh\!\left(\frac{J}{\kB T}\sqrt{\frac{d(d+1)}{6}(1 - \gamma_{\mathbf{q}}^2)}\right),
\qquad
M(\mathbf{q}) \;\equiv\; \sqrt{\frac{2(d+1)}{3d}\,\frac{1 - \gamma_{\mathbf{q}}}{1 + \gamma_{\mathbf{q}}}}\,.
\label{eq:modelA_bound}
\end{equation}

As $T \to 0$, Eq.~\eqref{eq:modelA_bound} meets the classic ground-state structure-factor bound $4S^{zz}(\mathbf{q}) \le M(\mathbf{q})$ obtained by combining DLS, Falk--Bruch, and Anderson's energy bound~\cite{Dyson1978,Neves1986,Kennedy1988}.
Because $H(b_{\mathrm{And}}, c_{\mathrm{DLS}})$ never exceeds $M(\mathbf{q})$, the all-temperature witness-free Brillouin-zone (BZ) region $M(\mathbf{q}) \le 1$ ($\gamma_{\mathbf{q}} \ge (2-d)/(5d+2)$; $45.4\%$ in $d=1$, $50.0\%$ in $d=2$, and $55.0\%$ in $d=3$ in Table~\ref{tab:models_AC}) matches the $T=0$ bound directly, whereas the composite prior baseline $B_{\mathrm{prior}}(b_{\mathrm{And}}, c_{\mathrm{DLS}})$ suffers a finite-temperature overshoot up to $M(\mathbf{q})/\tanh u_{\mathrm{FR}} \approx 1.164\,M(\mathbf{q})$ at $t = u_{\mathrm{FR}}$ (restricting its all-$T$ zone to $36.9\%$ in $d=2$); as shown by QMC below, the true physical witness-free BZ region is substantially larger still.
For $M(\mathbf{q}) > k$, Eq.~\eqref{eq:modelA_bound} gives $\kB T_k^{(H)}(\mathbf{q})/J = \sqrt{\frac{d(d+1)}{6}(1-\gamma_{\mathbf{q}}^2)} / \artanh(k/M(\mathbf{q}))$ [Fig.~\ref{fig:td_models}(a)].

To calibrate how conservative $M(\mathbf{q})$ and Eq.~\eqref{eq:modelA_bound} are on the $2\mathrm{D}$ square lattice---and, more importantly, to decompose the slack between analytic inputs and the moment-space envelope---we perform high-precision continuous-time deterministic-loop SSE QMC~\cite{Sandvik1999} on the periodic $8\times 8$ lattice ($N=64$, $240{,}000$ measurement sweeps with $C_{4v}$ wavevector averaging; methods, equilibration diagnostics showing $\tau_{\mathrm{int}} \le 1.47$ sweeps, and $8$-site cube ED validation in Appendix~\ref{app:qmc}).
Table~\ref{tab:qmc_2d_heis} shows that the static QMC bracket $[L, vF]$ pins the finite $8\times 8$ QFI to within $1.0\text{--}3.5\%$ (relative width $(vF - L)/[\frac{1}{2}(L + vF)]$) at $T/J = 0.25$ and $8.2\text{--}14.9\%$ at $T/J = 0.50$ without analytic continuation.
Across the tested wavevectors at $T/J = 0.25$, the analytic DLS ceiling sits $1.48\text{--}1.62\times$ above the QMC-bracketed QFI ($1.49\text{--}1.59\times$ relative to bracket midpoints).
Crucially, comparing the ``QMC $H(b, c)$'' column of Table~\ref{tab:qmc_2d_heis} against both $[L, vF]$ and ``DLS $H$'' isolates the origin of this $1.48\text{--}1.62\times$ gap: when evaluated on the true QMC static inputs $(b, c)$, the variance-free moment envelope $H(b, c)$ sits only $1.6\text{--}3.6\%$ above $vF$ at $T/J = 0.25$ ($4.2\text{--}6.2\%$ at $T/J = 0.50$).
The remaining factor of $1.45\text{--}1.51\times$ at $T/J = 0.25$ ($1.38\text{--}1.41\times$ at $T/J = 0.50$) stems overwhelmingly from the conservatism of the analytic input bounds themselves---specifically $b_{\mathrm{And}}/b_{\mathrm{QMC}} = 1.122$ ($1.235$ at $T/J=0.50$) and $c_{\mathrm{DLS}}/c_{\mathrm{QMC}} = 1.88\text{--}2.05$ ($1.60\text{--}1.77$ at $T/J=0.50$)---rather than from looseness of the moment-space envelope $H(b, c)$ on a local Hamiltonian.
For context on the true $2\mathrm{D}$ witness-free BZ region, Table~\ref{tab:qmc_2d_heis} shows that along the analytic boundary $\gamma_{\mathbf{q}} = 0$ the $8\times 8$ QMC-bracketed $f_Q$ remains well below unity ($0.659\text{--}0.673$ at $T/J = 0.25$ and $0.593\text{--}0.664$ at $T/J = 0.50$), crossing $f_Q = 1$ only deeper inside the antiferromagnetic half of the BZ between $\gamma_{\mathbf{q}} = 0$ and $\gamma_{\mathbf{q}} = -1/2$.
Although the $2\mathrm{D}$ spin-$1/2$ Heisenberg correlation length exceeds $N_s = 8$ at $T/J = 0.25$, a single-temperature $16\times 16$ ($N=256$, commensurate with all four wavevector families including $(3\pi/4, 3\pi/4)$) SSE finite-size check at $T/J = 0.25$ (Appendix~\ref{app:qmc}) shows that while the energy per spin shifts from $-0.6684(2)\,J$ to $-0.66506(12)\,J$ and $c(3\pi/4, 3\pi/4)$ rises by $2.6\%$, the static QFI brackets $[L, vF]$ shift by at most $0.61\%$ across all four wavevectors (with $H(b,c)/vF = 1.018\text{--}1.041$), leaving the $1.48\text{--}1.62\times$ DLS conservatism ratio unchanged (midpoint ratios $1.49\text{--}1.58\times$ on $16\times 16$).

\begin{table}[tbp]
\centering
\small
\caption{High-precision finite-lattice $2\mathrm{D}$ $8\times 8$ square-lattice Heisenberg AFM loop-SSE QMC benchmark ($N=64$, $240{,}000$ measurement sweeps with $C_{4v}$ averaging; energy per spin $e = -0.6684(2)\,J$ at $T=0.25\,J$ and $-0.6071(3)\,J$ at $T=0.50\,J$), comparing the static QMC bracket $[L, vF]$ and the variance-free envelope $H(b, c)$ evaluated on the QMC inputs against the analytic DLS ceiling $H(b_{\mathrm{And}}, c_{\mathrm{DLS}})$ [Eq.~\eqref{eq:modelA_bound}] and its $T\to 0$ limit $M(\mathbf{q})$. Parentheses denote $1\sigma$ jackknife uncertainties.}
\label{tab:qmc_2d_heis}
\resizebox{\textwidth}{!}{%
\begin{tabular}{@{}lcccccccc@{}}
\toprule
$\mathbf{q}$ & $\gamma_{\mathbf{q}}$ & $T/J$ & QMC $v$ & QMC $c$ & QMC bracket $[L,\, vF]$ & QMC $H(b,c)$ & DLS $H$ & $M(\mathbf{q})$ \\
\midrule
$(\pi/2,\pi/2)$ & $0$ & $0.25$ & $0.6732(5)$ & $0.1313(3)$ & $[0.6664(6),\, 0.6731(5)]$ & $0.6841(7)$ & $0.999$ & $1.000$ \\
$(\pi, 0)$ & $0$ & $0.25$ & $0.6703(6)$ & $0.1331(3)$ & $[0.6589(7),\, 0.6702(6)]$ & $0.6888(8)$ & $0.999$ & $1.000$ \\
$(\pi,\pi/2)$ & $-1/2$ & $0.25$ & $1.1464(8)$ & $0.2591(5)$ & $[1.1227(10),\, 1.1457(8)]$ & $1.1769(11)$ & $1.729$ & $1.732$ \\
$(3\pi/4,3\pi/4)$ & $-1/\sqrt{2}$ & $0.25$ & $1.5386(10)$ & $0.4166(6)$ & $[1.4814(15),\, 1.5348(10)]$ & $1.5907(10)$ & $2.397$ & $2.414$ \\
\midrule
$(\pi/2,\pi/2)$ & $0$ & $0.50$ & $0.6962(8)$ & $0.3077(5)$ & $[0.6111(11),\, 0.6635(7)]$ & $0.6915(5)$ & $0.964$ & $1.000$ \\
$(\pi, 0)$ & $0$ & $0.50$ & $0.6946(9)$ & $0.3122(7)$ & $[0.5926(11),\, 0.6591(7)]$ & $0.6961(7)$ & $0.964$ & $1.000$ \\
$(\pi,\pi/2)$ & $-1/2$ & $0.50$ & $1.2021(13)$ & $0.5988(10)$ & $[0.9827(19),\, 1.1037(10)]$ & $1.1636(9)$ & $1.627$ & $1.732$ \\
$(3\pi/4,3\pi/4)$ & $-1/\sqrt{2}$ & $0.50$ & $1.6828(16)$ & $0.9635(17)$ & $[1.2368(26),\, 1.4355(11)]$ & $1.5251(11)$ & $2.145$ & $2.414$ \\
\bottomrule
\end{tabular}}
\end{table}

\subsection{One-dimensional XX chain and Matsubara Stieltjes hierarchy (exact and noisy QMC)}
\label{sec:modelC}

To illustrate Proposition~\ref{prop:cutoff}, Proposition~\ref{prop:perspective}(ii), Remark~\ref{rem:matsubara}, and the witness $L(v_Q, b)$ on an exactly solvable thermodynamic-limit free-fermion model, consider the periodic $N$-site spin-$1/2$ XX chain $\hat{H}_{\mathrm{XX}} = J\sum_{i=1}^N (\hat{S}_i^x\hat{S}_{i+1}^x + \hat{S}_i^y\hat{S}_{i+1}^y)$ with staggered magnetization $\hat{A} = \hat{S}_{\mathrm{stag}}^z = \sum_{i=1}^N (-1)^i\hat{S}_i^z$.
Direct commutation gives $\mathcal{B}(\beta) = 4|e(T)|$.
Jordan--Wigner fermionization with quasiparticle momentum $p \in (-\pi, \pi]$ ($\varepsilon_p = J\cos p$) yields $|e(0)| = J/\pi$ ($\mathcal{B}_{\max} = 4J/\pi$) and the exact thermodynamic-limit integrals ($u_p = \beta J|\cos p|$):
\begin{equation}
v(\beta) = \int_{-\pi}^{\pi}\frac{dp}{2\pi}\,\varrho_p\,, \qquad
c(\beta) = \int_{-\pi}^{\pi}\frac{dp}{2\pi}\,\varrho_p\,\frac{\tanh u_p}{u_p}\,, \qquad
f_Q(\beta) = \int_{-\pi}^{\pi}\frac{dp}{2\pi}\,\varrho_p\,\tanh^2 u_p\,,
\label{eq:xx_integrals}
\end{equation}
where $\varrho_p \equiv 2 - \sech^2(\frac{1}{2}\beta J\cos p) \in [1, 2)$.

\begin{figure}[tbp]
\centering
\includegraphics[width=0.98\textwidth]{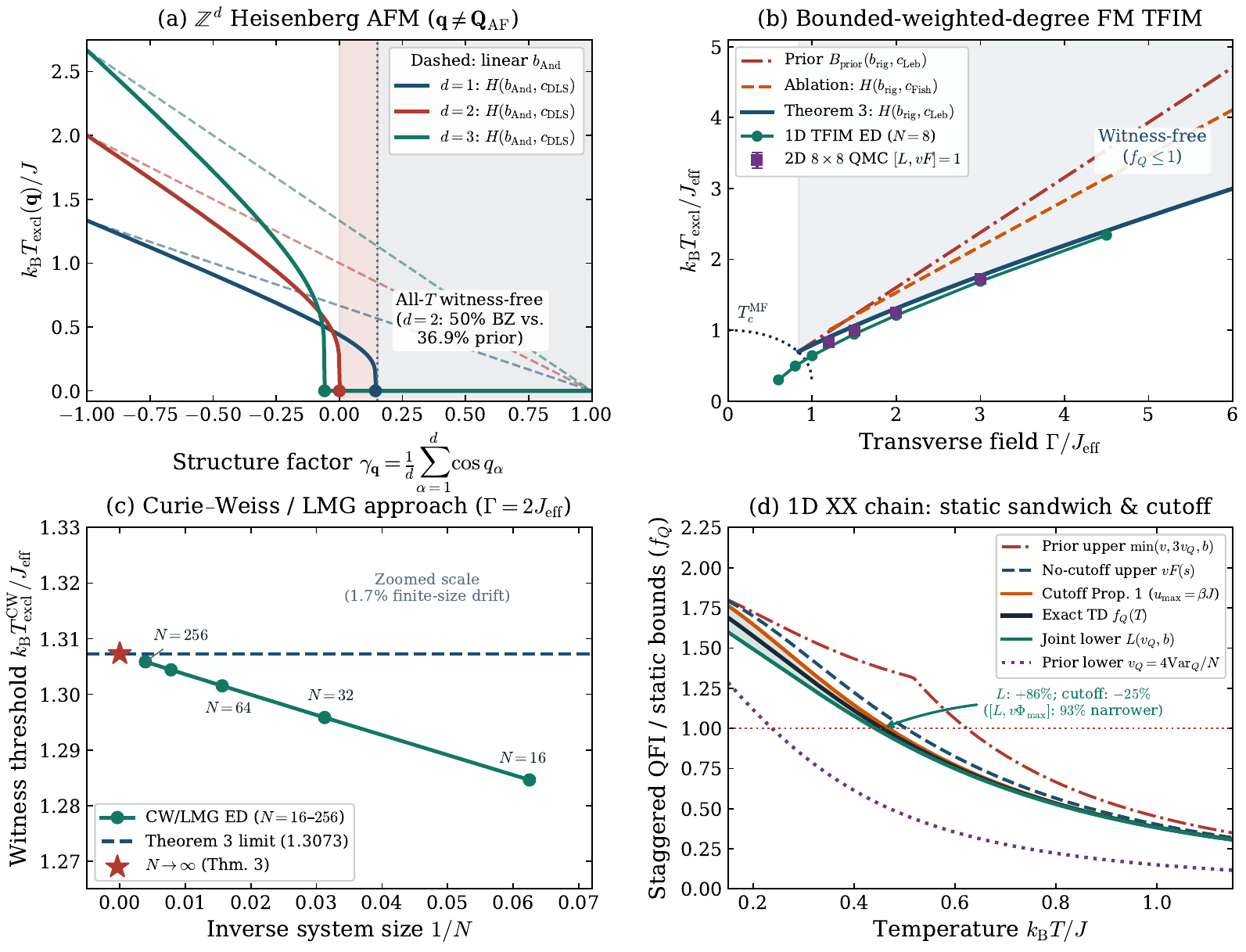}
\caption{Thermodynamic-limit QFI bounds and $2\mathrm{D}$ QMC benchmarks (Sections~\ref{sec:tfim} and~\ref{sec:td_models}).
(a) $\mathbb{Z}^d$ Heisenberg AFM ($\mathbf{q} \ne \mathbf{Q}_{\mathrm{AF}}$): witness-exclusion threshold from Eq.~\eqref{eq:modelA_bound} (solid) versus linear $b_{\mathrm{And}}$ (dashed).
(b) Bounded-weighted-degree FM TFIM ($k=1$ threshold $\kB T_{\mathrm{excl}}/J_{\mathrm{eff}}$): Theorem~\ref{thm:tfim_cw} grows sublinearly at large $\Gamma/J_{\mathrm{eff}}$ so that $\kB T_{\mathrm{excl}}/\Gamma \sim 2/\ln(8\Gamma/J_{\mathrm{eff}})$ decays logarithmically [Eq.~\eqref{eq:modelB_log}], enclosing both the finite-lattice $2\mathrm{D}$ $8\times 8$ SSE QMC bracket $[T(L=1), T(vF=1)]$ and the exact $f_Q = 1$ crossing of the $1\mathrm{D}$ periodic $N=8$ ring ($J_{\mathrm{eff}} = 2J$).
(c) Multi-sector Curie--Weiss/LMG exact diagonalization ($N=16\text{--}256$) consistent with $O(1/N)$ approach to Theorem~\ref{thm:tfim_cw} at $\Gamma = 2 J_{\mathrm{eff}}$ (zoomed scale $1.265\text{--}1.330$, spanning a $1.7\%$ finite-size drift from $N=16$ to $N\to\infty$).
(d) $1\mathrm{D}$ free-fermion XX chain exact thermodynamic limit: $L(v_Q, b)$ raises the lower certification crossing by $+86.0\%$ over $v_Q = 4\Var_Q/N$, while $vF$ and Proposition~\ref{prop:cutoff} ($u_{\max} = \beta J$) lower the upper crossing by $19.3\%$ and $24.9\%$, respectively, narrowing the combined temperature bracket by $84.1\%$ (cutoff-free) and $93.1\%$ (with cutoff).}
\label{fig:td_models}
\end{figure}

Four features stand out [Tables~\ref{tab:matsubara_xx}--\ref{tab:models_AC}, Fig.~\ref{fig:td_models}(d), and Fig.~\ref{fig:spectral_matsubara}(b)]:
\begin{itemize}
\item \emph{Closed-form and cutoff-free envelopes (separated lower and upper gains):} Since $v(\beta) < v_{\max} = 2$, Proposition~\ref{prop:perspective}(ii) gives $\kB T_1^{(G)}/J = (4/\pi)/[\sqrt{2}\artanh(1/\sqrt{2})] \approx 1.0215$, $19.8\%$ below $4/\pi$.
Using the full static integrals, the upper envelopes $vG$, $H$, and $vF$ reduce their matching prior baselines by $18.2\text{--}22.1\%$ ($vF$ lowers the $(v,c,b)$ upper threshold from $0.6226\,J$ to $0.5021\,J$, a $-19.3\%$ reduction).
Separately, on the lower-bound side, $L(v_Q, b)$ raises entanglement certification from $v_Q$ alone ($0.2371\,J$) to $0.4409\,J$ ($+86.0\%$, reaching $96.9\%$ of the exact transition $0.4551\,J$).
\item \emph{Direct application of Proposition~\ref{prop:cutoff} and interacting-system caveats:} Because every active particle--hole transition in Eq.~\eqref{eq:xx_integrals} obeys $u_p = \beta J|\cos p| \le \beta J$, this free-fermion model has an exact $N$-independent spectral cutoff $u_{\max} = \beta J$.
Applying Proposition~\ref{prop:cutoff} lowers the upper crossing further from $0.5021\,J$ ($vF$) to $0.4675\,J$ ($v\Phi_{\max}$, a $-24.9\%$ reduction relative to $0.6226\,J$) while leaving $L$ unchanged, contracting the combined temperature bracket $[T_{\mathrm{cert}}, T_{\mathrm{excl}}]$ by $84.1\%$ without cutoff ($0.0612\,J$ vs.\ prior $0.3855\,J$) and $93.1\%$ with cutoff ($0.0265\,J$).
A hard $N$-independent cutoff $u_{\max}$ holds strictly for free-quasiparticle models, finite-level systems, or energy-projected subspaces; in generic interacting lattice Hamiltonians, matrix elements $\langle n|\hat{A}_i|m\rangle$ decay exponentially with $|E_m - E_n|$ at a rate set by the local interaction norm~\cite{Arad2016} rather than vanishing identically, motivating soft-tail extensions of Proposition~\ref{prop:cutoff}.
\item \emph{Noise-free convergence of the Matsubara Stieltjes hierarchy (Remark~\ref{rem:matsubara}):} In Eq.~\eqref{eq:xx_integrals}, the exact bosonic Matsubara susceptibilities follow directly from $c_n/c = \mathbb{E}_{\tilde{\mu}}[u_p^2/(u_p^2 + \pi^2 n^2)]$.
Table~\ref{tab:matsubara_xx} and Fig.~\ref{fig:spectral_matsubara}(b) evaluate the primal-dual certified column-generation LP of Remark~\ref{rem:matsubara} on these exact moments at $T = 0.4551\,J$ ($f_Q = 1$) and $T = 0.50\,J$ ($f_Q = 0.9178$), without assuming $u_{\max}$.
At $K = 0$, the LP reproduces $H(b, c)$ (variance-free) and $[L, vF]$ (with $v$) to $< 10^{-8}$; adding $K = 1$ already yields a variance-free bracket narrower than $[L, vF]$ ($9.82\%$ vs.\ $12.3\%$ at $T = 0.4551\,J$) and shrinks the full $(v,c,b)$ bracket $4.2\times$ to $2.92\%$; by $K = 4$, the certified bracket collapses to $0.18\%$ (variance-free) and $0.047\%$ (with $v$), with continuous-domain primal--dual gap $\le 2\times 10^{-8}$ certified on all of $[0, \infty)$.
\item \emph{Real noisy $2\mathrm{D}$ SSE QMC demonstration via interval-constrained robust LP:} To test Remark~\ref{rem:matsubara} under realistic Monte Carlo statistical noise, we measure exact continuous-time Matsubara susceptibilities $\hat{c}_1, \hat{c}_2$ in our $24$-chain ($240{,}000$-sweep) $2\mathrm{D}$ $8\times 8$ SSE QMC simulations (estimator derived and validated against $3\times 3$ FM TFIM and $2\times 2\times 2$ Heisenberg ED to $< 0.9\sigma$ in Appendix~\ref{app:qmc}) and solve the unnormalized interval-constrained robust LP of Remark~\ref{rem:matsubara} using simultaneous $95\%$ Bonferroni Student-$t_{23}$ confidence boxes (certifying $\mathbb{P}(L_K^{\mathrm{rob}} \le f_Q \le U_K^{\mathrm{rob}}) \ge 95\%$ with continuous-domain dual gap $\le 1.7\times 10^{-11}$).
Table~\ref{tab:matsubara_qmc} and Fig.~\ref{fig:spectral_matsubara}(b) reveal two contrasting regimes:
(1)~on the $8\times 8$ $2\mathrm{D}$ Heisenberg AFM at $T/J = 0.50$---where the $K = 0$ bracket is $9.2\text{--}16.0\%$ wide at $95\%$ simultaneous confidence---both $K = 1$ and $K = 2$ deliver substantial certified contractions, shrinking the $(3\pi/4, 3\pi/4)$ $95\%$ bracket by $37\%$ (from $15.97\%$ to $11.87\%$ at $K=1$ and $10.04\%$ at $K=2$, and from $15.30\%$ to $8.02\%$ under a $1\sigma$ box) and shrinking $(\pi/2, \pi/2)$ by $33\%$ ($9.16\% \to 6.79\% \to 6.12\%$), while remarkably the \emph{variance-free} $K = 1, 2$ brackets already match or beat the $K = 0$ full-$(v,c,b)$ bracket;
(2)~on the $8\times 8$ $2\mathrm{D}$ FM TFIM at $\Gamma/J_{\mathrm{eff}} = 1.2$, $T/J_{\mathrm{eff}} = 0.832$---where the $K = 0$ point-estimate bracket $[0.9862(59), 1.0035(14)]$ is already only $1.7\%$ wide ($4.19\%$ at $95\%$ simultaneous CI)---$K = 1$ collapses the variance-free bracket from $102.3\%$ to $4.09\%$, whereas for full $(v,c,v_Q,b)$ inputs $K = 1, 2$ saturate at the statistical noise floor ($4.12\%\text{--}4.20\%$, with the narrower $1\sigma$ box becoming infeasible at $K = 2$), directly confirming Remark~\ref{rem:matsubara}'s observation that QMC noise caps the useful Matsubara order $K$.
Note that under Bonferroni simultaneous intervals, adding extra constraints increases the multiplicity $M$ ($M = 2 + K$ for variance-free vs.\ $M = 4 + K$ for full inputs, raising $t_{23, 1 - 0.025/M}$ from $2.40\text{--}2.71$ to $2.71\text{--}2.89$); consequently, once $c_1, c_2$ already pin the low-frequency spectrum or at the statistical noise floor, the $6\text{--}9\%$ wider coordinate boxes can make the full-input $95\%$ CI slightly wider ($0.02\text{--}0.08$ percentage points) than the variance-free $95\%$ CI even though full inputs strictly tighten the fixed-$1\sigma$ moment cone.
\end{itemize}

\begin{table}[tbp]
\centering
\small
\caption{Noise-free convergence demonstration of the primal-dual certified Matsubara Stieltjes hierarchy $[L_K, U_K]$ (Remark~\ref{rem:matsubara}, without spectral cutoff $u_{\max}$) on exact $1\mathrm{D}$ XX-chain moments at $T = T_{\mathrm{exact}} = 0.4551\,J$ (exact $f_Q = 1.0000$) and $T = 0.50\,J$ (exact $f_Q = 0.9178$), comparing variance-free inputs $(c, b, \{c_n\}_{n=1}^K)$ and full inputs $(v, c, b, \{c_n\}_{n=1}^K)$. Relative widths are $(U_K - L_K)/f_Q$; all primal--dual gaps certified across $[0, \infty)$ are $\le 10^{-9}$ (variance-free) and $\le 2\times 10^{-8}$ (with $v$).}
\label{tab:matsubara_xx}
\resizebox{\textwidth}{!}{%
\begin{tabular}{@{}ccccc|cccc@{}}
\toprule
& \multicolumn{4}{c|}{$T = 0.4551\,J$ (exact $f_Q = 1.0000$)} & \multicolumn{4}{c}{$T = 0.50\,J$ (exact $f_Q = 0.9178$)} \\
$K$ & $(c, b, \{c_n\})$ & Width & $(v, c, b, \{c_n\})$ & Width & $(c, b, \{c_n\})$ & Width & $(v, c, b, \{c_n\})$ & Width \\
\midrule
$0$ & $[0.0000,\, 1.1462]$ & $114.6\%$ & $[0.9746,\, 1.0978]$ & $12.3\%$ & $[0.0000,\, 1.0435]$ & $113.7\%$ & $[0.8980,\, 1.0042]$ & $11.6\%$ \\
$1$ & $[0.9759,\, 1.0741]$ & $9.82\%$ & $[0.9767,\, 1.0059]$ & $2.92\%$ & $[0.8990,\, 0.9848]$ & $9.35\%$ & $[0.8996,\, 0.9220]$ & $2.44\%$ \\
$2$ & $[0.9777,\, 1.0058]$ & $2.81\%$ & $[0.9985,\, 1.0057]$ & $0.72\%$ & $[0.9004,\, 0.9219]$ & $2.35\%$ & $[0.9169,\, 0.9218]$ & $0.54\%$ \\
$3$ & $[0.9985,\, 1.0055]$ & $0.70\%$ & $[0.9985,\, 1.0004]$ & $0.18\%$ & $[0.9169,\, 0.9217]$ & $0.52\%$ & $[0.9169,\, 0.9181]$ & $0.12\%$ \\
$4$ & $[0.9986,\, 1.0004]$ & $0.18\%$ & $[0.9999,\, 1.0004]$ & $0.047\%$ & $[0.9169,\, 0.9181]$ & $0.12\%$ & $[0.9178,\, 0.9181]$ & $0.028\%$ \\
\bottomrule
\end{tabular}}
\end{table}

\begin{table}[tbp]
\centering
\small
\caption{Real noisy $2\mathrm{D}$ $8\times 8$ SSE QMC demonstration ($B = 24$ independent chains, $240{,}000$ sweeps) of the dual-certified interval-constrained robust Matsubara LP (Remark~\ref{rem:matsubara}) at simultaneous $95\%$ Bonferroni Student-$t_{23}$ confidence (multiplicity $M = 2 + K$ for variance-free vs.\ $M = 4 + K$ for full inputs, certifying $\mathbb{P}(L_K^{\mathrm{rob}} \le f_Q \le U_K^{\mathrm{rob}}) \ge 95\%$ with continuous-domain dual gap $\le 1.7\times 10^{-11}$; the larger $t$-multiplier for $M = 4 + K$ accounts for full-input CIs being $0.02\text{--}0.08$ pp wider than variance-free CIs once $c_1, c_2$ dominate). Measured Matsubara inputs: Heisenberg AFM $T/J=0.50$ at $(3\pi/4, 3\pi/4)$ has $\hat{c}_1 = 0.19048(29)$, $\hat{c}_2 = 0.06163(9)$; at $(\pi/2, \pi/2)$ has $\hat{c}_1 = 0.09726(14)$, $\hat{c}_2 = 0.03460(4)$; FM TFIM ($\Gamma/J_{\mathrm{eff}} = 1.2$, $T/J_{\mathrm{eff}} = 0.832$) has $\hat{c}_1 = 0.11612(29)$, $\hat{c}_2 = 0.03096(8)$ and $K=0$ jackknife $[0.9862(59), 1.0035(14)]$. Relative widths divide $(U_K^{\mathrm{rob}} - L_K^{\mathrm{rob}})$ by the full-input bracket midpoint.}
\label{tab:matsubara_qmc}
\resizebox{\textwidth}{!}{%
\begin{tabular}{@{}lccccc@{}}
\toprule
$2\mathrm{D}$ $8\times 8$ SSE QMC point & $K$ & Variance-free $(c, b, \{c_n\})$ $95\%$ CI & Rel.\ width & Full $(v, c, v_Q, b, \{c_n\})$ $95\%$ CI & Rel.\ width \\
\midrule
Heisenberg AFM, $T/J = 0.50$, & $0$ & $[0.0000,\, 1.5287]$ & $114.7\%$ & $[1.2266,\, 1.4395]$ & $15.97\%$ \\
\quad $\mathbf{q} = (3\pi/4, 3\pi/4)$ & $1$ & $[1.2416,\, 1.4029]$ & $12.23\%$ & $[1.2410,\, 1.3976]$ & $11.87\%$ \\
\quad ($K=0$ jk: $[1.2368(26),\, 1.4355(11)]$) & $2$ & $[1.2500,\, 1.3823]$ & $10.05\%$ & $[1.2509,\, 1.3831]$ & $10.04\%$ \\
\midrule
Heisenberg AFM, $T/J = 0.50$, & $0$ & $[0.0000,\, 0.6933]$ & $109.0\%$ & $[0.6071,\, 0.6654]$ & $9.16\%$ \\
\quad $\mathbf{q} = (\pi/2, \pi/2)$ & $1$ & $[0.6123,\, 0.6553]$ & $6.77\%$ & $[0.6121,\, 0.6551]$ & $6.79\%$ \\
\quad ($K=0$ jk: $[0.6111(11),\, 0.6635(7)]$) & $2$ & $[0.6134,\, 0.6516]$ & $6.05\%$ & $[0.6133,\, 0.6520]$ & $6.12\%$ \\
\midrule
FM TFIM, $\Gamma/J_{\mathrm{eff}} = 1.2$, & $0$ & $[0.0000,\, 1.0104]$ & $102.3\%$ & $[0.9669,\, 1.0082]$ & $4.19\%$ \\
\quad $T/J_{\mathrm{eff}} = 0.832$ & $1$ & $[0.9661,\, 1.0064]$ & $4.09\%$ & $[0.9662,\, 1.0069]$ & $4.12\%$ \\
\quad (noise-floor regime) & $2$ & $[0.9653,\, 1.0067]$ & $4.20\%$ & $[0.9656,\, 1.0071]$ & $4.20\%$ \\
\bottomrule
\end{tabular}}
\end{table}

\begin{table}[tbp]
\centering
\small
\caption{Thermodynamic-limit benchmarks for $\mathbb{Z}^d$ Heisenberg antiferromagnets (uniform-measure all-$T$ witness-free BZ fractions for $k=1$, reflecting removal of the finite-$T$ overshoot of $B_{\mathrm{prior}}$) and the $1\mathrm{D}$ spin-$1/2$ XX chain (staggered $k=1$ thresholds $\kB T/J$; exact transition: $0.4551$). ``Prior no-FR'' denotes $\min(v_{\mathrm{FB}}, b)$ for the $(b,c)$ Heisenberg AFM rows (omitting $3(v_{\mathrm{FB}}-c)$ in $B_{\mathrm{prior}}$); ``Matching prior'' denotes the strongest prior combination using the exact same static inputs ($B_{\mathrm{prior}}(b,c)$ for $(b,c)$, $\min(v_{\max}, b_{\max})$ or $\min(v,b)$ when $\chi_A$ is absent, $\min(v, 3v_Q, b)$ for $(v,c,b)$, and $v_Q = 4\Var_Q/N$ for the lower bound).}
\label{tab:models_AC}
\resizebox{\textwidth}{!}{%
\begin{tabular}{@{}lcccc@{}}
\toprule
Model \& metric & Prior no-FR & Matching prior & Present bound & Relative change \\
\midrule
\multicolumn{5}{@{}l}{\emph{$\mathbb{Z}^d$ Heisenberg AFM: all-$T$ witness-free BZ fraction ($M(\mathbf{q}) \le M_{\mathrm{crit}}$)}} \\
$d = 1$ ($\gamma_{\mathrm{crit}} = 1/7$) & $39.81\%$ & $40.70\%$ & $\mathbf{45.44\%}$ & $+4.73$ pp ($+11.6\%$) \\
$d = 2$ ($\gamma_{\mathrm{crit}} = 0$) & $35.01\%$ & $36.88\%$ & $\mathbf{50.00\%}$ & $+13.12$ pp ($+35.6\%$) \\
$d = 3$ ($\gamma_{\mathrm{crit}} = -1/17$) & $39.50\%$ & $42.01\%$ & $\mathbf{55.04\%}$ & $+13.03$ pp ($+31.0\%$) \\
\midrule
\multicolumn{5}{@{}l}{\emph{$1\mathrm{D}$ spin-$1/2$ XX chain: $k=1$ witness / certification thresholds $\kB T/J$ (exact: $0.4551$)}} \\
Closed-form upper ($v_{\max}=2$, no $\chi$) & --- & $1.2732$ & $\mathbf{1.0215}$ ($v_{\max}G$) & $-19.8\%$ \\
Full TD upper (no $\chi$, inputs $v, b$) & --- & $0.6635$ & $\mathbf{0.5168}$ ($v\,G$) & $-22.1\%$ \\
Full TD upper (variance-free, inputs $b, c$) & --- & $0.6365$ ($B_{\mathrm{prior}}$) & $\mathbf{0.5204}$ ($H$) & $-18.2\%$ \\
Full TD upper (cutoff-free, inputs $v, c, b$) & --- & $0.6226$ & $\mathbf{0.5021}$ ($v\,F$) & $-19.3\%$ \\
Full TD upper (cutoff $u_{\max}=\beta J$, Prop.~\ref{prop:cutoff}) & --- & $0.6226$ & $\mathbf{0.4675}$ ($v\,\Phi_{\max}$) & $\mathbf{-24.9\%}$ \\
Full TD lower (witness from exact $v_Q, b$) & --- & $0.2371$ & $\mathbf{0.4409}$ ($L$) & $\mathbf{+86.0\%}$ ($96.9\%$ of exact) \\
\bottomrule
\end{tabular}}
\end{table}

\section{Frustrated \texorpdfstring{$1\mathrm{D}$ $J_1$--$J_2$}{1D J1-J2} and Non-\texorpdfstring{$SU(2)$}{SU(2)} XXZ Chains: Static Benchmarks and Spectral Slack}
\label{sec:j1j2}

\subsection{Frustrated \texorpdfstring{$1\mathrm{D}$ $J_1$--$J_2$}{1D J1-J2} chain and finite-size check}

To test static envelopes under competing antiferromagnetic interactions without extrapolation uncertainties, we perform exact diagonalization in all $(S_{\mathrm{tot}}^z, P)$ symmetry blocks (total spin projection and crystal momentum) of periodic $N$-site $J_1$--$J_2$ spin-$1/2$ chains ($N = 10, 12, 14$),
\begin{equation}
\hat{H}_{J_1\text{--}J_2} \;=\; J_1\sum_{i=1}^{N} \hat{\mathbf{S}}_i\cdot\hat{\mathbf{S}}_{i+1} + J_2\sum_{i=1}^{N} \hat{\mathbf{S}}_i\cdot\hat{\mathbf{S}}_{i+2}\,,
\qquad \alpha \;\equiv\; \frac{J_2}{J_1} \;\in\; [0,\, 0.75]\,.
\label{eq:j1j2_H}
\end{equation}
At the Majumdar--Ghosh (MG) point $\alpha = 0.50$, the $T=0$ ground state is an exact nearest-neighbor dimer product ($e_0 = -\frac{3}{8}J_1$, vanishing next-nearest-neighbor bond energy $e_2 = 0$, defined below in Eq.~\eqref{eq:j1j2_dc_q}) whose static structure factor $4S^{zz}(q) = 1 - \cos q$ peaks strictly at $q = \pi$, while for $\alpha > 0.5$ short-range spiral correlations shift the $T=0$ maximum away from $q = \pi$.
At the finite entanglement-threshold temperatures examined here ($\kB T/J_1 \approx 0.30\text{--}0.35$), however, thermal excitations already populate appreciable antiferromagnetic next-nearest-neighbor correlations ($e_2(T_L) = -0.0116, -0.0112, -0.0109\,J_1$ and $e_2(T_{f_Q}) = -0.0153, -0.0150, -0.0148\,J_1$ across $N = 10, 12, 14$ at $\alpha = 0.50$), bending the finite-temperature Lifshitz line below $\alpha = 0.5$ toward its high-temperature threshold $\alpha = 0.25$ (where $4S^{zz}(q, T) = 1 - \frac{1}{2}\beta J_1(\cos q + \alpha\cos 2q) + O(\beta^2)$ first develops an incommensurate peak); consequently, both $S^{zz}(q, T)$ and $f_Q(q, T)$ already peak at $q^* < \pi$ at $\alpha = 0.50$ in Tables~\ref{tab:j1j2}--\ref{tab:j1j2_fs}.

Using fixed $q = \pi$ at $\alpha \ge 0.5$ confounds frustration with off-peak wavevector mismatch.
We therefore evaluate the quadrature-summed generator $\hat{A}_c(q) = \sum_j \cos(qj)\hat{S}_j^z$, $\hat{A}_s(q) = \sum_j \sin(qj)\hat{S}_j^z$ over all discrete momenta $q = 2\pi m/N$ ($m = 1,\dots,N/2$), using the exact $SU(2)$ double-commutator identity
\begin{equation}
\mathcal{B}(q, \beta) \;=\; -\frac{4}{3}\Bigl[(1 - \cos q)\,e_1(T) + (1 - \cos 2q)\,e_2(T)\Bigr],
\label{eq:j1j2_dc_q}
\end{equation}
where $e_r(T) \equiv \frac{J_r}{N}\sum_{i=1}^N \langle\hat{\mathbf{S}}_i\cdot\hat{\mathbf{S}}_{i+r}\rangle_\beta$ ($r=1,2$), verified to $\le 10^{-11}$ across all $(q, \alpha, T)$.
Note that even though $\hat{H}_{J_1\text{--}J_2}$ is $SU(2)$ symmetric, $\mathcal{B}(q, \beta)$ weights $e_1(T)$ and $e_2(T)$ unequally, so specific-heat calorimetry (which yields only the total energy $e_1(T) + e_2(T)$) cannot determine $b(q,\beta)$ experimentally for $\alpha \ne 0$.
To keep the finite-chain analysis strictly static, we pick the dominant wavevector $q^*(\alpha)$ using the static wavevector selection criterion $q^*(\alpha) \equiv \arg\max_q T_{\mathrm{cert}}^{(L)}(q)$.
On these periodic chains ($N = 10, 12, 14$), there are only $N/2 = 5\text{--}7$ nonzero commensurate momenta $q = 2\pi m/N$; across all tested $(\alpha, N)$ in Tables~\ref{tab:j1j2} and~\ref{tab:j1j2_fs}, this static criterion selects the same commensurate peak momentum as maximizing the exact dynamical $f_Q(q, T)$ (tracking the quantized shifts $q^* = \pi \to 5\pi/6 \to 2\pi/3$ on $N = 12$).
Testing genuinely incommensurate spiral peaks in the thermodynamic limit lies beyond finite-size ED and is a natural target for finite-temperature tensor-network methods (Section~\ref{sec:discussion}).

\begin{table}[tbp]
\centering
\small
\caption{Exact-diagonalization $k=1$ thresholds $\kB T/J_1$ on the periodic $N=12$ $J_1$--$J_2$ chain at the statically selected wavevector $q^*(\alpha) = \arg\max_q T_{\mathrm{cert}}^{(L)}(q)$, compared against $B_\chi = \min(4S^{zz}, 3v_Q, b)$ and $B_{\mathrm{no}\text{-}\chi} = \min(4S^{zz}, b)$. The final column shows the $vG$ reduction at fixed $q = \pi$ (at $\alpha = 0.75$, $4S^{zz}(\pi) < 1$ at all $T$).}
\label{tab:j1j2}
\resizebox{\textwidth}{!}{%
\begin{tabular}{@{}ccccccccccc@{}}
\toprule
$\alpha$ & $q^*(\alpha)$ & $v_Q$ & Witness $L$ & Exact $f_Q$ & $v\,F(s)$ & $B_\chi$ & $v\,G(b/v)$ & $B_{\mathrm{no}\text{-}\chi}$ & $vG$ vs.\ $B_{\mathrm{no}\text{-}\chi}$ ($q^*$) & Fixed $q=\pi$ \\
\midrule
$0.00$ & $\pi$ & $0.2718$ & $\mathbf{0.5257}$ ($95\%$) & $0.5527$ & $\mathbf{0.6188}$ & $0.6831$ & $\mathbf{0.6414}$ & $0.7206$ & $-11.0\%$ & $-11.0\%$ \\
$0.15$ & $\pi$ & $0.2544$ & $\mathbf{0.4828}$ ($94\%$) & $0.5113$ & $\mathbf{0.5836}$ & $0.6547$ & $\mathbf{0.6081}$ & $0.6952$ & $-12.5\%$ & $-12.5\%$ \\
$0.25$ & $\pi$ & $0.2387$ & $\mathbf{0.4453}$ ($94\%$) & $0.4761$ & $\mathbf{0.5541}$ & $0.6314$ & $\mathbf{0.5805}$ & $0.6749$ & $-14.0\%$ & $-14.0\%$ \\
$0.35$ & $\pi$ & $0.2181$ & $\mathbf{0.3972}$ ($92\%$) & $0.4323$ & $\mathbf{0.5176}$ & $0.6035$ & $\mathbf{0.5469}$ & $0.6512$ & $-16.0\%$ & $-16.0\%$ \\
$0.50$ & $5\pi/6$ & $0.1671$ & $\mathbf{0.3024}$ ($87\%$) & $0.3470$ & $\mathbf{0.4418}$ & $0.5387$ & $\mathbf{0.4765}$ & $0.5923$ & $-19.6\%$ & $-21.1\%$ \\
$0.60$ & $2\pi/3$ & $0.1560$ & $\mathbf{0.3005}$ ($89\%$) & $0.3369$ & $\mathbf{0.4106}$ & $0.4965$ & $\mathbf{0.4409}$ & $0.5453$ & $-19.1\%$ & $-28.0\%$ \\
$0.65$ & $2\pi/3$ & $0.1640$ & $\mathbf{0.3092}$ ($89\%$) & $0.3459$ & $\mathbf{0.4190}$ & $0.5041$ & $\mathbf{0.4498}$ & $0.5539$ & $-18.8\%$ & $-34.5\%$ \\
$0.75$ & $2\pi/3$ & $0.1765$ & $\mathbf{0.3283}$ ($89\%$) & $0.3674$ & $\mathbf{0.4405}$ & $0.5272$ & $\mathbf{0.4728}$ & $0.5793$ & $-18.4\%$ & --- \\
\bottomrule
\end{tabular}}
\end{table}

\begin{table}[tbp]
\centering
\small
\caption{Finite-size check for the periodic $1\mathrm{D}$ $J_1$--$J_2$ chain across $N = 10, 12, 14$ ($N/2 = 5\text{--}7$ nonzero momenta) at statically selected $q^*(\alpha) = \arg\max_q T_{\mathrm{cert}}^{(L)}(q)$, matching the commensurate exact $f_Q$ peak in every row.}
\label{tab:j1j2_fs}
\begin{tabular}{@{}cccccccc@{}}
\toprule
$\alpha$ & $N$ & $q^*/\pi$ & Witness $L$ & Exact $f_Q$ & $L$ vs.\ $v_Q$ & $vG$ vs.\ $B_{\mathrm{no}\text{-}\chi}$ & $vF$ vs.\ $B_\chi$ \\
\midrule
$0.00$ & $10$ & $1.00$ & $0.5265$ & $0.5535$ & $+91.0\%$ & $-11.0\%$ & $-9.4\%$ \\
       & $12$ & $1.00$ & $0.5257$ & $0.5527$ & $+93.4\%$ & $-11.0\%$ & $-9.4\%$ \\
       & $14$ & $1.00$ & $0.5256$ & $0.5525$ & $+94.5\%$ & $-11.0\%$ & $-9.4\%$ \\
\addlinespace[3pt]
$0.50$ & $10$ & $0.80$ & $0.3058$ & $0.3487$ & $+83.0\%$ & $-19.2\%$ & $-17.6\%$ \\
       & $12$ & $0.83$ & $0.3024$ & $0.3470$ & $+81.0\%$ & $-19.6\%$ & $-18.0\%$ \\
       & $14$ & $0.86$ & $0.3005$ & $0.3459$ & $+80.0\%$ & $-19.9\%$ & $-18.3\%$ \\
\addlinespace[3pt]
$0.60$ & $10$ & $0.60$ & $0.2911$ & $0.3221$ & $+95.0\%$ & $-21.0\%$ & $-18.9\%$ \\
       & $12$ & $0.67$ & $0.3005$ & $0.3369$ & $+92.6\%$ & $-19.1\%$ & $-17.3\%$ \\
       & $14$ & $0.71$ & $0.2907$ & $0.3323$ & $+90.1\%$ & $-19.5\%$ & $-17.9\%$ \\
\addlinespace[3pt]
$0.75$ & $10$ & $0.60$ & $0.3550$ & $0.3901$ & $+81.0\%$ & $-17.1\%$ & $-15.0\%$ \\
       & $12$ & $0.67$ & $0.3283$ & $0.3674$ & $+86.1\%$ & $-18.4\%$ & $-16.4\%$ \\
       & $14$ & $0.57$ & $0.3411$ & $0.3781$ & $+83.9\%$ & $-17.7\%$ & $-15.6\%$ \\
\bottomrule
\end{tabular}
\end{table}

\begin{figure}[tbp]
\centering
\includegraphics[width=0.98\textwidth]{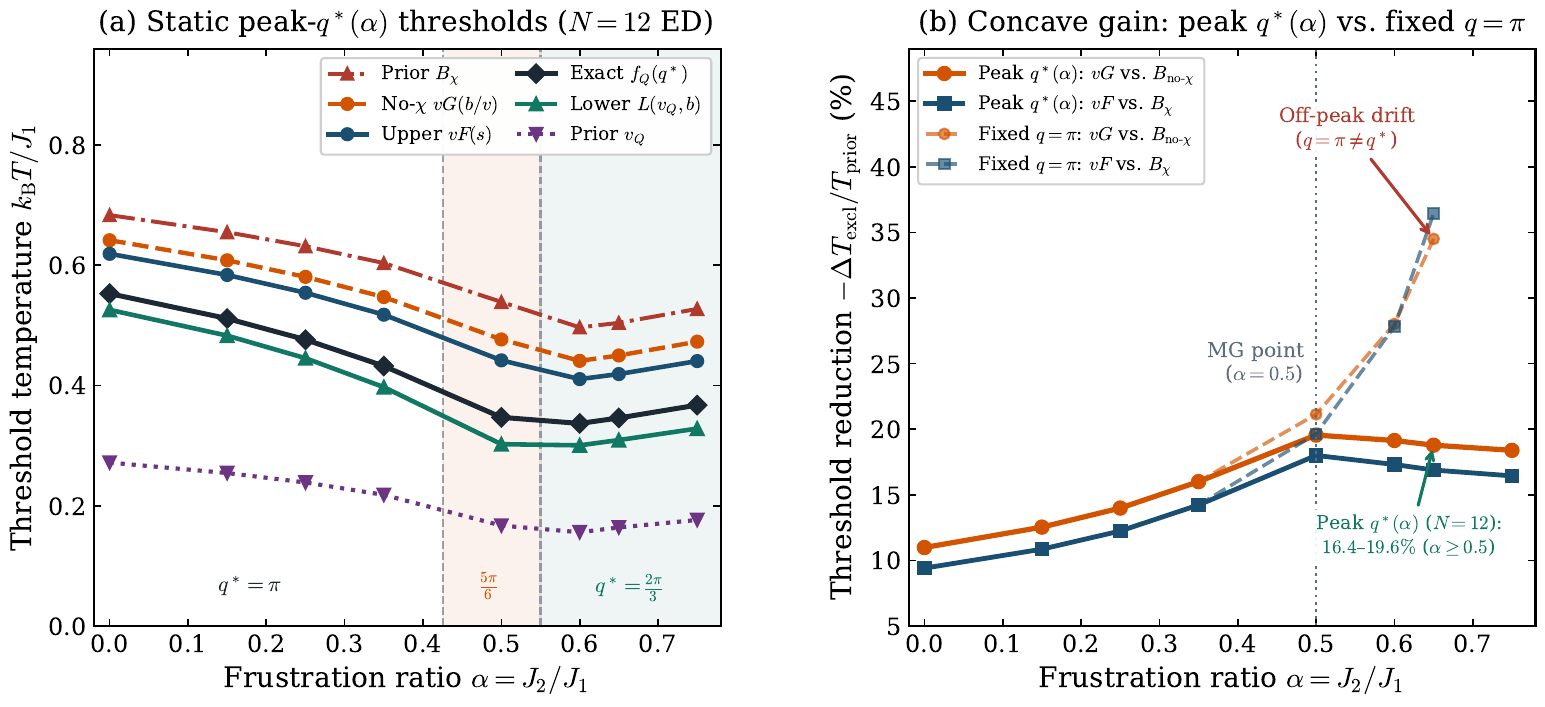}
\caption{Exact-diagonalization benchmark on the periodic $N=12$ $J_1$--$J_2$ Heisenberg chain (Section~\ref{sec:j1j2}).
(a) Two-sided $k=1$ thresholds at the statically selected peak wavevector $q^*(\alpha) = \arg\max_q T_{\mathrm{cert}}^{(L)}(q)$.
(b) Relative upper-envelope reductions comparing $q^*(\alpha)$ (solid) against fixed $q = \pi$ (dashed), isolating the genuine tightening near and above the Majumdar--Ghosh point ($16.4\text{--}19.6\%$ on $N = 12$) from off-peak wavevector drift.}
\label{fig:j1j2}
\end{figure}

Tables~\ref{tab:j1j2}--\ref{tab:j1j2_fs} and Fig.~\ref{fig:j1j2} yield two clear conclusions:
\begin{enumerate}
\item \emph{Peak behavior versus off-peak drift:} Tracking $q^*(\alpha)$, the $vG$ reduction rises from $-11.0\%$ at $\alpha=0$ to $-19.6\%$ at the MG dimer point $\alpha=0.50$ and remains near $-17\text{--}21\%$ across the spiral regime within the $\sim 2$-percentage-point finite-size scatter of $N=10,12,14$ ($vF$ shows a parallel $-9.4\%$ to $-18.0\%$ rise before leveling near $-15\text{--}19\%$).
The steeper $-28\text{--}35\%$ reductions at fixed $q=\pi$ for $\alpha=0.60, 0.65$ reflect off-peak wavevector drift rather than frustration alone [Fig.~\ref{fig:j1j2}(b)].
\item \emph{Static certification and finite-size stability:} At $q^*(\alpha)$, $L(v_Q, b)$ certifies $f_Q > 1$ up to $87\text{--}95\%$ of the exact transition ($+80\text{--}95\%$ above $v_Q$).
Across $N = 10, 12, 14$ in Table~\ref{tab:j1j2_fs}, $q^*(\alpha)$ shifts slightly with the discrete grid $2\pi m/N$, while relative upper-bound gains change by at most $\sim 2$ percentage points and the lower-bound certification fraction remains stable.
\end{enumerate}

\subsection{Non-\texorpdfstring{$SU(2)$}{SU(2)} benchmark: \texorpdfstring{$1\mathrm{D}$}{1D} XXZ chain}
\label{sec:xxz}

Because $SU(2)$ isotropy is broken in most real quantum magnets, we also benchmark the periodic $N = 12$ spin-$1/2$ XXZ chain
\begin{equation}
\hat{H}_{\mathrm{XXZ}} \;=\; J\sum_{i=1}^{N}\bigl(\hat{S}_i^x\hat{S}_{i+1}^x + \hat{S}_i^y\hat{S}_{i+1}^y + \Delta\,\hat{S}_i^z\hat{S}_{i+1}^z\bigr)\,,
\qquad \Delta \in \{0.0,\, 0.5,\, 1.0,\, 1.5,\, 2.0\}\,,
\label{eq:xxz_H}
\end{equation}
with staggered generator $\hat{A} = \hat{S}_{\mathrm{stag}}^z = \sum_{i=1}^N (-1)^i\hat{S}_i^z$.
Because $\hat{S}_{\mathrm{stag}}^z$ commutes with the Ising term $\Delta\sum_i \hat{S}_i^z\hat{S}_{i+1}^z$, direct commutation yields $\mathcal{B}_z(\beta) = -4\,e_{xy}(T)$ (verified to $\le 10^{-11}$ in ED), where $e_{xy}(T) = \frac{J}{N}\sum_i\langle\hat{S}_i^x\hat{S}_{i+1}^x + \hat{S}_i^y\hat{S}_{i+1}^y\rangle_\beta$ is solely the transverse bond energy, independent of the longitudinal energy $e_z(T) = \frac{\Delta J}{N}\sum_i\langle\hat{S}_i^z\hat{S}_{i+1}^z\rangle_\beta$.
Table~\ref{tab:xxz} highlights two lessons.
First, Theorems~\ref{thm:marginal}--\ref{thm:joint} operate smoothly across both easy-plane ($\Delta < 1$) and gapped easy-axis ($\Delta > 1$) regimes without $SU(2)$ symmetry: in the easy-axis phase ($\Delta = 2.0$), incipient Ising N\'eel correlations depress $v_Q$ sharply ($T_{v_Q} = 0.1543\,J$), yet $L(v_Q, b)$ lifts $k=1$ certification by $+131.5\%$ to $0.3573\,J$ ($75.1\%$ of exact), while $vF$ and $vG$ still lower upper thresholds by $5.7\text{--}15.0\%$ for $\Delta \in [0.5, 2.0]$.
Second, the final column of Table~\ref{tab:xxz} shows the ratio of exact $\mathcal{B}_z = -4e_{xy}$ to the naive $SU(2)$-isotropic calorimetry proxy $-\frac{8}{3}(e_{xy} + e_z)$ at the exact $k=1$ crossing: it deviates from unity from $1.500$ ($\Delta = 0$) down to $0.572$ ($\Delta = 2.0$), demonstrating quantitatively why broken $SU(2)$ symmetry precludes extracting $b$ from total energy or heat capacity alone (in QMC or tensor networks, however, $e_{xy}$ is directly measured from off-diagonal bond operators).

\begin{table}[tbp]
\centering
\small
\caption{Non-$SU(2)$ exact-diagonalization benchmark on the periodic $N=12$ spin-$1/2$ XXZ chain [Eq.~\eqref{eq:xxz_H}] for staggered $\hat{S}_{\mathrm{stag}}^z$ ($k=1$ thresholds $\kB T/J$). The final column gives the ratio of exact $\mathcal{B}_z = -4e_{xy}$ to the naive $SU(2)$-isotropic calorimetry estimate $\mathcal{B}_{\mathrm{iso}} = -\frac{8}{3}(e_{xy}+e_z)$ at $T = T_{\mathrm{exact}}$, quantifying the error of inferring $b$ from total energy alone when $\Delta \ne 1$.}
\label{tab:xxz}
\resizebox{\textwidth}{!}{%
\begin{tabular}{@{}ccccccccc@{}}
\toprule
$\Delta$ & $v_Q$ & Witness $L$ ($L$ vs.\ $v_Q$, $\%$ ex.) & Exact $f_Q$ & $v\,F(s)$ & $B_\chi$ ($vF$ gain) & $v\,G(b/v)$ & $B_{\mathrm{no}\text{-}\chi}$ ($vG$ gain) & $\mathcal{B}_z/\mathcal{B}_{\mathrm{iso}}$ \\
\midrule
$0.0$ & $0.2397$ & $\mathbf{0.4412}$ ($+84.0\%$, $96.9\%$) & $0.4553$ & $\mathbf{0.5022}$ & $0.6226$ ($-19.3\%$) & $\mathbf{0.5169}$ & $0.6635$ ($-22.1\%$) & $1.500$ \\
$0.5$ & $0.2696$ & $\mathbf{0.5077}$ ($+88.3\%$, $96.6\%$) & $0.5256$ & $\mathbf{0.5785}$ & $0.6643$ ($-12.9\%$) & $\mathbf{0.5959}$ & $0.7010$ ($-15.0\%$) & $1.270$ \\
$1.0$ & $0.2718$ & $\mathbf{0.5257}$ ($+93.4\%$, $95.1\%$) & $0.5527$ & $\mathbf{0.6188}$ & $0.6831$ ($-9.4\%$)  & $\mathbf{0.6414}$ & $0.7206$ ($-11.0\%$) & $1.000$ \\
$1.5$ & $0.2397$ & $\mathbf{0.4972}$ ($+107.5\%$, $91.6\%$) & $0.5429$ & $\mathbf{0.6327}$ & $0.6816$ ($-7.2\%$)  & $\mathbf{0.6643}$ & $0.7248$ ($-8.3\%$)  & $0.765$ \\
$2.0$ & $0.1543$ & $\mathbf{0.3573}$ ($+131.5\%$, $75.1\%$) & $0.4758$ & $\mathbf{0.6209}$ & $0.6581$ ($-5.7\%$)  & $\mathbf{0.6681}$ & $0.7141$ ($-6.4\%$)  & $0.572$ \\
\bottomrule
\end{tabular}}
\end{table}

\subsection{Physical spectral distributions versus matched extremals}

\begin{figure}[tbp]
\centering
\includegraphics[width=0.98\textwidth]{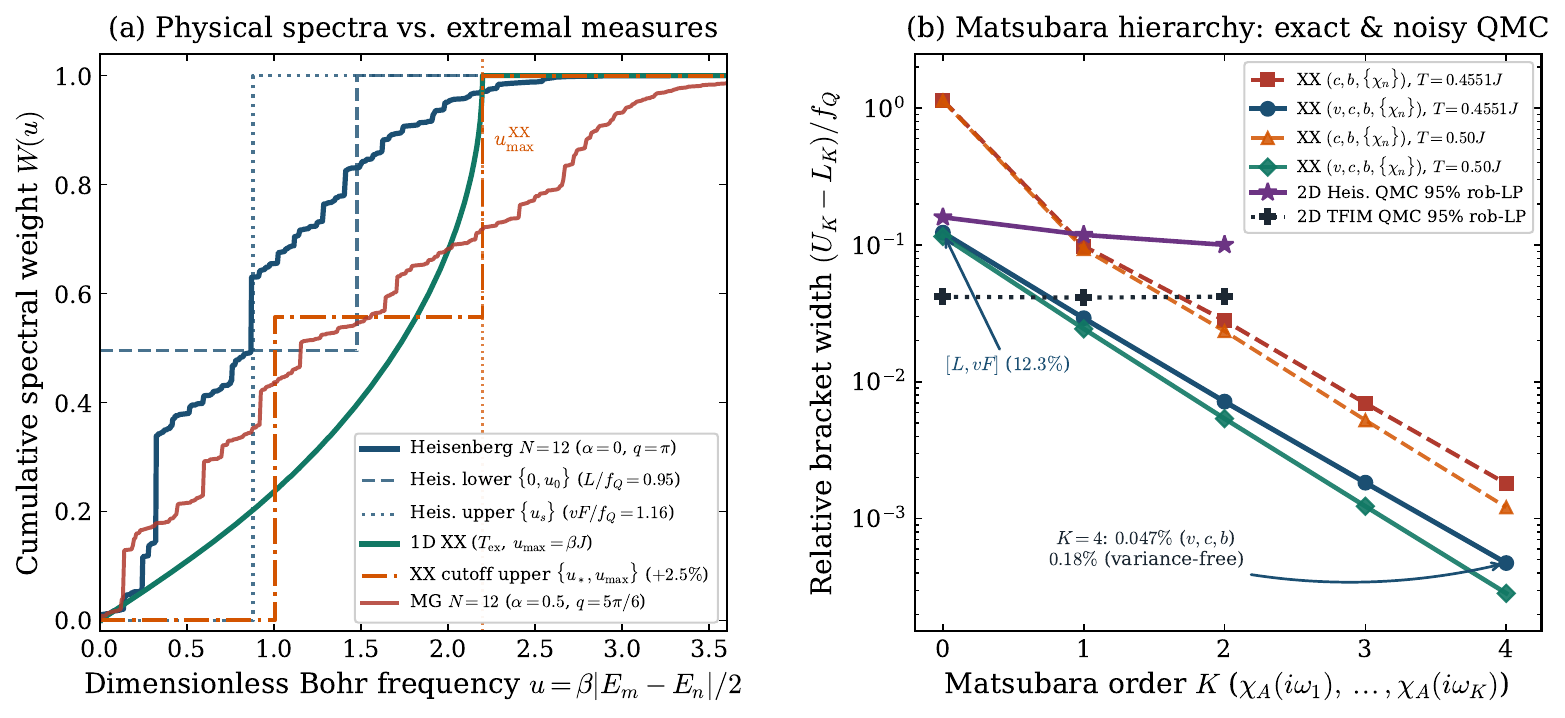}
\caption{Physical spectral slack and Matsubara Stieltjes refinement.
(a) Exact cumulative spectral distributions $W(u) = \sum_{u_{nm} \le u} w_{nm}$ at $f_Q = 1$ for the interacting $N=12$ Heisenberg chain ($\alpha = 0$, $q=\pi$, $T = 0.5527\,J_1$), the frustrated Majumdar--Ghosh point ($\alpha = 0.50$, $q=5\pi/6$, $T = 0.3470\,J_1$), and the $1\mathrm{D}$ XX chain ($T = 0.4551\,J$, $u_{\max} = \beta J$), plotted against their moment-matched extremal step functions (Theorems~\ref{thm:marginal}--\ref{thm:joint} and Proposition~\ref{prop:cutoff}).
(b) Certified relative bracket width $(U_K - L_K)/f_Q$ in the Matsubara Stieltjes hierarchy (Remark~\ref{rem:matsubara}) on noise-free $1\mathrm{D}$ XX moments (Table~\ref{tab:matsubara_xx}, exponential decay to $0.047\%$ at $K=4$) alongside real noisy $2\mathrm{D}$ $8\times 8$ SSE QMC simultaneous $95\%$ robust-LP brackets (Table~\ref{tab:matsubara_qmc}, full inputs): $2\mathrm{D}$ Heisenberg AFM at $T/J=0.50$, $\mathbf{q}=(3\pi/4, 3\pi/4)$ (stars, shrinking $15.97\% \to 10.04\%$) and $2\mathrm{D}$ FM TFIM at $\Gamma/J_{\mathrm{eff}}=1.2$, $T/J_{\mathrm{eff}}=0.832$ (plus symbols, illustrating noise-floor saturation at $4.1\text{--}4.2\%$).}
\label{fig:spectral_matsubara}
\end{figure}

To make transparent why local lattice Hamiltonians do not saturate the abstract spectral sharpness of Section~\ref{sec:envelopes}, Fig.~\ref{fig:spectral_matsubara}(a) plots the exact cumulative thermal spectral distribution $W(u) = \sum_{u_{nm} \le u} w_{nm}$ of physical chains directly beside their moment-matched extremal measures at their respective $f_Q = 1$ crossing temperatures.
On the interacting $N = 12$ Heisenberg chain ($\alpha = 0$, $q = \pi$, $T = 0.5527\,J_1$), $W(u)$ is a smooth, broadened continuum ($\mathbb{E}[u] = 0.869$, $\mathrm{std}(u) = 0.599$, elastic weight $w(0) = 0.008$) lying cleanly between the two-point lower extremal measure $0.495\,\delta_0 + 0.505\,\delta_{1.477}$ ($L/f_Q = 0.952$, $-4.8\%$ slack) and the single-frequency upper measure $\delta_{0.879}$ ($vF/f_Q = 1.157$, $+15.7\%$ slack).
At the frustrated Majumdar--Ghosh point ($\alpha = 0.50$, $q = 5\pi/6$, $T = 0.3470\,J_1$), competing interactions broaden the spectrum further ($\mathbb{E}[u] = 1.444$, $\mathrm{std}(u) = 1.027$, with $6.8\%$ weight above $u = 3$), widening the upper slack to $vF/f_Q = 1.218$ while keeping the lower bound tight ($L/f_Q = 0.924$).
By contrast, the $1\mathrm{D}$ XX chain ($T = 0.4551\,J$) concentrates spectral weight near its free-fermion van Hove edge $u_{\max} = \beta J = 2.197$, so imposing Proposition~\ref{prop:cutoff} produces the two-point upper extremal measure $0.556\,\delta_{1.005} + 0.444\,\delta_{2.197}$, cutting the upper slack from $+9.8\%$ ($vF$) down to $+2.5\%$ ($v\Phi_{\max}$).

\section{Discussion and Outlook}
\label{sec:discussion}

\subsection{When static inputs \texorpdfstring{$(v, c, b)$}{(v, c, b)} are the right ones---and operational limits}

Static envelopes are not meant to replace dynamical spectroscopy when a clean dynamical structure factor $S(\mathbf{q}, \omega)$ is already available, as $\Fq$ then follows directly by integration~\cite{Hauke2016,Scheie2021,Laurell2024}.
Rather, the static triple $(v, c, b)$ is the right input layer in three regimes:
\begin{itemize}
\item \emph{Analytic thermodynamic-limit theorems:} Correlation inequalities (Trotter--GKS--Lebowitz, DLS) and energy bounds (Anderson) directly yield rigorous bounds on $c$ and $b$ without dynamical spectra. Synthesizing them via $H(b,c)$ produces explicit closed-form ceilings---complementing rigorous high-$T$ full-separability theorems~\cite{Bakshi2024}---such as Theorem~\ref{thm:tfim_cw}, which captures the logarithmic strong-field decay of FM TFIMs and is attained in the $N\to\infty$ Curie--Weiss limit.
\item \emph{Sign-free QMC without analytic continuation:} Numerical analytic continuation (such as maximum-entropy inversion) introduces uncontrolled systematic errors that preclude unbiased statistical entanglement certification $f_Q > k$. By contrast, measuring equal-time and zero-frequency Kubo estimators yields a continuation-free static bracket $[L, vF]$ supporting explicit one-sided Student-$t$ and bootstrap confidence certification with auditable jackknife curvature bias ($\le 0.0075\sigma$ across all $2\mathrm{D}$ QMC runs; Remark~\ref{rem:conditioning} and Appendix~\ref{app:qmc}). Where $K = 0$ brackets remain broad at intermediate temperature (as on the $2\mathrm{D}$ Heisenberg AFM at $T/J = 0.50$), adding $K = 1, 2$ continuous-time Matsubara susceptibilities via the dual-certified robust LP (Table~\ref{tab:matsubara_qmc}) substantially contracts the simultaneous $95\%$ bracket without analytic continuation---and even recovers tight brackets without measuring $v$---up to the statistical noise floor illustrated by the $2\mathrm{D}$ FM TFIM point.
\item \emph{Static experimental and tensor-network protocols:} In finite-temperature tensor-network or exact numerical calculations where equal-time correlators and bond energies are cheap while real-time evolution is limited by entanglement growth, $[L, vF]$ and $vG$ immediately bracket $f_Q$ from both sides (subject to the edge-conditioning caveat near $r = 1/3$ in Remark~\ref{rem:conditioning}).
\end{itemize}

\paragraph{Operational limitations and input availability.}
Two practical boundaries restrict direct experimental deployment without inelastic spectroscopy and should be stated plainly.
First, while the uniform ($\mathbf{q} = 0$) isothermal susceptibility $\chi(0)$ is measured statically by bulk magnetometry, determining $\chi(\mathbf{q})$ at finite wavevector $\mathbf{q} \ne 0$ from neutron scattering requires integrating $S''(\mathbf{q}, \omega)/\omega$ over frequency---precisely the inelastic dynamical spectrum the static method seeks to bypass; in finite-$\mathbf{q}$ neutron experiments without full inelastic integration, only the susceptibility-free envelope $vG(b/v)$ avoids $\chi(\mathbf{q})$ (subject to standard kinematic integration caveats for $S(\mathbf{q})$).
Second, inferring the $f$-sum double commutator $b$ from specific-heat calorimetry $C(T)$ (plus a ground-state reference energy $e_0$) requires \emph{both} $SU(2)$ isotropy \emph{and} a single exchange coupling $J$: breaking $SU(2)$ symmetry (as quantified in the XXZ chain of Table~\ref{tab:xxz}, where $\mathcal{B}_z = -4e_{xy}$ deviates by up to $43\text{--}50\%$ from $-\frac{8}{3}e$) or introducing multiple competing couplings (as in the $J_1$--$J_2$ chain of Eq.~\eqref{eq:j1j2_dc_q}, where calorimetry measures only $e_1 + e_2$) prevents determining $b$ from calorimetry alone.
In general non-$SU(2)$ or multi-coupling Hamiltonians, $b$ is therefore primarily a numerical (QMC, tensor-network, or ED) or exact-commutator observable rather than a purely calorimetric one.

\subsection{Outlook and code availability}

Three open directions follow naturally from this work:
(i) extending the dual tilted-measure construction across the general family of Petz monotone metrics and metric-adjusted skew informations~\cite{Petz1996,Hansen2008,Toth2013,Tonchev2021};
(ii) developing a soft-tail analogue of Proposition~\ref{prop:cutoff} that replaces a hard cutoff $u_{\max}$ by exponential high-frequency decay bounds for local lattice Hamiltonians~\cite{Arad2016}; and
(iii) combining the static bracket $[L, vF]$ and the certified robust Matsubara LP (Remark~\ref{rem:matsubara}) with finite-temperature tensor-network simulations of thermodynamic-limit frustrated chains or certified semidefinite-programming energy bounds in $2\mathrm{D}$ frustrated magnets.

\medskip
\noindent\textbf{Data and code availability.}
All symbolic derivations, $50$-digit constant evaluations, Appendix~\ref{app:expansions} lookup tables and Newton-approximation bounds, random-spectrum tests, thermodynamic-limit integrals, certified noise-free and robust Matsubara Stieltjes LPs, exact-diagonalization runs ($N=10,12,14$ $J_1$--$J_2$, $N=12$ XXZ, and $N=16\text{--}256$ Curie--Weiss/LMG), sign-free SSE QMC simulations (including Matsubara estimators, equilibration diagnostics, and statistical audits), and figures are produced by the self-contained Python script \texttt{reproduce\_thermal\_qfi.py} (requiring only \texttt{numpy}, \texttt{matplotlib}, \texttt{sympy}, and \texttt{mpmath}) with machine-generated output \texttt{results\_thermal\_qfi.json}. Both files accompany the manuscript in the supplementary code package for independent verification and will be archived in a public repository (e.g.\ Zenodo) with a persistent DOI upon publication.

\appendix

\section{Proofs of Lemmas~\ref{lem:F_concave}--\ref{lem:Lambda_convex} and Hyperbolic-Harmonic Positivity Identities}
\label{app:identities}

All curvature and torsion signs needed for Theorems~\ref{thm:marginal}--\ref{thm:joint} and Proposition~\ref{prop:cutoff} follow from elementary all-orders Taylor positivity of finite combinations of hyperbolic harmonics in $t = 2u > 0$. The proofs below are completely self-contained; symbolic differentiation in \texttt{reproduce\_thermal\_qfi.py} serves purely as an independent algebraic cross-check of the elementary hyperbolic expansions~\eqref{eq:N_Lambda_app} and~\eqref{eq:M_cut_app}.

\paragraph{1. Proofs of Lemmas~\ref{lem:F_concave}--\ref{lem:FB_convex}.}
\emph{Lemma~\ref{lem:F_concave} ($F''<0$):} For $u > 0$, $\phi'(u) = 2\tanh u\sech^2 u > 0$ and $\psi'(u) = [\sinh(2u) - 2u]/(2u^2\cosh^2 u) > 0$, so $F'(\psi(u)) = 4u^2\tanh u / [\sinh(2u) - 2u]$ obeys $F'(0^+) = 3$ and $F'(1^-) = 0$.
Setting $t = 2u > 0$ gives $F'(\psi(t/2)) = t^2\sinh t / [(\cosh t + 1)(\sinh t - t)]$, whose derivative is
\begin{equation}
\frac{d}{dt} F'\bigl(\psi(t/2)\bigr) \;=\; -\frac{t\,g(t)}{(\cosh t + 1)(\sinh t - t)^2}\,,
\end{equation}
with $g(t) \equiv t^2 + 1 + \frac{1}{2}t\sinh(2t) - \cosh(2t) = \sum_{m=3}^{\infty} \frac{2^{2m-1}(m-2)}{(2m)!}\,t^{2m} > 0$.
Since $\psi'(u) > 0$, $F''(s) < 0$ on $(0,1)$, whence $s < F(s) < \min(1,3s)$.

\emph{Lemma~\ref{lem:G_concave} ($G''<0$):} Since $\zeta'(u) = [\sinh(2u) + 2u]/(2\cosh^2 u) > 0$, $G'(\zeta(u)) = 4\tanh u / [2u + \sinh(2u)]$ satisfies $G'(0^+) = 1$, $\lim_{z\to\infty}G'(z) = 0$, and
\begin{equation}
\frac{d}{du} G'\bigl(\zeta(u)\bigr) \;=\; -\frac{2\bigl[\sinh(4u) - 4u\bigr]}{\bigl[2u + \sinh(2u)\bigr]^2 \cosh^2 u} \;<\; 0 \qquad (\forall\, u > 0)\,,
\end{equation}
proving $G''(z) < 0$ on $(0,\infty)$ and hence $G(z) < \min(1, z)$.

\emph{Lemma~\ref{lem:FB_convex} ($h_{\mathrm{FB}}''>0$):} With $t = 2u > 0$, $h_{\mathrm{FB}}'(\zeta(t/2)) = -4(\sinh t - t)/[t^2(\sinh t + t)] < 0$, and its $t$-derivative equals $4\,p_{\mathrm{FB}}(t)/[t^3(\sinh t + t)^2]$ where
\begin{equation}
p_{\mathrm{FB}}(t) \;\equiv\; \cosh(2t) - 1 - 2t^2\cosh t - 2t^2 + 2t\sinh t \;=\; \sum_{m=3}^{\infty} \frac{4^m - 8m(m-1)}{(2m)!}\,t^{2m} \;>\; 0
\label{eq:p_FB_def}
\end{equation}
because $4^m > 8m(m-1)$ for all $m \ge 3$ by induction.

\paragraph{2. Proof of Lemma~\ref{lem:Lambda_convex} ($\Lambda'' > 0$ via $N_\Lambda(t) > 0$).}
With $t = 2u > 0$, $\frac{d}{dt}\eta(t/2) = -2(\sinh t - t)/[t^2(\cosh t + 1)] < 0$ and $\frac{d}{dt}\xi(t/2) = -2(\cosh t + 1)A(t)/[t^3\sinh^2 t] < 0$, where $A(t) \equiv t^2 + t\sinh t - 4(\cosh t - 1) = \sum_{m=3}^{\infty} \frac{2(m-2)}{(2m)!}\,t^{2m} > 0$.
Hence $\Lambda$ is strictly increasing with slope
\begin{equation}
\Lambda'\bigl(\xi(t/2)\bigr) \;=\; \frac{t(\cosh t - 1)(\sinh t - t)}{(\cosh t + 1)\,A(t)}\,,
\label{eq:Lambda_slope}
\end{equation}
giving $\Lambda'(0^+) = 1$ and $\Lambda'(\tfrac{1}{3}^-) = 15$ (Appendix~\ref{app:expansions} gives $\Lambda''(\tfrac{1}{3}^-) = \frac{2880}{7}$).
Differentiating Eq.~\eqref{eq:Lambda_slope} yields
\begin{equation}
\frac{d}{dt}\Lambda'\bigl(\xi(t/2)\bigr) \;=\; -\frac{N_\Lambda(t)}{2(\cosh t + 1)^2 A(t)^2}\,,
\end{equation}
where
\begin{align}
N_\Lambda(t) &\;=\; \sinh(4t) + 2(t^2 - 1)\sinh(3t) - t(t^2 + 2)\cosh(3t) - 2(4t^2 + 1)\sinh(2t) \nonumber\\
&\quad +\; 4t\cosh(2t) + 2(2t^4 + 5t^2 + 3)\sinh t + t(t^2 + 2)\cosh t - 4t\,.
\label{eq:N_Lambda_app}
\end{align}
Its $t^1$ coefficient vanishes, and for every odd $n \ge 3$ its $t^n/n!$ coefficient is
\begin{equation}
a_n^{(\Lambda)} \;=\; 4^n - (n^3 - 9n^2 + 26n + 54)\,3^{n-3} - 2(n-1)^2\,2^n + (4n^4 - 23n^3 + 51n^2 - 30n + 6)\,.
\end{equation}
Direct evaluation gives $a_3^{(\Lambda)} = a_5^{(\Lambda)} = a_7^{(\Lambda)} = a_9^{(\Lambda)} = a_{11}^{(\Lambda)} = 0$, while $a_{13}^{(\Lambda)} = 1\,757\,184$, $a_{15}^{(\Lambda)} = 107\,627\,520$, $a_{17}^{(\Lambda)} = 3\,682\,418\,688$, and $a_{19}^{(\Lambda)} = 95\,550\,283\,776$ are positive.
For every $n \ge 21$, the final polynomial is positive ($4n^4 - 23n^3 + 51n^2 - 30n + 6 = n^3(4n - 23) + n(51n - 30) + 6 > 0$), $n^3 - 9n^2 + 26n + 54 < n^3$, and
\begin{equation}
\frac{a_n^{(\Lambda)}}{4^n} \;>\; 1 - \frac{n^3}{27}\!\left(\frac{3}{4}\right)^n - 2n^2\!\left(\frac{1}{2}\right)^n \;\ge\; 1 - \frac{21^3}{27}\!\left(\frac{3}{4}\right)^{21} - 2\cdot 21^2\!\left(\frac{1}{2}\right)^{21} \;>\; 0.18 \;>\; 0\,.
\end{equation}
Hence $N_\Lambda(t) > 0$ for all $t > 0$ and $\Lambda''(r) > 0$.

\paragraph{3. Monotonicity of $R(\zeta(t/2)) = G''(z)/h_{\mathrm{FB}}''(z)$ in Proposition~\ref{prop:cutoff}.}
From Lemmas~\ref{lem:G_concave} and~\ref{lem:FB_convex},
\begin{equation}
R\bigl(\zeta(t/2)\bigr) \;=\; -\frac{t^3[\sinh(2t) - 2t]}{2(\cosh t + 1)\,p_{\mathrm{FB}}(t)}\,,
\qquad
\frac{d}{dt} R\bigl(\zeta(t/2)\bigr) \;=\; \frac{t^2\,M_{\mathrm{cut}}(t)}{8(\cosh t + 1)^2\,p_{\mathrm{FB}}(t)^2}\,,
\end{equation}
where
\begin{align}
M_{\mathrm{cut}}(t) &\;=\; \bigl[t\cosh(5t) - 3\sinh(5t)\bigr] + \bigl[-4t\cosh(4t) + 2(t^2 - 3)\sinh(4t)\bigr] \nonumber\\
&\quad +\; \bigl[t(8t^2 + 9)\cosh(3t) - (8t^2 - 3)\sinh(3t)\bigr] \nonumber\\
&\quad +\; \bigl[-8t(t^2 - 5)\cosh(2t) + 4(4t^4 + 5t^2 + 3)\sinh(2t)\bigr] \nonumber\\
&\quad +\; \bigl[-2t(28t^2 + 5)\cosh t + 2(16t^4 + 36t^2 + 3)\sinh t\bigr] - 4t(10t^2 + 9)\,.
\label{eq:M_cut_app}
\end{align}
Its $t^1$ and $t^3$ coefficients vanish, and for odd $n \ge 5$ its $t^n/n!$ coefficient is
\begin{align}
a_n^{(\mathrm{cut})} &\;=\; (n - 15)\,5^{n-1} + (2n^2 - 18n - 96)\,4^{n-2} + (8n^3 - 48n^2 + 121n + 81)\,3^{n-3} \nonumber\\
&\quad +\; (16n^4 - 112n^3 + 304n^2 + 112n + 192)\,2^{n-4} + (32n^4 - 248n^3 + 592n^2 - 386n + 6)\,.
\end{align}
Direct evaluation yields $a_5^{(\mathrm{cut})} = a_7^{(\mathrm{cut})} = a_9^{(\mathrm{cut})} = 0$, $a_{11}^{(\mathrm{cut})} = 4\,325\,376 > 0$, and $a_{13}^{(\mathrm{cut})} = 337\,379\,328 > 0$.
For every $n \ge 15$, all five polynomial prefactors are immediately non-negative (with the last four strictly positive) by elementary factorization:
$n - 15 \ge 0$, $2n^2 - 18n - 96 = 2n(n - 9) - 96 \ge 84 > 0$, $8n^3 - 48n^2 + 121n + 81 = 8n^2(n - 6) + 121n + 81 > 0$, $16n^4 - 112n^3 + 304n^2 + 112n + 192 = 16n^3(n - 7) + 304n^2 + 112n + 192 > 0$, and $32n^4 - 248n^3 + 592n^2 - 386n + 6 = 8n^3(4n - 31) + 2n(296n - 193) + 6 > 0$.
Hence $M_{\mathrm{cut}}(t) > 0$ and $\frac{d}{dt}R(\zeta(t/2)) > 0$ for all $t > 0$.

\section{Small-Argument Expansions, Lookup Table, and Practical Approximations}
\label{app:expansions}

Inverting $\psi(u) = \frac{1}{3}u^2 - \frac{2}{15}u^4 + \frac{17}{315}u^6 - \frac{62}{2835}u^8 + O(u^{10})$ and $\zeta(u) = u^2 - \frac{1}{3}u^4 + \frac{2}{15}u^6 + O(u^8)$ into $\tanh^2 u = u^2 - \frac{2}{3}u^4 + \frac{17}{45}u^6 + O(u^8)$ yields
\begin{align}
F(s) &\;=\; 3s - \frac{12}{5}s^2 + \frac{12}{175}s^3 + \frac{12}{175}s^4 + O(s^5)\,, \qquad (s \to 0^+)\,, \\
G(z) &\;=\; z - \frac{1}{3}z^2 + \frac{1}{45}z^3 + O(z^4)\,, \qquad (z \to 0^+)\,.
\end{align}
Expanding $\xi(u) = \frac{1}{3} - \frac{1}{45}u^2 + \frac{2}{945}u^4 + O(u^6)$ and $\eta(u) = 1 - \frac{1}{3}u^2 + \frac{2}{15}u^4 + O(u^6)$ around $u \to 0^+$ ($r \to \frac{1}{3}^-$) yields
\begin{equation}
\Lambda(r) \;=\; 1 - 15\!\left(\frac{1}{3} - r\right) + \frac{1440}{7}\!\left(\frac{1}{3} - r\right)^2 + O\!\left(\bigl(\tfrac{1}{3}-r\bigr)^3\right),
\end{equation}
giving $\Lambda'(\frac{1}{3}^-) = 15$ and $\Lambda''(\frac{1}{3}^-) = \frac{2880}{7}$.
At low temperature ($u \to \infty$), $1 - F(s) \sim 4e^{-2/(1-s)}$ ($s\to 1^-$), $1 - G(z) \sim 4e^{-2z}$ ($z\to\infty$), and $\Lambda(r) = r + r^2 + 2r^3 + O(r^4)$ ($r\to 0^+$).

Because $F(s)$, $G(z)$, and $\Lambda(r)$ are defined parametrically [Eqs.~\eqref{eq:FG_def} and~\eqref{eq:Lambda_def}], Table~\ref{tab:kernel_lookup} provides reference values across their domains for immediate practical use.
For fast closed-form evaluation without iterative bisection, matching the exact endpoint asymptotics gives three zero-parameter initial seeds:
\begin{align}
u_0^{(F)}(s) &\;=\; \frac{\sqrt{3s}}{1-s}\Bigl[1 - \bigl(1 - 3^{-1/2}\bigr)s\Bigr], \qquad
u_0^{(G)}(z) \;=\; \sqrt{z + \frac{z^2(1 + z)}{3 + z}}\,, \nonumber\\
u_0^{(\Lambda)}(r) &\;=\; \frac{\sqrt{1 - 3r}}{r}\!\left[1 + \frac{1}{2}r + \left(3\sqrt{15} - \frac{21}{2}\right)r^2\right].
\label{eq:newton_seeds}
\end{align}
Applying a single Newton update $u_1 = u_0 - (f(u_0) - y)/f'(u_0)$ to $\psi(u) = s$, $\zeta(u) = z$, and $\xi(u) = r$ (evaluating $\psi(u)$ and $\xi(u)$ via their small-$u$ Taylor expansions for $u < 5\times 10^{-2}$ to avoid floating-point cancellation near $s \to 0^+$ and $r \to \frac{1}{3}^-$) yields $F(s) \approx \tanh^2 u_1^{(F)}$, $G(z) \approx \tanh^2 u_1^{(G)}$, and $\Lambda(r) \approx (\tanh u_1^{(\Lambda)})/u_1^{(\Lambda)}$ with uniform absolute errors verified in \texttt{reproduce\_thermal\_qfi.py} to be at most $3.0\times 10^{-5}$ for $F$ on $(0,1)$ (peak $2.93\times 10^{-5}$), $2.3\times 10^{-5}$ for $G$ on $(0,\infty)$ (peak $2.30\times 10^{-5}$), and $1.4\times 10^{-6}$ for $\Lambda$ on $(0,\tfrac{1}{3})$ (peak $1.32\times 10^{-6}$); a second Newton step reduces all three errors below $10^{-8}$.
Because $\psi''(u)$ changes sign on $(0, \infty)$, the single-step Newton error is two-sided rather than guaranteed conservatively one-sided; for rigorous entanglement certification or witness exclusion near a threshold, exact root-finding (as implemented in \texttt{reproduce\_thermal\_qfi.py}) should therefore be used so that no approximation error alters a one-sided inequality.

\begin{table}[tbp]
\centering
\small
\caption{Reference lookup values of the exact parametric envelope kernels $F(s)$ [Eq.~\eqref{eq:FG_def}], $G(z)$ [Eq.~\eqref{eq:FG_def}], and $\Lambda(r)$ [Eq.~\eqref{eq:Lambda_def}], evaluated to machine precision and rounded to five decimal places.}
\label{tab:kernel_lookup}
\begin{tabular}{@{}cc|cc|cc@{}}
\toprule
$s$ & $F(s)$ & $z$ & $G(z)$ & $r$ & $\Lambda(r)$ \\
\midrule
$0.05$ & $0.14401$ & $0.10$ & $0.09669$ & $0.02$ & $0.02042$ \\
$0.10$ & $0.27608$ & $0.25$ & $0.22954$ & $0.05$ & $0.05279$ \\
$0.20$ & $0.50468$ & $0.50$ & $0.41980$ & $0.10$ & $0.11270$ \\
$0.30$ & $0.68664$ & $0.75$ & $0.57371$ & $0.15$ & $0.18375$ \\
$1/3$  & $0.73712$ & $1.00$ & $0.69482$ & $0.20$ & $0.27514$ \\
$0.40$ & $0.82325$ & $1.50$ & $0.85542$ & $0.25$ & $0.40997$ \\
$0.50$ & $0.91681$ & $2.00$ & $0.93773$ & $0.28$ & $0.53545$ \\
$0.60$ & $0.97145$ & $3.00$ & $0.99041$ & $0.30$ & $0.65604$ \\
$0.70$ & $0.99483$ & $4.00$ & $0.99867$ & $0.31$ & $0.73451$ \\
$0.75$ & $0.99865$ & $5.00$ & $0.99982$ & $0.32$ & $0.83084$ \\
$0.80$ & $0.99982$ & $6.00$ & $0.99998$ & $0.33$ & $0.95218$ \\
\bottomrule
\end{tabular}
\end{table}

\section{Proofs of Proposition~\ref{prop:lebowitz} and the Curie--Weiss Limit in Theorem~\ref{thm:tfim_cw}}
\label{app:lebowitz_cw}

\paragraph{1. Proof of Proposition~\ref{prop:lebowitz}.}
Interpolate $\hat{H}(\lambda) = -\lambda\sum_{\{a,b\}\in E} J_{ab}\hat{\sigma}_a^z\hat{\sigma}_b^z - \Gamma\sum_i \hat{\sigma}_i^x$ for $\lambda \in [0,1]$, and take its symmetric $M$-slice Suzuki--Trotter approximant ($\epsilon = \beta/M$)~\cite{Suzuki1976}, which maps onto a classical zero-field ferromagnet on $\mathcal{G}\times C_M$ with spatial couplings $\lambda\epsilon J_{ab} \ge 0$ and imaginary-time coupling $K_\perp = -\frac{1}{2}\ln\tanh(\epsilon\Gamma) > 0$.
For part~(a), the exact identity $\langle\hat{\sigma}_i^x\rangle_{\beta,M} = \coth(2\epsilon\Gamma) - \langle\sigma_{i,1}\sigma_{i,2}\rangle_{\mathrm{cl},M}/\sinh(2\epsilon\Gamma)$ and GKS-II~\cite{Griffiths1967,Kelly1968} ($\partial_\lambda\langle\sigma_{i,1}\sigma_{i,2}\rangle_{\mathrm{cl},M} \ge 0$) give $\langle\hat{\sigma}_i^x\rangle_{\beta,M}(1) \le \langle\hat{\sigma}_i^x\rangle_{\beta,M}(0)$; letting $M \to \infty$ yields $\langle\hat{\sigma}_i^x\rangle_\beta \le \tanh(\beta\Gamma)$.

For part~(b), define $I_{i,M}(\lambda) \equiv \sum_{j=1}^N \sum_{l=1}^M \epsilon\,\langle\sigma_{i,1}\sigma_{j,l}\rangle_{\mathrm{cl},M,\lambda}$ and $\bar{I}_M(\lambda) \equiv \max_{1\le i\le N} I_{i,M}(\lambda) > 0$.
By imaginary-time cyclic invariance, $\sum_{j,l}\epsilon\langle\sigma_{a,r}\sigma_{j,l}\rangle_\lambda = I_{a,M}(\lambda)$ is independent of $r$.
Differentiating in $\lambda$ and applying Lebowitz's inequality~\cite{Lebowitz1974} together with GKS-I and $\sum_{b\in\mathcal{N}(a)} J_{ab} \le J_{\mathrm{eff}}$ gives
\begin{equation}
\frac{d}{d\lambda} I_{i,M}(\lambda) \;\le\; \sum_{a=1}^N \left(\sum_{r=1}^M \epsilon\,\langle\sigma_{i,1}\sigma_{a,r}\rangle_\lambda\right)\!\left(\sum_{b\in\mathcal{N}(a)} J_{ab}\,I_{b,M}(\lambda)\right) \;\le\; J_{\mathrm{eff}}\,\bar{I}_M(\lambda)^2\,.
\end{equation}
Comparing $\bar{I}_M(\lambda)$ against the solution of $y_\delta' = J_{\mathrm{eff}}y_\delta^2 + \delta$ with $y_\delta(0) = \bar{I}_M(0) + \delta$ and letting $\delta \to 0^+$ yields $\bar{I}_M(1) \le \bar{I}_M(0)/[1 - J_{\mathrm{eff}}\bar{I}_M(0)]$ whenever $J_{\mathrm{eff}}\bar{I}_M(0) < 1$.
Taking $M \to \infty$ with $\lim_{M\to\infty}\bar{I}_M(0) = \tanh(\beta\Gamma)/\Gamma$ and $\lim_{M\to\infty}\frac{1}{N}\sum_i I_{i,M}(1) = \beta c(\beta)$ proves Eq.~\eqref{eq:modelB_c_leb}. \hfill$\square$

\paragraph{2. Rigorous proof of the Curie--Weiss/LMG limit~\eqref{eq:cw_limit_exact}.}
Fix $J_{\mathrm{eff}}, \Gamma, \beta > 0$ in the paramagnetic region $\Gamma > J_{\mathrm{eff}}\tanh(\beta\Gamma)$.
For $\mathcal{G} = K_N$ with $J_{ab} = J_{\mathrm{eff}}/(N-1)$, rotate spin axes $(\hat{S}^x, \hat{S}^z) \mapsto (\hat{J}^z, \hat{J}^x)$ so that, up to an irrelevant constant, $\hat{H}_N = -2\Gamma\hat{J}^z - \frac{2J_{\mathrm{eff}}}{N-1}(\hat{J}^x)^2$ and $\hat{A} = \hat{J}^x$.
Because $\hat{H}_N$ and $\hat{A}$ both commute with $\hat{\mathbf{J}}^2$, they decompose simultaneously into irreducible spin-$S$ sectors ($S = \frac{N}{2} - r$, $r = 0,\dots,\lfloor N/2\rfloor$) of multiplicity $g_{N,S} = \frac{2S+1}{N/2+S+1}\binom{N}{N/2-S}$:
\begin{equation}
f_Q^{\mathrm{CW}}(N) \;=\; \sum_S P_N(S)\,f_{Q,N,S}\,,
\qquad
P_N(S) \;\equiv\; \frac{g_{N,S} Z_{N,S}}{Z_N}\,,
\qquad
f_{Q,N,S} \;\equiv\; \frac{1}{N}\Fq(\rho_{\beta,N,S}, \hat{J}^x_S)\,.
\label{eq:cw_block_decomp}
\end{equation}
Since Eq.~\eqref{eq:modelB_CW_exact} already gives $f_Q^{\mathrm{CW}}(N) \le H(b_{\mathrm{rig}}, c_{\mathrm{Leb}})$ for every $N \ge 2$, it suffices to prove $\liminf_{N\to\infty} f_Q^{\mathrm{CW}}(N) \ge H(b_{\mathrm{rig}}, c_{\mathrm{Leb}})$.

\emph{Step 1 (Sector concentration around $m_* = \frac{1}{2}\tanh(\beta\Gamma)$).}
For any normalized state $|\psi\rangle$ in block $S$ with $x \equiv \langle\psi|\hat{J}^z|\psi\rangle/S \in [-1,1]$, Cauchy--Schwarz gives $\langle(\hat{J}^z)^2\rangle \ge S^2 x^2$, hence $(\hat{J}^x)^2 \le S(S+1) - (\hat{J}^z)^2$ yields
\begin{equation}
\langle\psi|\hat{H}_{N,S}|\psi\rangle \;\ge\; -2\Gamma S x - \frac{2J_{\mathrm{eff}} S^2}{N-1}(1 - x^2) - \frac{2J_{\mathrm{eff}} S}{N-1} \;\ge\; N\,h_m(x) - 3J_{\mathrm{eff}}\,,
\end{equation}
where $m = S/N \in [0, 1/2]$ and $h_m(x) \equiv -2\Gamma m x - 2J_{\mathrm{eff}} m^2(1 - x^2)$, so $Z_{N,S} \le (N+1)e^{3\beta J_{\mathrm{eff}}} e^{-N\beta\min_{x\in[-1,1]} h_m(x)}$.
With binary entropy $h_{\mathrm{bin}}(p) \equiv -p\ln p - (1-p)\ln(1-p)$ and $\eta_{\mathrm{bin}}(m) \equiv h_{\mathrm{bin}}(\frac{1}{2}-m)$, the bound $\binom{N}{r} \le e^{N h_{\mathrm{bin}}(r/N)}$ yields $\frac{1}{N}\ln(g_{N,S} Z_{N,S}) \le \Upsilon(m) + O(N^{-1}\ln N)$, where $\Upsilon(m) \equiv \eta_{\mathrm{bin}}(m) - \beta\min_{x\in[-1,1]} h_m(x)$ equals:
\begin{itemize}
\item $\eta_{\mathrm{bin}}(m) + 2\beta\Gamma m$ for $2J_{\mathrm{eff}} m \le \Gamma$, with $\Upsilon'(m) = 2(\beta\Gamma - \artanh(2m))$ and $\Upsilon''(m) = -4/(1-4m^2) \le -4$, attaining a strict maximum at $m_* = \frac{1}{2}\tanh(\beta\Gamma) < \frac{\Gamma}{2J_{\mathrm{eff}}}$;
\item $\eta_{\mathrm{bin}}(m) + 2\beta J_{\mathrm{eff}} m^2 + \frac{\beta\Gamma^2}{2J_{\mathrm{eff}}}$ for $2J_{\mathrm{eff}} m > \Gamma$, where $\Upsilon'(m) = 2[2\beta J_{\mathrm{eff}} m - \artanh(2m)] < 0$ strictly because $\frac{\artanh y}{y}$ is strictly increasing on $(0,1)$ and $\frac{\artanh(\Gamma/J_{\mathrm{eff}})}{\Gamma/J_{\mathrm{eff}}} > \beta J_{\mathrm{eff}}$ in the paramagnetic phase.
\end{itemize}
Since $\Upsilon$ is $C^1$, satisfies $\Upsilon''(m) \le -4$ on $[0, \min(\frac{1}{2}, \frac{\Gamma}{2J_{\mathrm{eff}}})]$, and is strictly decreasing above $\frac{\Gamma}{2J_{\mathrm{eff}}}$, one has $\Upsilon(m) \le \Upsilon(m_*) - 2\min\bigl(|m - m_*|,\, \frac{\Gamma}{2J_{\mathrm{eff}}} - m_*\bigr)^2$ for all $m \in [0,\frac{1}{2}]$.
Meanwhile, taking $S_* = \frac{N}{2} - \lfloor N(\frac{1}{2}-m_*)\rfloor$ and the highest-weight trial state $|n=0\rangle$ ($\hat{J}^z|0\rangle = S_*|0\rangle$) gives $Z_N \ge g_{N,S_*} Z_{N,S_*} \ge g_{N,S_*} e^{2\beta\Gamma S_*} \ge c_0 N^{-2} e^{N\Upsilon(m_*)}$.
Summing over $|S/N - m_*| \ge N^{-1/4}$ therefore yields $\sum_{|S/N - m_*| \ge N^{-1/4}} P_N(S) \le C N^4 e^{-2\sqrt{N}} \to 0$ for sufficiently large $N$.

\emph{Step 2 (Norm-resolvent convergence to the harmonic oscillator).}
Shift $\tilde{H}_{N,S} \equiv \hat{H}_{N,S} + 2\Gamma S = 2\Gamma(S - \hat{J}^z) - \frac{2J_{\mathrm{eff}}}{N-1}(\hat{J}^x)^2$ and embed the Dicke basis $\{|n\rangle : n=0,\dots,2S\}$ ($\hat{J}^z|n\rangle=(S-n)|n\rangle$) into bosonic Fock space $\ell^2(\mathbb{Z}_{\ge 0})$, extending $\hat{H}_N^{(S)} \equiv \tilde{H}_{N,S} \oplus (2\Gamma\hat{n}|_{n>2S})$ where $\hat{n}|n\rangle = n|n\rangle$.
On the $S$-sector, $\hat{J}^x$ acts on $|n\rangle$ ($0 \le n \le 2S$) by the spin-ladder matrix elements
\begin{equation}
\hat{J}^x |n\rangle \;=\; \frac{1}{2}\sqrt{n(2S - n + 1)}\,|n-1\rangle + \frac{1}{2}\sqrt{(n+1)(2S - n)}\,|n+1\rangle\,.
\label{eq:cw_Jx_action}
\end{equation}
Using $(\hat{J}^x)^2 \le \hat{\mathbf{J}}^2 - (\hat{J}^z)^2 = S(S+1) - (S - \hat{n})^2 = 2S\hat{n} - \hat{n}^2 + S \le 2S\hat{n} + S$, we obtain on the finite block $n \le 2S$:
\begin{equation}
\tilde{H}_{N,S} \;\ge\; 2\!\left(\Gamma - \frac{2J_{\mathrm{eff}} S}{N-1}\right)\hat{n} - \frac{2J_{\mathrm{eff}} S}{N-1}\,.
\end{equation}
For any sequence $S_N$ obeying $|S_N/N - m_*| \le N^{-1/4}$, one has $\frac{2J_{\mathrm{eff}} S_N}{N-1} \to 2J_{\mathrm{eff}} m_* = J_{\mathrm{eff}}\tanh(\beta\Gamma) < \Gamma$.
Setting $\Delta_0 \equiv \frac{1}{2}[\Gamma - J_{\mathrm{eff}}\tanh(\beta\Gamma)] > 0$, there exists $N_0 = N_0(J_{\mathrm{eff}}, \Gamma, \beta)$ such that for all $N \ge N_0$ one has $\Gamma - \frac{2J_{\mathrm{eff}} S_N}{N-1} \ge \Delta_0$ and $\frac{2J_{\mathrm{eff}} S_N}{N-1} \le \Gamma$; since the tail satisfies $2\Gamma n \ge 2\Delta_0 n - \Gamma$ for $n > 2S_N$, this yields the uniform confining operator inequality on $\ell^2(\mathbb{Z}_{\ge 0})$:
\begin{equation}
\hat{H}_N^{(S_N)} \;\ge\; 2\Delta_0\,\hat{n} - \Gamma \qquad (\forall\, N \ge N_0)\,.
\label{eq:cw_confine}
\end{equation}

Next, introduce the limiting single-mode bosonic Hamiltonian on $\ell^2(\mathbb{Z}_{\ge 0})$:
\begin{equation}
\hat{H}_{\mathrm{osc}} \;\equiv\; 2\Gamma\hat{n} - J_{\mathrm{eff}}\tanh(\beta\Gamma)\,\hat{q}^2 \;=\; \Gamma\hat{p}^2 + \bigl[\Gamma - J_{\mathrm{eff}}\tanh(\beta\Gamma)\bigr]\hat{q}^2 - \Gamma\,,
\label{eq:cw_Hosc_def}
\end{equation}
where $\hat{q} = (\hat{a} + \hat{a}^\dagger)/\sqrt{2}$, $\hat{p} = (\hat{a} - \hat{a}^\dagger)/(i\sqrt{2})$, and $\hat{a}|n\rangle = \sqrt{n}|n-1\rangle$.
Writing $\hat{H}_{\mathrm{osc}} = [2\Gamma - J_{\mathrm{eff}}\tanh(\beta\Gamma)]\hat{n} - \frac{1}{2}J_{\mathrm{eff}}\tanh(\beta\Gamma)\bigl(\hat{a}^2 + (\hat{a}^\dagger)^2 + I\bigr)$ shows that $\hat{H}_{\mathrm{osc}}$ is three-diagonal in the Fock basis ($\Delta n \in \{0, \pm 2\}$) and maps $\mathcal{H}_M \equiv \mathrm{span}\{|0\rangle,\dots,|M\rangle\}$ into $\mathcal{H}_{M+2}$; decomposing any $|\psi\rangle \in \mathcal{H}_M$ across these three orthogonal diagonals and applying the triangle inequality gives $\|\hat{H}_{\mathrm{osc}}|\psi\rangle\| \le C(M+1)\|\psi\|$ with $C = 2\Gamma + 2J_{\mathrm{eff}}\tanh(\beta\Gamma)$.
Induction on $r \ge 1$ then yields $\|\hat{H}_{\mathrm{osc}}^r |n\rangle\| \le C^r (n+1)(n+3)\cdots(n+2r-1) \le (2C)^r (n+r)!/n!$, so $\sum_{r=0}^\infty \frac{t^r}{r!}\|\hat{H}_{\mathrm{osc}}^r |n\rangle\| < \infty$ for $0 < t < (2C)^{-1}$; thus every $|n\rangle$ is an analytic vector of $\hat{H}_{\mathrm{osc}}$, and $\mathcal{D}_0 \equiv \mathrm{span}\{|n\rangle : n \in \mathbb{Z}_{\ge 0}\}$ is a core for $\hat{H}_{\mathrm{osc}}$ by Nelson's analytic vector theorem~\cite[Theorem~X.39]{ReedSimon1975} (and trivially a core for each $\hat{H}_N^{(S_N)}$, which is block-diagonal with finite block plus diagonal tail).
For any fixed $n$ and $N$ large enough that $2S_N \ge n+2$, Eq.~\eqref{eq:cw_Jx_action} gives
\begin{equation}
\frac{\hat{J}^x}{\sqrt{N-1}}|n\rangle \;=\; \sqrt{\frac{S_N}{N-1}}\!\left(\sqrt{\frac{n}{2}\!\left(1 - \frac{n-1}{2S_N}\right)}|n-1\rangle + \sqrt{\frac{n+1}{2}\!\left(1 - \frac{n}{2S_N}\right)}|n+1\rangle\right) \;\longrightarrow\; \sqrt{m_*}\,\hat{q}|n\rangle
\end{equation}
in norm as $N\to\infty$, and applying $\hat{J}^x/\sqrt{N-1}$ a second time shows $\frac{2J_{\mathrm{eff}}}{N-1}(\hat{J}^x)^2|n\rangle \to 2J_{\mathrm{eff}} m_* \hat{q}^2|n\rangle = J_{\mathrm{eff}}\tanh(\beta\Gamma)\hat{q}^2|n\rangle$ in norm.
Hence $\hat{H}_N^{(S_N)}|\varphi\rangle \to \hat{H}_{\mathrm{osc}}|\varphi\rangle$ for every $|\varphi\rangle \in \mathcal{D}_0$.
Because $\hat{q}^2 \le \hat{p}^2 + \hat{q}^2 = 2\hat{n} + I$ gives $\hat{H}_{\mathrm{osc}} \ge 4\Delta_0\hat{n} - J_{\mathrm{eff}}\tanh(\beta\Gamma) \ge 2\Delta_0\hat{n} - \Gamma$ directly from Eq.~\eqref{eq:cw_Hosc_def}, both $\hat{H}_N^{(S_N)} + \Gamma + I$ ($N \ge N_0$) and $\hat{H}_{\mathrm{osc}} + \Gamma + I$ are bounded below by $2\Delta_0\hat{n} + I \ge I$, so their bounded inverses $\hat{R}_N \equiv (\hat{H}_N^{(S_N)} + \Gamma + I)^{-1}$ and $\hat{R}_{\mathrm{osc}} \equiv (\hat{H}_{\mathrm{osc}} + \Gamma + I)^{-1}$ satisfy $\|\hat{R}_N\|, \|\hat{R}_{\mathrm{osc}}\| \le 1$.
Since $\mathcal{D}_0$ is a core for $\hat{H}_{\mathrm{osc}}$, $(\hat{H}_{\mathrm{osc}} + \Gamma + I)\mathcal{D}_0$ is dense in $\ell^2(\mathbb{Z}_{\ge 0})$; for every $|\psi\rangle = (\hat{H}_{\mathrm{osc}} + \Gamma + I)|\varphi\rangle$ ($|\varphi\rangle \in \mathcal{D}_0$), $\|\hat{R}_N|\psi\rangle - \hat{R}_{\mathrm{osc}}|\psi\rangle\| = \|\hat{R}_N(\hat{H}_{\mathrm{osc}} - \hat{H}_N^{(S_N)})|\varphi\rangle\| \le \|(\hat{H}_{\mathrm{osc}} - \hat{H}_N^{(S_N)})|\varphi\rangle\| \to 0$, and uniform boundedness extends strong resolvent convergence $\hat{R}_N|\psi\rangle \to \hat{R}_{\mathrm{osc}}|\psi\rangle$ to all $|\psi\rangle \in \ell^2(\mathbb{Z}_{\ge 0})$ (cf.~\cite[Theorem~VIII.25]{ReedSimon1980}).

To upgrade strong resolvent convergence to norm-resolvent convergence, observe from Eq.~\eqref{eq:cw_confine} (and $\hat{H}_{\mathrm{osc}} \ge 2\Delta_0\hat{n} - \Gamma$) together with operator antitonicity of $x \mapsto x^{-1}$ on $(0,\infty)$ (i.e.\ $0 < A \le B \implies B^{-1} \le A^{-1}$) that
\begin{equation}
0 \;\le\; \hat{R}_N,\; \hat{R}_{\mathrm{osc}} \;\le\; (2\Delta_0\hat{n} + I)^{-1} \;\le\; I \qquad (\forall\, N \ge N_0)\,.
\end{equation}
Because $0 \le \hat{R}_N \le I$ implies $\hat{R}_N^2 \le \hat{R}_N \le (2\Delta_0\hat{n} + I)^{-1}$, letting $\hat{Q}_K$ denote the orthogonal projection onto $\overline{\mathrm{span}}\{|n\rangle : n > K\}$ gives, for every $|\psi\rangle \in \ell^2(\mathbb{Z}_{\ge 0})$,
\begin{equation}
\|\hat{R}_N \hat{Q}_K |\psi\rangle\|^2 \;=\; \langle\hat{Q}_K\psi|\hat{R}_N^2|\hat{Q}_K\psi\rangle \;\le\; \langle\hat{Q}_K\psi|(2\Delta_0\hat{n} + I)^{-1}|\hat{Q}_K\psi\rangle \;\le\; \frac{\|\psi\|^2}{2\Delta_0(K+1) + 1}\,,
\end{equation}
and identically for $\hat{R}_{\mathrm{osc}}$.
Hence $\|\hat{R}_N \hat{Q}_K\|, \|\hat{R}_{\mathrm{osc}} \hat{Q}_K\| \le (2\Delta_0 K + 1)^{-1/2}$ uniformly for all $N \ge N_0$.
Splitting $\hat{R}_N - \hat{R}_{\mathrm{osc}} = (\hat{R}_N - \hat{R}_{\mathrm{osc}})(I - \hat{Q}_K) + \hat{R}_N\hat{Q}_K - \hat{R}_{\mathrm{osc}}\hat{Q}_K$, the first term acts on the $(K+1)$-dimensional subspace $\mathrm{ran}(I - \hat{Q}_K)$, where strong convergence implies operator-norm convergence as $N \to \infty$ for each fixed $K$.
Therefore $\limsup_{N\to\infty}\|\hat{R}_N - \hat{R}_{\mathrm{osc}}\| \le 2(2\Delta_0 K + 1)^{-1/2}$ for every $K$, proving $\|\hat{R}_N - \hat{R}_{\mathrm{osc}}\| \to 0$.

\emph{Step 3 (Passage to the limit in $f_{Q,N,S_N}$).}
The bosonic oscillator~\eqref{eq:cw_Hosc_def} has discrete, purely simple spectrum $E_{\mathrm{osc}}^{(j)} = E_{\mathrm{osc}}^{(0)} + j\omega_{\mathrm{RPA}}$ ($j = 0, 1, 2, \dots$) with $\omega_{\mathrm{RPA}} = 2\sqrt{\Gamma(\Gamma - J_{\mathrm{eff}}\tanh(\beta\Gamma))}$ and normalized eigenstates $|\psi_{\mathrm{osc}}^{(j)}\rangle$.
Because $\hat{H}_N^{(S_N)} \ge -\Gamma$ uniformly for $N \ge N_0$ and each $E_{\mathrm{osc}}^{(j)}$ is an isolated simple eigenvalue, norm-resolvent convergence implies operator-norm convergence of the spectral projections on every interval $(a,b)$ with $a,b \notin \sigma(\hat{H}_{\mathrm{osc}})$~\cite[Theorem~VIII.23]{ReedSimon1980}; since norm-close projections have equal rank, no stray eigenvalues can appear below $E_{\mathrm{osc}}^{(0)}$ or inside spectral gaps for sufficiently large $N$, so the $j$-th lowest eigenvalue satisfies $E_{N,S_N}^{(j)} \to E_{\mathrm{osc}}^{(j)}$ and its rank-$1$ spectral projection obeys $|\psi_{N,S_N}^{(j)}\rangle\langle\psi_{N,S_N}^{(j)}| \to |\psi_{\mathrm{osc}}^{(j)}\rangle\langle\psi_{\mathrm{osc}}^{(j)}|$ in norm (choosing phases appropriately gives $\||\psi_{N,S_N}^{(j)}\rangle - |\psi_{\mathrm{osc}}^{(j)}\rangle\| \to 0$ for every fixed $j \ge 0$).
Because $\tilde{H}_{N,S_N} \le 2\Gamma(S_N - \hat{J}^z) \le 4\Gamma S_N < 2\Gamma(2S_N + 1)$, all $2S_N + 1$ eigenvalues of $\tilde{H}_{N,S_N}$ lie strictly below the tail spectrum $\{2\Gamma n : n > 2S_N\}$ and therefore coincide with the lowest $2S_N + 1$ eigenvalues $\{E_{N,S_N}^{(j)}\}_{j=0}^{2S_N}$ of $\hat{H}_N^{(S_N)}$.
By Eq.~\eqref{eq:cw_confine} and the min--max principle, $E_{N,S_N}^{(j)} \ge 2\Delta_0 j - \Gamma$ uniformly for all $N \ge N_0$ and all $j \ge 0$, so $e^{-\beta E_{N,S_N}^{(j)}} \le e^{\beta\Gamma} e^{-2\beta\Delta_0 j}$ is summable in $j$; by dominated convergence,
\begin{equation}
\tilde{Z}_{N,S_N} \;\equiv\; Z_{N,S_N} e^{-2\beta\Gamma S_N} \;=\; \sum_{j=0}^{2S_N} e^{-\beta E_{N,S_N}^{(j)}} \;\longrightarrow\; Z_{\mathrm{osc}} \;\equiv\; \sum_{j=0}^{\infty} e^{-\beta E_{\mathrm{osc}}^{(j)}} \qquad (N \to \infty)\,.
\end{equation}

Next, define $\hat{X}_N \equiv \hat{J}^x/\sqrt{N}$ on the $S_N$-block (extended by $0$ on $n > 2S_N$).
Because $(\hat{J}^x)^2 \le 2S_N\hat{n} + S_N$ and $S_N \le N/2$, we have $\hat{X}_N^2 \le \hat{n} + \frac{1}{2}$, so Eq.~\eqref{eq:cw_confine} gives both the uniform norm bound
\begin{equation}
\|\hat{X}_N |\psi_{N,S_N}^{(l)}\rangle\|^2 \;\le\; \langle\psi_{N,S_N}^{(l)}|(\hat{n} + \tfrac{1}{2})|\psi_{N,S_N}^{(l)}\rangle \;\le\; \frac{E_{N,S_N}^{(l)} + \Gamma}{2\Delta_0} + \frac{1}{2}
\label{eq:cw_X_unif}
\end{equation}
and, by the spectral Markov inequality for $\hat{n}$ on $\mathrm{ran}\,\hat{Q}_K$, the uniform tail bound
\begin{equation}
\|\hat{Q}_K |\psi_{N,S_N}^{(j)}\rangle\|^2 \;\le\; \frac{1}{K+1}\,\langle\psi_{N,S_N}^{(j)}|\hat{n}|\psi_{N,S_N}^{(j)}\rangle \;\le\; \frac{E_{N,S_N}^{(j)} + \Gamma}{2\Delta_0(K+1)}\,.
\label{eq:cw_Q_tail}
\end{equation}
Writing $\hat{X}_{\mathrm{osc}} \equiv \sqrt{m_*}\,\hat{q} = \sqrt{\frac{\tanh(\beta\Gamma)}{2}}\,\hat{q}$ (which obeys the same bounds~\eqref{eq:cw_X_unif}--\eqref{eq:cw_Q_tail} with $E_{\mathrm{osc}}^{(j)}$), split
\begin{equation}
\langle\psi_{N,S_N}^{(j)}|\hat{X}_N|\psi_{N,S_N}^{(l)}\rangle \;=\; \langle\psi_{N,S_N}^{(j)}|(I - \hat{Q}_K)\hat{X}_N(I - \hat{Q}_{K+1})|\psi_{N,S_N}^{(l)}\rangle + \langle\psi_{N,S_N}^{(j)}|\hat{Q}_K\hat{X}_N|\psi_{N,S_N}^{(l)}\rangle\,,
\end{equation}
where $(I - \hat{Q}_K)\hat{X}_N = (I - \hat{Q}_K)\hat{X}_N(I - \hat{Q}_{K+1})$ because $\hat{X}_N$ changes $n$ by $\pm 1$.
For each fixed $K$, the finite-rank operator $(I - \hat{Q}_K)\hat{X}_N(I - \hat{Q}_{K+1})$ converges in operator norm to $(I - \hat{Q}_K)\hat{X}_{\mathrm{osc}}(I - \hat{Q}_{K+1})$ by Eq.~\eqref{eq:cw_Jx_action}, while by Eqs.~\eqref{eq:cw_X_unif}--\eqref{eq:cw_Q_tail} and Cauchy--Schwarz, the remainder $|\langle\psi_{N,S_N}^{(j)}|\hat{Q}_K\hat{X}_N|\psi_{N,S_N}^{(l)}\rangle| \le \|\hat{Q}_K\psi_{N,S_N}^{(j)}\|\,\|\hat{X}_N\psi_{N,S_N}^{(l)}\| = O(K^{-1/2})$ vanishes uniformly in $N \ge N_0$ (and likewise for $\hat{X}_{\mathrm{osc}}$).
Letting $N\to\infty$ and then $K\to\infty$ establishes $\langle\psi_{N,S_N}^{(j)}|\hat{X}_N|\psi_{N,S_N}^{(l)}\rangle \to \sqrt{\frac{\tanh(\beta\Gamma)}{2}}\,\langle\psi_{\mathrm{osc}}^{(j)}|\hat{q}|\psi_{\mathrm{osc}}^{(l)}\rangle$ for all fixed $j, l \ge 0$.

Finally, truncating the non-negative spectral sum for $f_{Q,N,S_N} = 2\sum_{j,l=0}^{2S_N} \frac{(p_{N,j} - p_{N,l})^2}{p_{N,j} + p_{N,l}}|\langle\psi_{N,S_N}^{(j)}|\hat{X}_N|\psi_{N,S_N}^{(l)}\rangle|^2$ (where $p_{N,j} = e^{-\beta E_{N,S_N}^{(j)}}/\tilde{Z}_{N,S_N}$) to $0 \le j, l \le K_0$, passing to $N \to \infty$ term by term, and then letting $K_0 \to \infty$ yields $\liminf_{N\to\infty} f_{Q,N,S_N} \ge f_{Q,\mathrm{osc}}$.
For the harmonic oscillator~\eqref{eq:cw_Hosc_def}, $\hat{q}$ couples only adjacent levels with energy gap $\omega_{\mathrm{RPA}}$ and thermal variance $\Var_\beta(\hat{q}) = \frac{\omega_{\mathrm{RPA}}}{4[\Gamma - J_{\mathrm{eff}}\tanh(\beta\Gamma)]}\coth(\frac{\beta\omega_{\mathrm{RPA}}}{2}) = \frac{1}{2\sqrt{1 - (J_{\mathrm{eff}}/\Gamma)\tanh(\beta\Gamma)}}\coth(\frac{\beta\omega_{\mathrm{RPA}}}{2})$, so
\begin{align}
f_{Q,\mathrm{osc}} &\;=\; 4\cdot\frac{\tanh(\beta\Gamma)}{2}\,\Var_\beta(\hat{q})\,\tanh^2\!\left(\frac{\beta\omega_{\mathrm{RPA}}}{2}\right) \nonumber\\
&\;=\; \frac{\tanh(\beta\Gamma)}{\sqrt{1 - \frac{J_{\mathrm{eff}}}{\Gamma}\tanh(\beta\Gamma)}}\,\tanh\!\left(\frac{\beta\omega_{\mathrm{RPA}}}{2}\right) \;=\; H\bigl(b_{\mathrm{rig}}(\beta), c_{\mathrm{Leb}}(\beta)\bigr)\,.
\end{align}
Because this holds for any sequence $S_N$ obeying $|S_N/N - m_*| \le N^{-1/4}$, let $S_N^{\min}$ minimize $f_{Q,N,S}$ over $|S/N - m_*| < N^{-1/4}$; inserting $f_{Q,N,S} \ge 0$ and $\sum_{|S/N - m_*| < N^{-1/4}} P_N(S) \to 1$ (Step~1) into Eq.~\eqref{eq:cw_block_decomp} yields
\begin{equation}
\liminf_{N\to\infty} f_Q^{\mathrm{CW}}(N) \;\ge\; \liminf_{N\to\infty}\!\left(f_{Q,N,S_N^{\min}}\!\sum_{|S/N - m_*| < N^{-1/4}} P_N(S)\right) \;\ge\; H\bigl(b_{\mathrm{rig}}(\beta), c_{\mathrm{Leb}}(\beta)\bigr)\,,
\end{equation}
completing the proof of Eq.~\eqref{eq:cw_limit_exact}. \hfill$\square$

\section{Dyson--Lieb--Simon Susceptibility Bound in Spin-\texorpdfstring{$1/2$}{1/2} Conventions}
\label{app:dls}

Apply the sublattice $\pi$-rotation $\hat{U} = \prod_{i\in B} e^{i\pi\hat{S}_i^y}$ on sublattice $B$, flipping $(\hat{S}_i^x, \hat{S}_i^y, \hat{S}_i^z) \mapsto (-\hat{S}_i^x, +\hat{S}_i^y, -\hat{S}_i^z)$ for $i\in B$ and shifting $\mathbf{q} \mapsto \tilde{\mathbf{q}} \equiv \mathbf{q} - \mathbf{Q}_{\mathrm{AF}}$ ($\cos \tilde{q}_\alpha = -\cos q_\alpha$).
The transformed Hamiltonian $\tilde{H} = J\sum_{\langle i,j\rangle}(-\hat{S}_i^x\hat{S}_j^x + \hat{S}_i^y\hat{S}_j^y - \hat{S}_i^z\hat{S}_j^z)$ is reflection positive across every bond-bisecting hyperplane~\cite{Dyson1978}.
For any real site field $\varphi = \{\varphi_i\}$, set
\begin{align}
\tilde{H}(\varphi) &\;\equiv\; \frac{J}{2}\sum_{\langle i,j\rangle}(\hat{S}_i^z - \hat{S}_j^z + \varphi_i - \varphi_j)^2 - J\sum_{\langle i,j\rangle}(\hat{S}_i^x\hat{S}_j^x - \hat{S}_i^y\hat{S}_j^y) - Jd\sum_i (\hat{S}_i^z)^2 \nonumber\\
&\;=\; \tilde{H} + J\sum_i (-\Delta\varphi)_i\hat{S}_i^z + \frac{J}{2}\sum_i \varphi_i(-\Delta\varphi)_i\,,
\end{align}
where $(-\Delta\varphi)_i \equiv \sum_{j\in\mathcal{N}(i)}(\varphi_i - \varphi_j)$.
By Gaussian domination~\cite[Theorem~2.1]{Dyson1978}, $Z(\varphi) = \Tr[e^{-\beta\tilde{H}(\varphi)}] \le Z(0)$.
Defining the Duhamel inner product $(X, Y) \equiv \frac{1}{\beta}\int_0^\beta \langle e^{\tau\tilde{H}} X^\dagger e^{-\tau\tilde{H}} Y\rangle_\beta\,d\tau$ (which satisfies $\beta(X, X) = \chi_X$ for Hermitian zero-mean operators $X$), differentiating $\ln Z(\lambda\varphi)$ twice at $\lambda = 0$ yields the Duhamel inequality $\beta^2 J^2\bigl((-\Delta\varphi)\cdot\hat{S}^z,\,(-\Delta\varphi)\cdot\hat{S}^z\bigr) \le \beta J\sum_i \varphi_i(-\Delta\varphi)_i$.
Evaluating on $\varphi_i^{(c)} = \cos(\tilde{\mathbf{q}}\cdot\mathbf{r}_i)$ and $\varphi_i^{(s)} = \sin(\tilde{\mathbf{q}}\cdot\mathbf{r}_i)$ (eigenvalue $2d(1-\gamma_{\tilde{\mathbf{q}}}) = 2d(1+\gamma_{\mathbf{q}}) > 0$) and summing gives $\chi^{zz}(\mathbf{q}) \le [2Jd(1+\gamma_{\mathbf{q}})]^{-1}$, i.e.\ Eq.~\eqref{eq:modelA_DLS}.

\section{Quantum Monte Carlo Methods, Diagnostics, and Validation}
\label{app:qmc}

Both $2\mathrm{D}$ benchmarks employ exact continuous-time (zero-Trotter-error) stochastic series expansion (SSE) QMC~\cite{Sandvik1999,Sandvik2003} implemented in \texttt{reproduce\_thermal\_qfi.py}.

\paragraph{1. Algorithms, static/Matsubara estimators, and error analysis.}
\begin{itemize}
\item \emph{$2\mathrm{D}$ square-lattice FM TFIM ($8\times 8$, $N=64$, $J=1$, $J_{\mathrm{eff}}=4$):} We use Sandvik's diagonal/cluster SSE update~\cite{Sandvik2003} with Swendsen--Wang multi-cluster flips in the $\sigma^z$ basis.
Writing $M_z(p) = \sum_i \sigma_i^z(p)$ at each of the $n$ non-identity operator positions in the SSE string, the exact unbiased estimators for $(v, c, b)$ are
\begin{equation}
\hat{v} = \frac{1}{N n}\sum_{p=0}^{n-1} M_z(p)^2\,, \qquad
\hat{c} = \frac{1}{N n(n+1)}\!\left[\left(\sum_{p=0}^{n-1} M_z(p)\right)^2 + \sum_{p=0}^{n-1} M_z(p)^2\right], \qquad
\hat{b} = \frac{n_{\mathrm{off}}}{N}\,,
\end{equation}
where $n_{\mathrm{off}}$ is the number of off-diagonal $\Gamma\hat{\sigma}_i^x$ operators (by $\partial_{\Gamma_{\mathrm{off}}}\ln Z$, $\langle n_{\mathrm{off}}\rangle = \beta\Gamma\sum_i\langle\hat{\sigma}_i^x\rangle_\beta$; when $n = 0$, $\hat{v} = \hat{c} = M_z(0)^2/N$).
Each $8\times 8$ run uses $B = 24$ independent Markov chains (bins), each thermalized for $2{,}000$ full sweeps followed by $8{,}000$ measurement sweeps at $T_{\mathrm{excl}}^{\mathrm{CW}}$ ($192{,}000$ sweeps, confirming $vF(T_{\mathrm{excl}}^{\mathrm{CW}}) = 0.9204(15),\, 0.9492(12),\, 0.9693(16),\, 0.9843(14) < 1$ across $\Gamma/J_{\mathrm{eff}} = 1.2, 1.5, 2.0, 3.0$) and $10{,}000$ measurement sweeps per bracketing and midpoint temperature ($240{,}000$ sweeps per point); the single-point $12\times 12$ finite-size spot check at $\Gamma/J_{\mathrm{eff}} = 1.2$, $T/J_{\mathrm{eff}} = 0.832$ uses $24$ chains ($2{,}000$ thermalization sweeps) with $6{,}000$ sweeps on $8\times 8$ and $4{,}000$ sweeps on $12\times 12$.
\item \emph{$2\mathrm{D}$ square-lattice Heisenberg AFM ($8\times 8$, $N=64$, $J=1$):} We use Sandvik's deterministic operator-loop SSE update~\cite{Sandvik1999}.
With $N_b$ denoting the number of lattice bonds ($N_b = 2N$ on the $2\mathrm{D}$ square torus), the energy per spin is estimated by $\hat{e} = \frac{N_b}{4N} - \frac{n}{\beta N}$, from which $b(\mathbf{q},\beta) = \frac{4\beta}{3}(1-\gamma_{\mathbf{q}})|e(T)|$ follows by $SU(2)$ isotropy; $\hat{v}(\mathbf{q})$ and $\hat{c}(\mathbf{q})$ use the analogous time-integrated estimators for the quadrature pair $(M_c(\mathbf{q}), M_s(\mathbf{q}))$ averaged over all $C_{4v}$ symmetry-equivalent wavevectors (2 orientations each for $(\pi/2,\pm\pi/2)$, $(\pi,0)/(0,\pi)$, and $(3\pi/4,\pm 3\pi/4)$; 4 orientations for $(\pi,\pm\pi/2)/(\pm\pi/2,\pi)$).
At both $T/J = 0.25$ and $T/J = 0.50$, we run $24$ independent chains of $2{,}000$ thermalization sweeps followed by $10{,}000$ measurement sweeps ($240{,}000$ sweeps).
For the single-temperature $16\times 16$ ($N=256$) finite-size check at $T/J = 0.25$, we run $24$ chains of $2{,}000$ thermalization sweeps and $4{,}000$ measurement sweeps ($96{,}000$ sweeps, $C_{4v}$ averaged), obtaining $e = -0.66506(12)\,J$ and $[L, vF] = [0.6656(9), 0.6731(7)]$ at $(\pi/2,\pi/2)$ ($v = 0.6732(7)$, $c = 0.1325(4)$), $[0.6579(10), 0.6714(10)]$ at $(\pi,0)$ ($v = 0.6715(10)$, $c = 0.1356(5)$), $[1.1236(19), 1.1481(15)]$ at $(\pi,\pi/2)$ ($v = 1.1489(15)$, $c = 0.2623(8)$), and $[1.4834(27), 1.5441(21)]$ at $(3\pi/4,3\pi/4)$ ($v = 1.5485(22)$, $c = 0.4273(13)$)---within $0.61\%$ of the $8\times 8$ brackets in Table~\ref{tab:qmc_2d_heis} at every wavevector.
\item \emph{Exact continuous-time Matsubara estimator:} Conditioned on an order-$n$ SSE operator string ($n \ge 1$), the exact imaginary times $0 < \tau_1 < \dots < \tau_n < \beta$ are distributed as the order statistics of $n$ i.i.d.\ $\mathrm{Uniform}(0,\beta)$ variables, sampled in $O(n)$ operations via normalized partial sums $x_k = (\sum_{j=0}^{k-1} E_j)/(\sum_{j=0}^n E_j)$ of $n+1$ i.i.d.\ $\mathrm{Exp}(1)$ variates (drawn from an independent secondary stream so the primary Markov chain is untouched).
Integrating the piecewise-constant observable $M(\tau)$ by parts over $[0,\beta]$ gives the exact zero-Trotter-error estimator for $c_m = \frac{4\kB T}{N}\chi_A(i\omega_m)$ ($m \ge 1$):
\begin{equation}
\hat{c}_m \;=\; \frac{1}{N(2\pi m)^2}\left|\sum_{r} \Delta M_r\,e^{i 2\pi m x_r}\right|^2
\label{eq:sse_matsubara_est}
\end{equation}
(summed over both quadratures $M_c, M_s$ in the Heisenberg AFM), where $\Delta M_r$ is the jump of $M$ at off-diagonal operator $r$ (and $\hat{c}_m = 0$ if $n = 0$).
\item \emph{Equilibration diagnostics, Student-$t$ / bootstrap intervals, curvature audit, and Jensen bias:}
Because the $B = 24$ bins come from completely independent Markov chains, bin averages are i.i.d.\ and leave-one-out jackknife uncertainties are immune to within-chain autocorrelation.
To verify that $2{,}000$ thermalization sweeps eliminate initialization bias even on $8\times 8$, $12\times 12$, and $16\times 16$ lattices, we measure within-chain Sokal-windowed integrated autocorrelation times $\tau_{\mathrm{int}}$ and paired first-half vs.\ second-half measurement drift across all $24$ chains:
on the $8\times 8$ FM TFIM across all $18$ production runs, $\tau_{\mathrm{int}}(v), \tau_{\mathrm{int}}(c) \in [0.51, 0.60]$ sweeps and $\tau_{\mathrm{int}}(b) \in [1.33, 1.71]$ sweeps ($1.90$ sweeps on the $12\times 12$ spot check, so $2{,}000$ thermalization sweeps exceed $1{,}050\,\tau_{\mathrm{int}}$ everywhere), with every split-chain half-difference across both $v$ and $b$ obeying $|z| \le 1.67$;
on the $2\mathrm{D}$ Heisenberg AFM ($8\times 8$ at $T/J = 0.25, 0.50$ and $16\times 16$ at $T/J = 0.25$), $\tau_{\mathrm{int}}(e) \in [1.07, 1.47]$ sweeps and $\tau_{\mathrm{int}}(v), \tau_{\mathrm{int}}(c) \in [0.66, 0.76]$ sweeps ($> 1{,}300\,\tau_{\mathrm{int}}$ thermalization), with every split-chain $|z| \le 1.57$.

To audit the second-order Jensen curvature bias noted in Remark~\ref{rem:conditioning}, we evaluate $\widehat{\mathrm{bias}}_{\mathrm{jack}} = (B - 1)(\bar{\theta}_{(\cdot)} - \hat{\theta})$ and a $2{,}000$-sample nonparametric bootstrap at every QMC evaluation: $\widehat{\mathrm{bias}}_{\mathrm{jack}}$ has the algebraically predicted sign (positive for convex $L$, negative for concave $vF$ and $H$) yet remains negligible ($|\widehat{\mathrm{bias}}_{\mathrm{jack}}|/\sigma \le 0.0075$ for $L$, $\le 0.0021$ for $vF$ on FM TFIM, and $\le 0.0014$ for $L, vF, H$ on Heisenberg AFM), zero bootstrap draws ever reach $r \ge 1/3$ ($\max r \le 0.3201$), and bootstrap standard errors match jackknife errors to within $6.0\%$.
For the $8\times 8$ FM TFIM crossing temperatures in Table~\ref{tab:modelB}, one-sided statistical confidence endpoints account for $\nu = B - 1 = 23$ degrees of freedom using exact Student-$t_{23}$ quantiles ($t_{23, 0.99} = 2.500$ for $99\%$ and $t_{23, 0.99865} = 3.361$ matching the Gaussian $3\sigma$ tail probability $p = 0.00135$), cross-checked against $10{,}000$-sample nonparametric bootstrap percentiles propagated directly through the crossing interpolation (giving $[0.8095, 0.8389]$ vs.\ bootstrap $[0.8104, 0.8385]$ at $\Gamma/J_{\mathrm{eff}} = 1.2$, and $[1.6803, 1.7383]$ vs.\ $[1.6665, 1.7381]$ at $\Gamma/J_{\mathrm{eff}} = 3.0$).
Finally, to audit linear-interpolation curvature across $[T_{\mathrm{lo}}, T_{\mathrm{hi}}]$, we run an independent $240{,}000$-sweep midpoint simulation (using distinct per-field seeds) at $T_{\mathrm{mid}} = \frac{1}{2}(T_{\mathrm{lo}} + T_{\mathrm{hi}})$ for all four fields: both second differences $d^2(vF) = vF(T_{\mathrm{hi}}) - 2vF(T_{\mathrm{mid}}) + vF(T_{\mathrm{lo}})$ ($-1.95\sigma$ to $+0.80\sigma$, quadratic crossing shift $|\Delta T_{\mathrm{quad}}(vF)| \le 0.0043\,J_{\mathrm{eff}}$) and $d^2(L)$ ($-1.96\sigma$ to $+0.46\sigma$, fluctuating in sign) are consistent with zero within $2\sigma$, while exact Curie--Weiss and $1\mathrm{D}$ $N=8$ ring references confirm that physical curvature shifts across these narrow windows are $\lesssim 10^{-3}\,J_{\mathrm{eff}}$ (well below statistical error); for strictly interpolation-free certification, the discrete endpoints $T_{\mathrm{lo}}$ and $T_{\mathrm{hi}}$ directly satisfy $L(T_{\mathrm{lo}}) > 1$ (by $2.3\text{--}5.6\sigma$) and $vF(T_{\mathrm{hi}}) < 1$ (by $6.1\text{--}21.6\sigma$).
\end{itemize}

\paragraph{2. Exact-diagonalization validation (static and Matsubara estimators).}
Before $8\times 8$ production runs, both SSE codes (including Eq.~\eqref{eq:sse_matsubara_est}) are verified against full exact diagonalization on small periodic lattices ($24$ chains, $2{,}000$ thermalization sweeps and $6{,}000$ measurement sweeps each, totaling $144{,}000$ sweeps):
\begin{itemize}
\item \emph{$3\times 3$ FM TFIM torus ($\Gamma = 6J$, $T = 4J$):} ED gives $v = 1.6724$, $c = 1.2615$, $b = 1.3213$, $c_1 = 0.12036$, $c_2 = 0.03255$; SSE gives $v = 1.664(5)$, $c = 1.253(5)$, $b = 1.324(2)$, $c_1 = 0.12025(30)$, $c_2 = 0.03243(13)$ (all within $1.8\sigma$; $c_1, c_2$ within $0.9\sigma$).
\item \emph{$2\times 2\times 2$ Heisenberg AFM cube ($T = 0.5J$, $\mathbf{q}=(\pi,0,0)$):} ED gives $e = -0.5200$, $v = 0.5028$, $c = 0.2654$, $c_1 = 0.06209$, $c_2 = 0.02063$; SSE gives $e = -0.5213(15)$, $v = 0.5037(25)$, $c = 0.2651(17)$, $c_1 = 0.06229(41)$, $c_2 = 0.02069(14)$ (all within $0.9\sigma$; $c_1, c_2$ within $0.5\sigma$).
\end{itemize}


\end{document}